\documentclass[aps,prb,reprint,twocolumn,amsmath,amssymb,superscriptaddress,nofootinbib]{revtex4-2}
\usepackage[T1]{fontenc}
\usepackage{lmodern}
\usepackage{graphicx,booktabs}
\usepackage[hidelinks]{hyperref}
\newsavebox{\fitbox}
\newcommand{\fitwidth}[2]{\sbox{\fitbox}{#2}\ifdim\wd\fitbox>#1\relax\resizebox{#1}{!}{\usebox{\fitbox}}\else\usebox{\fitbox}\fi}
\newcommand{\FeOname}{FeO}
\newcommand{\Fename}{Fe}
\begin{document}
\title{Magnetic exchange and moment stability in FeO: Orbital contributions and carrier occupation}
\author{Shiya Chen}
\affiliation{Department of Physics, Xiamen University, Xiamen 361005, China}
\author{Yang Sun}
\email[Email: ]{yangsun@xmu.edu.cn}
\affiliation{Department of Physics, Xiamen University, Xiamen 361005, China}
\author{Vladimir Antropov}
\email[Email: ]{antropov@ameslab.gov}
\affiliation{Department of Physics and Astronomy, Iowa State University, Ames, IA 50011, USA}
\affiliation{Ames National Laboratory, Ames, Iowa 50011, USA}
\begin{abstract}
\noindent\textbf{Abstract}\quad
Iron vacancies introduce holes into FeO, yet the low-energy neutron spectrum changes little with Fe deficiency. We calculate how the distribution of these holes affects magnetic exchange. We rotate the exchange fields and calculate the inverse spin susceptibility for three LDA+\(U\) Hamiltonians without spin--orbit coupling. In the Quantum ESPRESSO (QE) Wannier model, holes in minority-spin \(t_{2g}\) states favor ferromagnetic alignment of second neighbors. At 0.10 hole per Fe this contribution nearly cancels the antiferromagnetic \(e_{g}\) superexchange on cooling to zero electronic temperature. At 100 K the exchange obtained by field rotation changes sign near 0.11--0.12 hole per Fe in QE, OpenMX and VASP. The calculated susceptibilities, with local interactions fitted to a uniform rotation, predict that antiferromagnetic order becomes unstable at a lower hole concentration. Large Fe moments survive. Localizing the holes near a vacancy restores stability in the QE model but leaves the antiferromagnetic exchange too strong. Neither distribution of holes accounts for both the measured exchange and its weak dependence on composition.
\end{abstract}
\maketitle

\section*{I. INTRODUCTION}

FeO is an antiferromagnetic insulator with a partially occupied minority-spin \(t_{2g}\) shell and incompletely quenched orbital angular momentum on Fe\(^{2 +}\). Bulk wüstite usually has the composition Fe\(_{1 - x}\)O, where \(x\) is the fractional Fe deficiency. Iron deficiency introduces vacancies, tetrahedral interstitials and Fe\(^{3 +}\) ions {[}1--3{]}. How the holes are distributed among Fe sites can therefore affect charge transport, magnetic order and the local moments.

The Fe ions form an fcc lattice. In the type-II antiferromagnetic (AFM-II) structure the moments are parallel within each (111) plane and antiparallel in adjacent planes. The dominant antiferromagnetic (AFM) exchange \(J_{2}\) connects second neighbors along the 180\(^{\circ}\) Fe--O--Fe bonds. With \(J_{2}\) alone the fcc lattice separates into four simple-cubic antiferromagnets, whose relative moment directions cost no exchange energy. The weaker nearest-neighbor (NN) interactions and the electronic response to relative rotations of these sublattices determine the stability of the soft transverse modes.

Kugel, Hennion, and Carabatos {[}4, 5{]} found that the main effect of Fe deficiency between \(x = 0.056\) and 0.072 was the broadening of magnon peaks at large wavevectors. The low-energy peak positions varied little. Their 1985 analysis includes exchange, spin--orbit coupling (SOC) and magnetoelastic interactions. They also observed additional dispersive excitations, which they associated with ordered defects.

Harrison {[}6{]} examined competing exchange mechanisms in the monoxides. Fischer \emph{et al.} {[}7{]} compared magnetic-force and total-energy exchange, calculated spin waves and ordering temperatures, and discussed oxygen polarization. Korotin \emph{et al.} {[}8{]} studied the exchange mechanism and pressure dependence of the Néel temperature using Wannier Green functions. The relation between orbital hybridization, strain and magnetic anisotropy has also been studied {[}9{]}. How superexchange changes with band filling and with the size of the Fe moment remains less clear. In FeO, partially occupied minority-spin states may contribute ferromagnetic (FM) exchange that competes with superexchange.

DFT+\(U\) calculations for isolated vacancies and vacancy clusters find Fe\(^{3 +}\)-related states in the insulating gap {[}2, 3{]}. Small-polaron calculations find that Fe vacancies trap holes {[}10{]}. Optical and transport measurements indicate activated or hopping conduction at low temperatures {[}11{]}. Neutron diffraction, Mössbauer spectroscopy and total scattering show noncollinear magnetic components and inequivalent Fe sites near the defects {[}12--15{]}. The measured dispersion therefore constrains models that treat the vacancy holes as mobile carriers.

We calculate the energy cost of rotating either the exchange fields or the Fe moments. In rotational perturbation theory (RPT)~{[}16{]} we prescribe how the exchange field rotates. In the inverse-susceptibility method~{[}17{]} we prescribe the change in the Fe moment and let the spin density adjust. Earlier work examined exchange from local rotations, corrections to the magnetic force theorem and the response of ligand spins~{[}18--24{]}. In FeO the exchange field couples Fe and O orbitals. We examine how rotating these matrix elements affects the exchange and how the redistribution of spin density among Fe orbitals affects stability. We also test the real-space short-range approximation (RSA).

We first calculate the exchange in stoichiometric FeO and compare it with the low-temperature neutron fit. The fit includes spin--orbit and magnetoelastic interactions, which we omit. We then vary the magnitude and direction of the Fe moments and separate three effects of Fe deficiency. We change the band filling, remove an Fe atom and vary the extent to which the holes localize near the vacancy.

\section*{II. METHOD}

\subsection*{A. Electronic structure}

We use the Quantum ESPRESSO (QE) Wannier Hamiltonian from the TB2J examples repository~{[}25{]} for cubic AFM-II FeO at a lattice constant of 4.334~Å. The collinear LDA+\(U\) calculation used an on-site Hubbard interaction \(U = 4\) eV on Fe \(3d\), ultrasoft Perdew--Zunger pseudopotentials, a \(7^{3}\) mesh and cutoffs of 30 and 240 Ry for the wave functions and charge density, respectively. Projection of 24 bands per spin onto five \(d\) and one \(s\) orbital per Fe and three \(p\) orbitals per O gives 18 Wannier orbitals per spin in the two-formula-unit magnetic cell. We keep this Hamiltonian fixed. The Gaussian broadening of 0.01 Ry used for self-consistency is independent of the electronic temperature in the response calculation.

For a Bloch wave vector \(\mathbf{k}\), let \(H^{\uparrow}\) and \(H^{\downarrow}\) be the two spin blocks of the collinear Hamiltonian. Using the Pauli matrix \(\sigma_{z}\) along the spin quantization axis, we write

\begin{equation*}
\fitwidth{0.88\columnwidth}{$\displaystyle H\left( \mathbf{k} \right) = H_{0}\left( \mathbf{k} \right) - B\left( \mathbf{k} \right)\,\sigma_{z},$}\tag{1}
\end{equation*}

where the spin average is \(H_{0} = \left( H^{\uparrow} + H^{\downarrow} \right)/2\) and half the spin splitting is \(B = \left( H^{\downarrow} - H^{\uparrow} \right)/2\). \(H_{0}\) acts equally on both spin directions. We match the two sets of Wannier functions by orbital character and center and assume the same spatial basis for both spins (Sec. S2 of the Supplemental Material~{[}26{]}). Matrix elements of \(B\) between different orbitals can be nonzero both on the same atom and between atoms. The electron number is 24 per magnetic cell for stoichiometric FeO. For doping calculations we change the occupations at fixed Hamiltonian. We evaluate the static response at electronic temperature \(T_{e} = 100\) K, compare the carrier contribution at 300 K and use \(T_{e} = 0\) for the insulator and selected metallic fillings. Only the electronic occupations vary with \(T_{e}\). We do not thermally average the moment directions.

We also calculate the same cubic AFM-II structure with OpenMX~{[}27, 28{]} and VASP~{[}29, 30{]}. Both calculations use scalar-relativistic LDA+\(U\) with \(U = 4\) eV on Fe \(3d\) and omit spin--orbit coupling. OpenMX uses 46 numerical atomic orbitals per spin and 40 electrons per cell. VASP uses the projector augmented-wave (PAW) method with a cutoff of 408.17 eV and 28 valence electrons per cell. The codes include different states in the valence bands. For each code we hold the self-consistent Hamiltonian fixed when calculating the response.

In OpenMX we rotate the local fields first in the original nonorthogonal basis and then in the Löwdin basis. In VASP we rotate the smooth exchange field within each atom's Voronoi region together with the on-site PAW augmentation matrix. We use JAMES~{[}31{]} for the response calculations, Fourier transforms and inversion of the reduced susceptibility as detailed in the Supplemental Material.

\subsection*{B. Rotational perturbation theory}

We calculate the change in the one-electron free energy \(F\) when the local exchange fields rotate~{[}16{]}. The electron number \(N\) per magnetic unit cell and the electronic temperature \(T_{e}\) are fixed. The chemical potential \(\mu\) adjusts to keep \(N\) constant.

A small rotation of the field on site \(i\) about axis \(a\) changes the Hamiltonian by \(V_{i}^{a}\delta\theta_{i}^{a}\), where \(V_{i}^{a} = \partial H/\partial\theta_{i}^{a}\). For rotations on sites \(i\) and \(j\) we write \(C_{ij}^{ab} = \partial V_{i}^{a}/\partial\theta_{j}^{b}\). The mixed derivative of the free energy, \(H_{ij}^{B,ab} = \partial^{2}F/\left( \partial\theta_{i}^{a}\partial\theta_{j}^{b} \right)\), at fixed \(N\) is

\begin{equation*}
\fitwidth{0.88\columnwidth}{$\displaystyle H_{ij}^{B,ab} = \langle C_{ij}^{ab}\rangle - \Pi\left\lbrack V_{i}^{a},V_{j}^{b} \right\rbrack + \frac{N_{i}^{a}N_{j}^{b}}{\partial N/\partial\mu}.$}\tag{2}
\end{equation*}

The first term is the expectation value of \(C_{ij}^{ab}\) in the unperturbed state. The second term accounts for the electronic response. At fixed \(\mu\), a rotation on site \(j\) changes the density matrix. The resulting change in \(\langle V_{i}^{a}\rangle\) is \(- \Pi\left\lbrack V_{i}^{a},V_{j}^{b} \right\rbrack\,\delta\theta_{j}^{b}\), where \(\Pi\) is the static independent-electron response.

The last term accounts for the change in chemical potential. Here \(N_{i}^{a} = \left( \partial N/\partial\theta_{i}^{a} \right)_{\mu}\) and \(\partial N/\partial\mu\) is evaluated at fixed field directions. A transverse rotation in a collinear magnet leaves \(N\) unchanged to first order, so the last term vanishes. For a common rotation of all fields the first two terms cancel.

The bare susceptibility \(\chi_{ij}^{0,\mu\nu}\) gives the change in spin component \(\mu\) on site \(i\) due to a field along \(\nu\) on site \(j\). We write \(\sigma_{i}^{\mu}\) for the Pauli matrix \(\sigma_{\mu}\) acting on the orbitals of site \(i\), with \(\mu,\nu = x,y,z\). For a perturbation with wave vector \(\mathbf{q}\) and angular frequency \(\omega\), we use \(z = \hbar\omega + i\eta\) with \(\eta > 0\). We sum over bands \(n,m\) and \(N_{k}\) electronic wave vectors. Each state has energy \(\epsilon_{n\mathbf{k}}\) and occupation \(f_{n\mathbf{k}}\). The result is

\begin{equation*}
\fitwidth{0.88\columnwidth}{$\displaystyle \begin{gathered}\chi_{ij}^{0,\mu\nu}\left( \mathbf{q},z \right) = \frac{1}{N_{k}}\sum_{\mathbf{k},n,m}^{}\frac{f_{n\mathbf{k}} - f_{m,\mathbf{k} + \mathbf{q}}}{\epsilon_{m,\mathbf{k} + \mathbf{q}} - \epsilon_{n\mathbf{k}} - z} \\ {}\times \left( \sigma_{i}^{\mu} \right)_{nm}\left( \mathbf{k},\mathbf{q} \right)\left( \sigma_{j}^{\nu} \right)_{nm}^{*}\left( \mathbf{k},\mathbf{q} \right).\end{gathered}$}\tag{3}
\end{equation*}

Here \(\left( \sigma_{i}^{\mu} \right)_{nm}\left( \mathbf{k},\mathbf{q} \right) = \langle n\mathbf{k}\left| \sigma_{i}^{\mu} \right|m,\mathbf{k} + \mathbf{q}\rangle\). We take the static limit (\(\omega = 0\), \(\eta \rightarrow 0^{+}\)). For the angular response \(\Pi\) in Eq.~(2), we replace the two spin matrices by the corresponding angular derivatives of the Hamiltonian and take the real part for real rotation angles. At finite \(\mathbf{q}\) we keep the complex response between sublattices until we transform back to real space. For degenerate levels the static occupation ratio reduces to \(- f'(\epsilon)\).

For the zero-temperature static calculation we use a complex-energy contour \(C\) enclosing the occupied states. With the one-electron Green function \(G\left( \mathbf{k},z \right) = \left\lbrack z - H\left( \mathbf{k} \right) \right\rbrack^{- 1}\),

\begin{equation*}
\fitwidth{0.88\columnwidth}{$\displaystyle \begin{gathered}\chi_{ij}^{0,\mu\nu}\left( \mathbf{q},0 \right) = - \frac{1}{2\pi iN_{k}}\oint_{C}^{}dz\sum_{\mathbf{k}}^{} \\ {}\times \mathrm{Tr}\left\lbrack \sigma_{i}^{\mu}G\left( \mathbf{k} + \mathbf{q},z \right)\,\sigma_{j}^{\nu}G\left( \mathbf{k},z \right) \right\rbrack.\end{gathered}$}\tag{4}
\end{equation*}

For the counterclockwise contour \(C\) we need only the integral along the upper half of the ellipse. Hermitian conjugation gives the lower half with the appropriate direction of integration. The same Green functions give the density matrix. For a metal the upper path ends at \(\mu + i\eta\). The finite \(\eta\) smooths the occupation step at the Fermi surface even at zero electronic temperature. We compare contour integration with the band sum in the Supplemental Material using the relation discussed in Ref.~{[}32{]}.

Let \(\mathbf{e}_{i}\) be the unit vector along the moment at site \(i\). We define the exchange \(J_{ij}\) by the Heisenberg energy with each pair counted twice,

\begin{equation*}
\fitwidth{0.88\columnwidth}{$\displaystyle E_{\mathrm{H}} = - \sum_{i \neq j}^{}J_{ij}\mathbf{e}_{i} \cdot \mathbf{e}_{j}.$}\tag{5}
\end{equation*}

Positive \(J_{ij}\) favors parallel moments. Counting each bond twice gives half the coefficient used in Refs.~{[}16, 17{]}. For a collinear state, rotating only the on-site fields \(B_{i}\) and \(B_{j}\) in Eq.~(2) gives the magnetic RKKY expression~{[}18, 19, 33{]}. We calculate the exchange from the real-space Green functions \(G_{ij}^{\sigma}\) either by contour integration {[}Eq.~(4){]} or in imaginary time \(\tau\),

\begin{equation*}
\fitwidth{0.88\columnwidth}{$\displaystyle J_{ij} = - \frac{s_{i}s_{j}}{2}\int_{0}^{\beta}d\tau\sum_{\sigma}^{}{\mathrm{Tr}}\left\lbrack B_{i}G_{ij}^{\sigma}(\tau)B_{j}G_{ji}^{- \sigma}( - \tau) \right\rbrack.$}\tag{6}
\end{equation*}

Here \(\beta = 1/\left( k_{B}T_{e} \right)\), \(s_{i} = \pm 1\) is the sign of the reference moment, and \(- \sigma\) denotes the spin opposite to \(\sigma\). The trace runs over orbitals. Both Green functions include Fe--O hybridization.

\subsection*{C. Response of the Fe moments}

A field applied to one Fe atom polarizes several orbitals. Let \(\chi^{0}\) be their bare susceptibility and \(I\) the change in exchange field per unit change in spin density. The inverse susceptibility \(A\) includes the induced field. To obtain the susceptibility \(\chi\) of the Fe moments we sum the orbital spin densities on each site with \(P\). The inverse atomic susceptibility \(X\) is then~{[}17{]}

\begin{equation*}
\fitwidth{0.88\columnwidth}{$\displaystyle \begin{gathered}A\left( \mathbf{q},z \right) = \left\lbrack \chi^{0}\left( \mathbf{q},z \right) \right\rbrack^{- 1} - I,\\  X\left( \mathbf{q},z \right) = \left\lbrack PA^{- 1}P^{\dagger} \right\rbrack^{- 1}.\end{gathered}$}\tag{7}
\end{equation*}

Here \(X = \chi^{- 1}\) and \(P^{\dagger}\), the Hermitian conjugate of \(P\), applies the same field to every orbital on a given atom.

The same result follows from minimizing the energy. We fix the change in the total Fe moment (\(M\)) and allow the spin density to redistribute among the orbitals (\(r\)). When the stiffness \(A_{rr}\) for these internal changes is positive definite, the minimum gives

\begin{equation*}
\fitwidth{0.88\columnwidth}{$\displaystyle X = A_{MM} - A_{Mr}A_{rr}^{- 1}A_{rM}.$}\tag{8}
\end{equation*}

For comparison, we also rotate all orbital spin densities on each Fe together (coherent rotations).

On each Fe site we retain the full orbital matrix of the spin density. For orbitals \(a\) and \(b\) on the same atom,

\begin{equation*}
\fitwidth{0.88\columnwidth}{$\displaystyle m_{ab}^{\mu} = {\mathrm{Tr}}_{\mathrm{spin}}\left( \sigma_{\mu}\rho_{ab} \right),$}
\end{equation*}

where \(\rho_{ab}\) is the \(2 \times 2\) spin block of the density matrix. The diagonal elements give the spin polarization of each orbital. The off-diagonal elements describe the spin density shared by different orbitals. For each spin direction the Hermitian matrix has 36 independent real components in the \(d,s\) basis and 25 in the \(d\) basis. Oxygen enters through the electronic Green functions. In selected calculations we also allow the oxygen polarization to respond independently.

A uniform rotation changes the spin density and exchange field by the same angle. Let \(\mathbf{m}\) contain the orbital spin densities with their signs in AFM-II. The transverse field per unit rotation angle is \(\mathbf{b} = \left\lbrack \chi^{0}(0,0) \right\rbrack^{- 1}\mathbf{m}\). We fit a local interaction on each Fe site so that \(I_{i}\mathbf{m}_{i} = \mathbf{b}_{i}\). Two choices satisfy this condition,

\begin{equation*}
\fitwidth{0.88\columnwidth}{$\displaystyle I_{i}^{(1)} = \frac{\mathbf{b}_{i}\mathbf{b}_{i}^{T}}{\mathbf{b}_{i}^{T}\mathbf{m}_{i}},$}\tag{9}
\end{equation*}

\begin{equation*}
\fitwidth{0.88\columnwidth}{$\displaystyle I_{i}^{(2)} = \frac{\mathbf{b}_{i}\mathbf{m}_{i}^{T} + \mathbf{m}_{i}\mathbf{b}_{i}^{T}}{\mathbf{m}_{i}^{T}\mathbf{m}_{i}} - \frac{\left( \mathbf{b}_{i}^{T}\mathbf{m}_{i} \right)\mathbf{m}_{i}\mathbf{m}_{i}^{T}}{\left( \mathbf{m}_{i}^{T}\mathbf{m}_{i} \right)^{2}}.$}\tag{10}
\end{equation*}

The first acts only along \(\mathbf{b}_{i}\) and has rank one. The second has the smallest sum of squared matrix elements among symmetric matrices satisfying this condition. We use the first in most calculations. We fit it at each filling and use the same interaction for longitudinal and transverse changes. For calculations at fixed charge, we impose this constraint on \(\chi^{0}\) at \(\mathbf{q} = 0\) before including \(I\).

To find the energy cost of rotating \(\mathbf{M}_{i} = M_{i}\mathbf{e}_{i}\) at fixed magnitude \(M_{i}\), we choose two perpendicular unit vectors normal to \(\mathbf{e}_{i}\) as the columns of \(T_{i}\). Let \(\mathbf{g}_{i} = \partial F/\partial\mathbf{M}_{i}\). The second derivative of the energy with respect to the rotation angles is~{[}17{]}

\begin{equation*}
\fitwidth{0.88\columnwidth}{$\displaystyle H_{ij}^{M} = M_{i}M_{j}T_{i}^{T}X_{ij}T_{j} - \delta_{ij}M_{i}\left( \mathbf{e}_{i} \cdot \mathbf{g}_{i} \right)1_{2}.$}\tag{11}
\end{equation*}

A rotation through a small angle \(\theta\) reduces the component along the original direction by \(M_{i}\theta^{2}/2\). The associated energy change gives the second term, proportional to \(\partial F/\partial M_{i} = \mathbf{e}_{i} \cdot \mathbf{g}_{i}\). Here \(\delta_{ij}\) is the Kronecker delta and \(1_{2}\) is the identity in the transverse plane. For \(i \neq j\), the exchange tensor \(\mathcal{J}_{ij}\) in the convention of Eq.~(5) satisfies

\begin{equation*}
\fitwidth{0.88\columnwidth}{$\displaystyle T_{i}^{T}\mathcal{J}_{ij}T_{j} = - \frac{M_{i}M_{j}}{2}T_{i}^{T}X_{ij}(0)T_{j}.$}\tag{12}
\end{equation*}

We rotate a moment from \(z\) toward \(x\) while keeping \(\delta M_{y} = 0\). The two circular components \(\delta M_{x} \pm i\delta M_{y}\) then have equal amplitudes. The stiffness for this rotation is the mean of their inverse susceptibilities. We Fourier transform this stiffness to obtain \(X_{ij}(0)\).

\subsection*{D. Real-space short-range approximation}

The short-range approximation (RSA, called SRA in Ref.~{[}17{]}) separates the response on the same atom, \(d\), from the response between different atoms, \(v\). For \(\chi^{0} = d + v\) and a local interaction \(I\), expanding \(A = \left( \chi^{0} \right)^{- 1} - I\) in powers of \(v\) gives

\begin{equation*}
\fitwidth{0.88\columnwidth}{$\displaystyle A = d^{- 1} - I - d^{- 1}vd^{- 1} + d^{- 1}vd^{- 1}vd^{- 1} + \cdots.$}\tag{13}
\end{equation*}

To first order in the intersite response, the off-site inverse response is \(- \ell_{i}\chi_{ij}^{0}\ell_{j}\), where \(\ell_{i} = \left( \chi_{ii}^{0} \right)^{- 1}\). The local factors in RSA are inverse on-site susceptibilities and in general differ from the exchange splitting divided by the moment. The approximation requires the intersite response to be small compared with the on-site response.

For the rank-one interaction, two quantities per Fe suffice to calculate the response of the atomic moments. One is the total spin density on Fe. The other is the combination of orbital spin densities that couples to the fitted field. We use these same two quantities for RSA and for the full inversion.

Let \(A_{0} = d^{- 1} - I\). For a prescribed change of the atomic moment, \(L\) gives the orbital changes that minimize the local energy, so \(PL = 1\). To first order in \(v\) we obtain

\begin{equation*}
\fitwidth{0.88\columnwidth}{$\displaystyle X^{\mathrm{RSA}} = L^{\dagger}A_{0}L - L^{\dagger}d^{- 1}vd^{- 1}L.$}\tag{14}
\end{equation*}

At second order, the field from neighboring atoms also changes how the spin density is distributed within each atom.

\subsection*{E. Varying the strength and direction of the exchange fields}

We vary both the strength and the direction of the Fe exchange fields. Equation~(19) gives the contribution from the five \(d\) orbitals on each Fe. We divide the remaining field between the two sites. Each Fe orbital follows its own site, and an O orbital carries equal weight on both sites. For a matrix element connecting two orbitals we average their weights.

In the collinear Hamiltonian the two Fe fields already have opposite signs. To specify their directions by unit vectors \(\mathbf{e}_{i}^{B}\), we reverse the sign of the second matrix. The resulting matrices obey \({\tilde{B}}_{1} - {\tilde{B}}_{2} = B\). With a common scale factor \(x\) and Pauli matrices \(\boldsymbol{\sigma}\), the Hamiltonian becomes

\begin{equation*}
\fitwidth{0.88\columnwidth}{$\displaystyle H\left( \mathbf{k} \right) = H_{0} - x\sum_{i = 1,2}^{}{\tilde{B}}_{i}\left( \mathbf{e}_{i}^{B} \cdot \boldsymbol{\sigma} \right).$}\tag{15}
\end{equation*}

For \(\mathbf{e}_{1}^{B} = \hat{\mathbf{z}}\), \(\mathbf{e}_{2}^{B} = - \hat{\mathbf{z}}\) and \(x = 1\) we recover Eq.~(1). Let \(\phi\) be the angle between the fields and \(\Omega\) the electronic grand potential per magnetic cell. Following Ref.~{[}34{]}, we write the free energy per Fe as

\begin{equation*}
\fitwidth{0.88\columnwidth}{$\displaystyle F\left( x,\phi,T_{e} \right) = \frac{1}{2}\left\lbrack \Omega\left( x,\phi,T_{e} \right) + \mu N + \frac{x^{2}}{2}\sum_{i = 1,2}^{}\mathcal{Q}_{i} \right\rbrack,$}\tag{16}
\end{equation*}

where \(\Omega = - k_{B}T_{e}\sum_{n\mathbf{k}}^{}\ln\left\lbrack 1 + e^{\left( \mu - \epsilon_{n\mathbf{k}} \right)/k_{B}T_{e}} \right\rbrack/N_{k}\). We choose the positive coefficients \(\mathcal{Q}_{i}\) so that the energy is stationary with respect to each field strength in neutral AFM-II at 100 K.

At each angle we minimize \(F\) with respect to \(x\). To study how exchange varies with the moment, we also perform collinear calculations at fixed \(x\). We replace \(B_{i}\) by \(xB_{i}\) in Eq.~(6) and recalculate the Green functions for the new field, keeping the spin-independent hopping unchanged.

\section*{III. ELECTRONIC STRUCTURE AND MAGNETIC MOMENTS}

Figure~1 shows the reference bands and their orbital character. The FeO Hamiltonian is insulating, with an indirect gap of 1.664 eV. The spin moments of the two Fe sublattices are \(+ 3.642\) and \(- 3.645\,\mu_{B}\); the oxygen spin moments are below \(0.003\,\mu_{B}\). This large Fe polarization is consistent with a high-spin Fe\(^{2 +}\) ion modified by covalency. For comparison, the experimental moment tabulated by Fischer \emph{et al.} is \(3.32\,\mu_{B}\) {[}7{]}, including the orbital contribution. Diffraction on a nearly stoichiometric multiphase specimen also gives a larger principal moment component {[}15{]}. The calculated spin moment should not be identified directly with either measured total moment.

The valence-band maximum is mainly Fe \(t_{2g}\) (77\%) with O \(p\) admixture (23\%). The conduction-band minimum is predominantly Fe \(s\) in this Wannier Hamiltonian. Neither band edge has significant \(e_{g}\) character. This ordering of the band edges agrees qualitatively with the screened-exchange calculation by Gillen and Robertson {[}35{]}, although their calculated gap is larger. The optical gap in Fe\(_{0.93}\)O is about 1 eV near room temperature {[}11{]}, whereas the band calculation gives the indirect gap. Spectroscopic estimates of the charge-transfer and Coulomb energies also indicate substantial correlations {[}36, 37{]}.

The nearest Fe--O scalar hopping has a dominant \(\sigma\)-like amplitude of 1.29 eV and two \(\pi\)-like amplitudes of 0.70 and 0.62 eV, obtained from the \(d\)--\(p\) hopping block. The large \(\sigma\) hopping between Fe \(e_{g}\) and O \(p\) orbitals favors superexchange along the straight Fe--O--Fe bond.

Oxygen can respond to Fe rotations despite its very small static moment. Its on-site bare transverse susceptibility is about \(0.125\,{\mathrm{eV}}^{- 1}\) in the adopted moment units, compared with \(1.13\,{\mathrm{eV}}^{- 1}\) on Fe.

OpenMX and VASP also give an insulating AFM-II state with a large Fe moment and little spin polarization on O. The gaps are 1.890 eV in OpenMX and 1.657 eV in VASP. Even for the same OpenMX wave functions, the Fe moment changes from \(3.80\,\mu_{B}\) in the Mulliken analysis to \(3.58\,\mu_{B}\) in the Löwdin basis. The VASP moment inside the Fe sphere is \(3.647\,\mu_{B}\). The OpenMX states at the valence edge and the charge removed on hole doping in VASP both have mainly Fe \(t_{2g}\) character with an O \(p\) admixture.

\begin{figure*}[t]
\centering
\includegraphics[width=\linewidth]{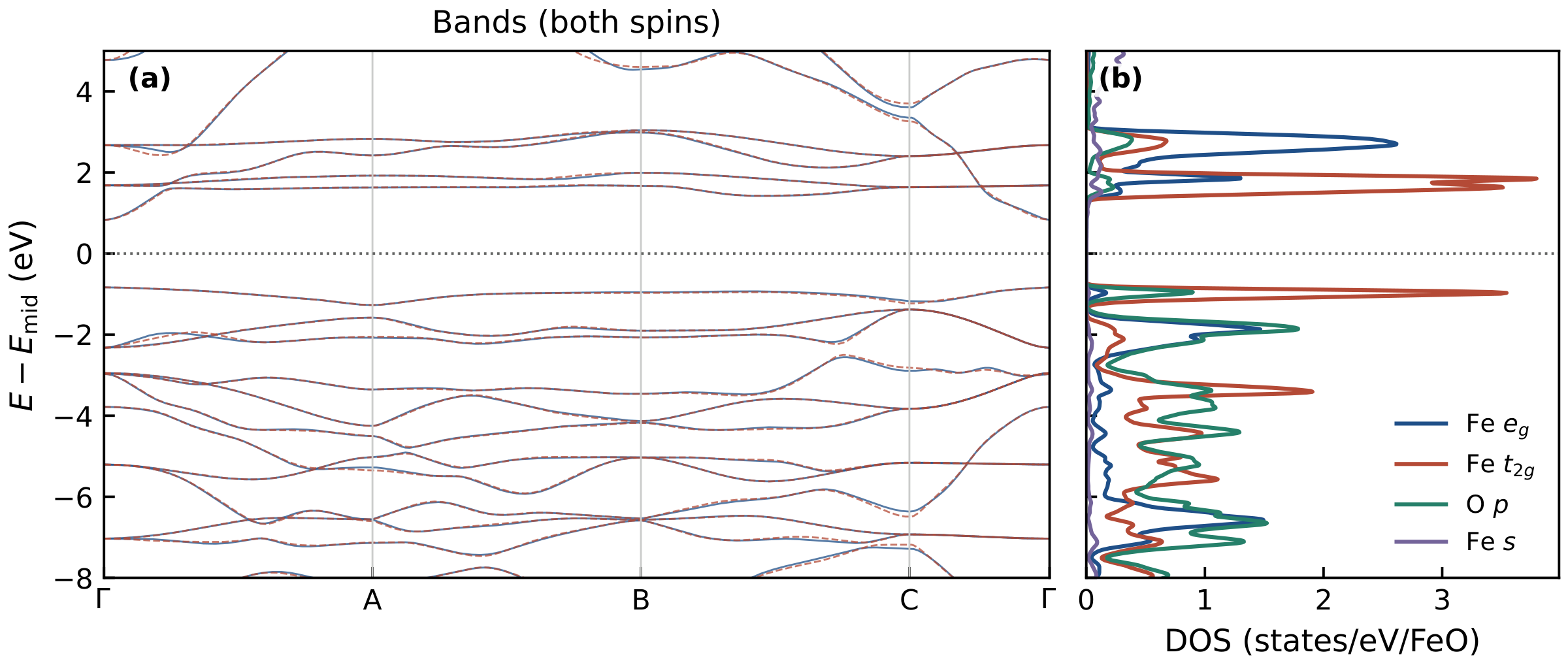}
\caption{(a) Electronic bands of neutral AFM-II FeO for both spin channels. A, B and C denote \((1/2,0,0)\), \((1/2,1/2,0)\) and \((1/2,1/2,1/2)\) in magnetic reciprocal coordinates. (b) Orbital-projected density of states per FeO formula unit, calculated on a \(24^{3}\) mesh with 0.05 eV Gaussian width for display. Energies are measured from the middle of the neutral gap.}
\end{figure*}

\section*{IV. EXCHANGE AND ORBITAL RESPONSE IN STOICHIOMETRIC \protect\FeOname}

\subsection*{A. Local exchange and orbital contributions}

Table~I compares our exchange calculations with previous theoretical and experimental estimates. For the QE Wannier Hamiltonian, local RPT and magnetic RKKY agree within 0.4\% for the dominant second-neighbor interaction and give the same signs and similar magnitudes for the weaker interactions. The 1985 neutron fit includes spin--orbit and magnetoelastic interactions; conversion to Eq.~(5) gives \(J_{2} = - 3.639\) meV for \(S = 2\). The difference from our exchange persists after this conversion.

\begin{table*}[t]
\caption{Exchange in FeO (meV), in the ordered-pair unit-vector convention of Eq.~(5). P and AP denote bonds with parallel and antiparallel reference moments. Single reported \(J_{1}\) values are shown in the first column only. The 1978 neutron and Harrison values follow Ref.~{[}7{]}; the 1978 fit gives two NN values without assigning them to P and AP. The 1985 fit uses a trigonal distortion and is converted using \(J_{ij} = - S^{2}h\nu_{ij}\) with spin \(S = 2\), frequency \(\nu_{ij}\) and Planck constant \(h\) satisfying \(h \times 1\, \mathrm{THz} = 4.13567\) meV. The Korotin spin-Hamiltonian value is converted using \(- S^{2}\mathcal{J}_{ij}/2\). The OpenMX and VASP results refer to the respective insulating Hamiltonians at 100 K with \(12^{3}\) electronic and \(6^{3}\) magnetic meshes for the complete \(d,s\) inverse response.}
\centering\small\setlength{\tabcolsep}{10pt}
\fitwidth{\linewidth}{\begin{tabular}{@{}lccc@{}}\toprule
\textbf{Method} & \(J_{1}^{P}\) \textbf{or} \(J_{1}\) & \(J_{1}^{AP}\) & \(J_{2}\) \\\midrule
Neutron fit (1978) {[}4{]} & \multicolumn{2}{c}{1.04, 1.84} & $-3.240$ \\
Neutron multilevel fit (1985) {[}5{]} & $2.812$ & $1.820$ & $-3.639$ \\
Harrison {[}6{]} & $-2.99$ & --- & $-1.56$ \\
Fischer \emph{et al.}, magnetic force theorem {[}7{]} & $-0.65$ & --- & $-3.17$ \\
Fischer \emph{et al.}, total energy {[}7{]} & $0.48$ & --- & $-3.50$ \\
Korotin \emph{et al.} {[}8{]} & --- & --- & $-4.20$ \\
Magnetic RKKY, same Hamiltonian (TB2J) & $0.314$ & $-0.229$ & $-10.809$ \\
Local RPT & $0.327$ & $-0.235$ & $-10.851$ \\
Symmetric nonlocal RPT & $-3.462$ & $4.816$ & $-8.218$ \\
Fe-controlled hopping, relaxed O & $0.751$ & $0.779$ & $-9.726$ \\
Reconstructed atomic \(d\) operator & $1.237$ & $0.513$ & $-9.639$ \\
Diagonal orbital inverse response, relaxed & $3.039$ & $4.150$ & $-10.821$ \\
Complete \(d,s\) inverse response, coherent & $-0.502$ & $-1.008$ & $-12.842$ \\
Complete \(d,s\) inverse response, relaxed & $0.731$ & $0.431$ & $-10.368$ \\
RSA, relaxed reduced response at \(T_{e} = 0\) & $0.716$ & $0.417$ & $-10.364$ \\
OpenMX native local field (\(16^{3}\)) & $1.929$ & $0.307$ & $-9.397$ \\
OpenMX Löwdin local field (\(16^{3}\)) & $0.672$ & $0.313$ & $-6.314$ \\
VASP augmentation alone (\(12^{3}\), 24 bands) & $0.907$ & $0.860$ & $-7.215$ \\
VASP spatial field (\(12^{3}\) k/q, 24 bands) & $2.080$ & $1.629$ & $-5.736$ \\
VASP spatial field (\(7^{3}\) k/q, 144 bands) & $1.859$ & $1.460$ & $-5.510$ \\
OpenMX complete \(d,s\) inverse, relaxed & $1.105$ & $0.216$ & $-6.432$ \\
VASP complete \(d,s\) inverse, relaxed & $1.950$ & $1.367$ & $-6.123$ \\
\bottomrule\end{tabular}}
\end{table*}

The two types of nearest-neighbor bonds have different spin arrangements around them in AFM-II, even in the cubic structure. We find opposite signs for \(J_{1}^{P}\) and \(J_{1}^{AP}\) in the local field-rotation calculation. The experimental 1985 fit instead gives both values ferromagnetic, with a larger \(J_{1}^{P}\), attributed to the trigonal distortion. In our cubic calculation the magnetic order alone makes the two bonds inequivalent.

To separate the orbital contributions to exchange, we split the on-site field into parts \(B_{i}^{\alpha} = \{ P_{i}^{\alpha},B_{i}\}/2\), where the braces denote an anticommutator and \(P_{i}^{\alpha}\) selects \(e_{g}\), \(t_{2g}\) or \(s\) orbitals. The sum over all pairs of orbital groups recovers the local exchange. The \(e_{g}\)--\(e_{g}\) exchange contributes \(- 11.33\) meV to \(J_{2}\), while the other channels reduce its magnitude by 0.48 meV. This orbital dependence is consistent with antiferromagnetic superexchange along the 180\(^{\circ}\) path (Fig.~2).

\begin{figure*}[t]
\centering
\includegraphics[width=\linewidth]{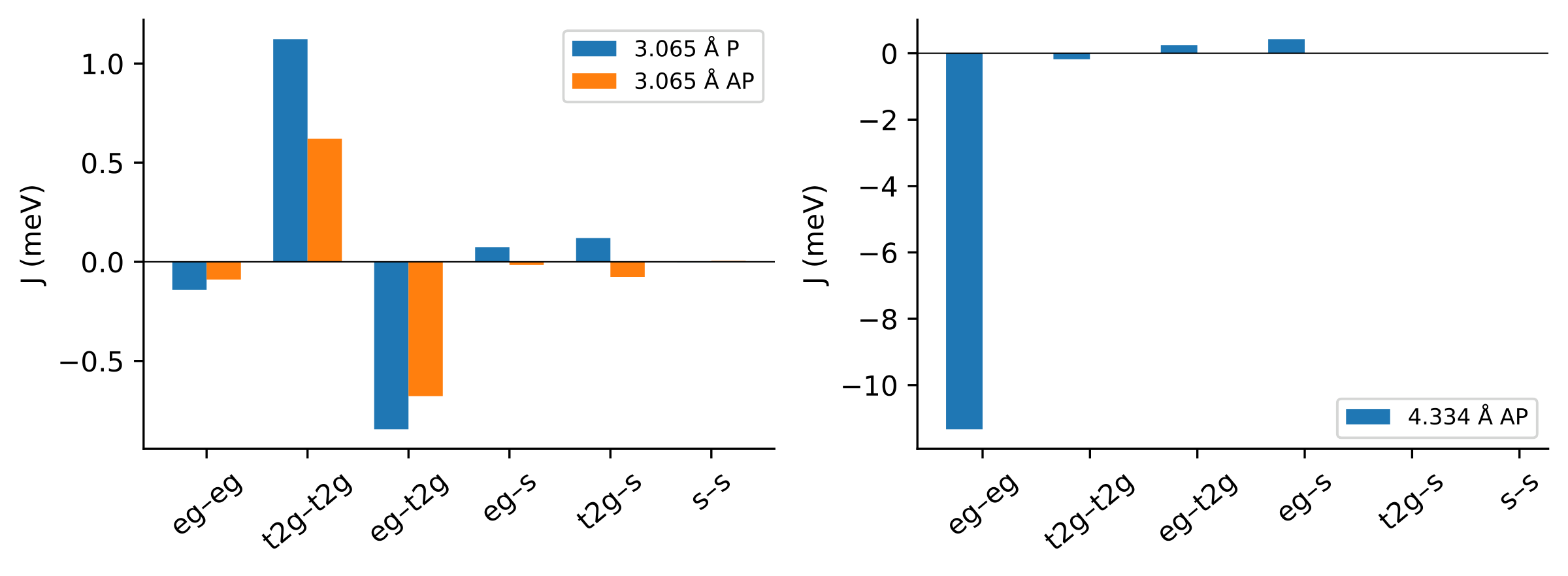}
\caption{Orbital contributions to local exchange. The left panel shows nearest neighbors (P and AP), the right panel second neighbors (AP). Mixed terms contain both orders of the orbital indices. The dominant AFM contribution is \(e_{g}\)--\(e_{g}\) for \(J_{2}\), whereas \(J_{1}\) is the difference of competing terms. The panels use different energy scales.}
\end{figure*}

The \(t_{2g}\)--\(t_{2g}\) contribution to \(J_{1}^{P}\) is \(+ 1.12\) meV and the mixed \(e_{g}\)--\(t_{2g}\) contribution is \(- 0.84\) meV. For the AP bond these values become \(+ 0.62\) and \(- 0.68\) meV. The near cancellation makes \(J_{1}\) sensitive to small changes in either term. Each contribution includes hopping through oxygen.

\subsection*{B. How Fe--O hopping changes under rotation}

The transverse response changes when rotations include the magnetic Fe--O hopping as well as the on-site Fe fields. Assigning each magnetic hopping symmetrically to the two endpoints and sharing the oxygen rotation among neighboring Fe atoms gives \(J_{1}^{P} = - 3.46\) and \(J_{1}^{AP} = + 4.82\) meV. These NN interactions are much larger in magnitude than in the local calculation, and the lowest transverse angular stiffness is negative (\(- 114\) meV per magnetic cell). The largest correction comes from the cross term between the field on Fe and the part of the hopping that rotates with oxygen. The oxygen--oxygen contribution is small.

A magnetic hopping between Fe and O need not originate from a magnetic field on oxygen. For Wannier orbitals \(w_{a}\) and \(w_{b}\), a spatially local exchange-correlation field \(B_{\mathrm{xc}}\left( \mathbf{r} \right)\) in the region \(\Omega_{i}\) of atom \(i\) contributes the matrix elements

\begin{equation*}
\fitwidth{0.88\columnwidth}{$\displaystyle B_{ab}^{(i)} = \int_{\Omega_{i}}^{}w_{a}^{*}\left( \mathbf{r} \right)B_{\mathrm{xc}}\left( \mathbf{r} \right)w_{b}\left( \mathbf{r} \right)\, d^{3}r.$}\tag{17}
\end{equation*}

These elements may connect Wannier orbitals centered at different atoms. They should all follow the rotation of the field in region \(\Omega_{i}\). For a magnetic hopping \(B_{il}\) between Fe site \(i\) and oxygen site \(l\), we assign a fraction \(\alpha\) to the oxygen rotation and the remainder to Fe,

\begin{equation*}
\fitwidth{0.88\columnwidth}{$\displaystyle H_{il}^{\mathrm{mag}} = - B_{il}\left\lbrack (1 - \alpha)\mathbf{u}_{i} + \alpha\mathbf{u}_{l} \right\rbrack \cdot \boldsymbol{\sigma},$}\tag{18}
\end{equation*}

where \(\mathbf{u}_{i}\) is the unit rotation direction relative to the signed AFM field, and the Hermitian conjugate hopping is included. The collinear Hamiltonian is the same for every \(\alpha\). For \(\alpha = 0\), the magnetic Fe--O hopping follows Fe. Allowing stable oxygen angles to relax then gives \(J_{1}^{P} = 0.75\) and \(J_{1}^{AP} = 0.78\) meV, and positive transverse stiffness at the sampled nonuniform wavevectors. For the symmetric model \(\alpha = 1/2\), independent oxygen rotations are unstable. The independent-angle Hessian loses stability already at \(\alpha \simeq 0.039\) in this family of perturbations. Stability constrains \(\alpha\) in this model but does not determine the oxygen contribution to the physical magnetic field.

The same argument applies to an atomic Hubbard operator projected onto the Wannier basis. If \(D_{i}\) is the on-site magnetic \(d\) matrix and \(C_{i}\) the magnetic block connecting it to the other orbitals, a trial atomic contribution is

\begin{equation*}
\fitwidth{0.88\columnwidth}{$\displaystyle B_{i}^{\mathrm{at}} = \begin{pmatrix}
D_{i} & C_{i}^{\dagger} \\
C_{i} & C_{i}D_{i}^{- 1}C_{i}^{\dagger}
\end{pmatrix}.$}\tag{19}
\end{equation*}

The additional block on the other orbitals follows the same Fe rotation. We rotate the remaining magnetic operator symmetrically, preserving the collinear Hamiltonian. The reconstructed \(d\) operator gives \(J_{1}^{P} = 1.24\), \(J_{1}^{AP} = 0.51\) and \(J_{2} = - 9.64\) meV (Table~I), with positive ligand and relaxed Fe stiffness on the sampled meshes. Including the weakly split Fe \(s\) orbitals in Eq.~(19) instead gives large inferred contributions on oxygen and an instability. The reconstruction is therefore a model for the strongly spin-split atomic \(d\) field, not a recovery of the original spatial projectors. Figure~3 compares the exchange and the oxygen and full angular stiffnesses as \(\alpha\) varies. The Supplemental Material gives the orbital decomposition and the check of RPT against finite-angle energies.

\begin{figure*}[t]
\centering
\includegraphics[width=\linewidth]{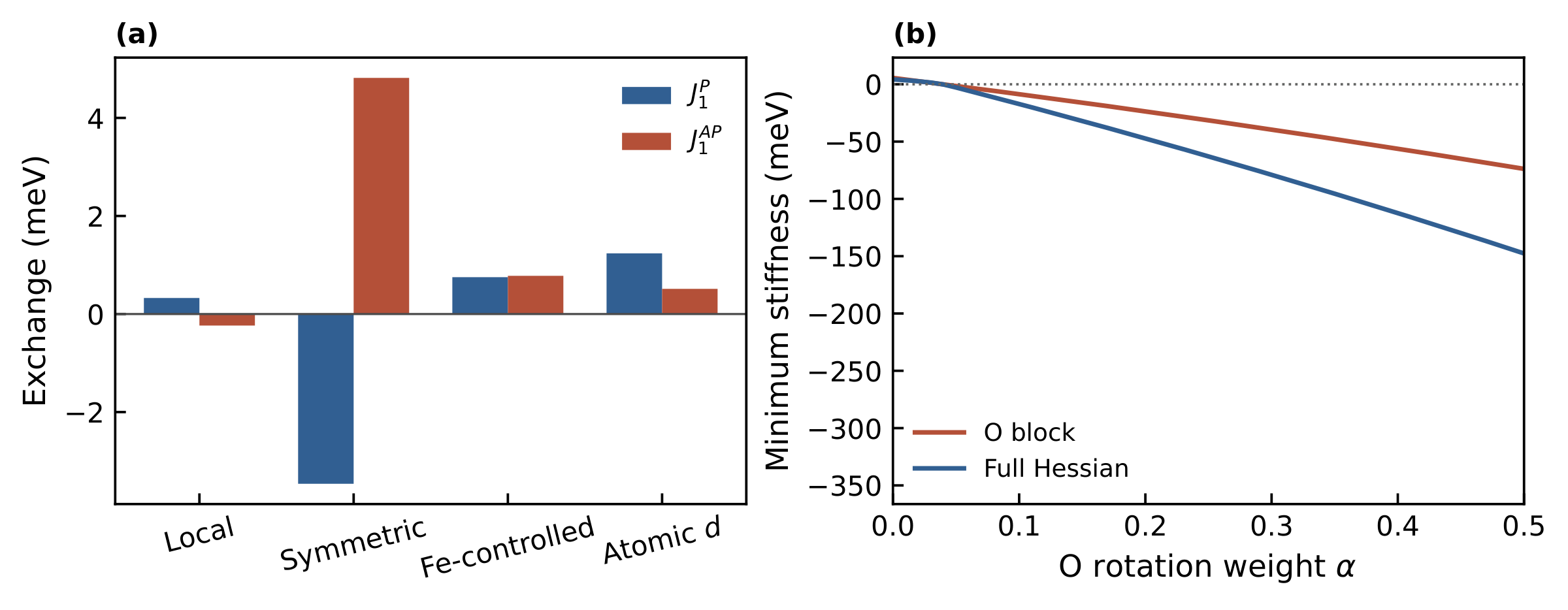}
\caption{(a) NN exchange for the local, symmetric, Fe-controlled and reconstructed atomic \(d\) operators. (b) Minimum stiffness of the independent Fe--O angle Hessian (excluding the uniform mode) and oxygen block versus the fraction \(\alpha\) of magnetic Fe--O hopping assigned to O. The collinear Hamiltonian is the same for every rotation. The Hessian scan uses a \(12^{3}\) electronic and \(6^{3}\) magnetic mesh.}
\end{figure*}

The Fe moments and spin-independent hopping are identical in all these calculations. The values of \(J_{1}\) differ because the collinear Hamiltonian tells us the size of each magnetic hopping but does not tell us which local field it follows.

\subsection*{C. Orbital spin densities and the stability of AFM-II}

We now compare the cost of rotating the field with the cost of rotating the moment for the same fitted interaction \(I\). The moment (\(A^{M}\)) and field (\(A^{B}\)) stiffness matrices in moment coordinates are

\begin{equation*}
\fitwidth{0.88\columnwidth}{$\displaystyle A^{M} = \left( \chi^{0} \right)^{- 1} - I,\quad\quad A^{B} = I - I\chi^{0}I.$}\tag{20}
\end{equation*}

With \(I\mathbf{m} = \mathbf{b}\), a common rotation costs no energy in either calculation. The two energies can differ when the rotation varies from cell to cell. In the diagonal-orbital calculation, for example, rotating the fields and rotating the moments give \(J_{2} = - 10.73\) and \(- 11.27\) meV, respectively. Both give a negative transverse stiffness at \(\mathbf{q}_{*} = (1/2,1/2,0)\) in magnetic reciprocal coordinates.

At this wave vector the fields induced by the Fe rotations nearly cancel on oxygen. In the diagonal \(d\) model with relaxed Fe \(s\) polarization, the norm of the induced oxygen spin density is \(5 \times 10^{- 5}\) for a normalized soft Fe mode, compared with 0.0351 for uniform relative sublattice rotation. After refitting the Fe field to a common rotation, holding the oxygen spin density fixed changes \(J_{2}\) from \(- 11.27\) to \(- 20.54\) meV, but the soft-mode stiffness remains \(- 1.158\) meV/\(\mu_{B}^{2}\).

\begin{table}[t]
\caption{Lowest transverse stiffness at \(\mathbf{q}_{*}\) in meV/\(\mu_{B}^{2}\) when the orbitals on each Fe rotate together. We fit the field to a uniform rotation and use it for both calculations. When the \(d,s\) spin densities can adjust independently, the moment stiffness falls to 0.523 meV/\(\mu_{B}^{2}\).}
\centering\small\setlength{\tabcolsep}{4pt}
\fitwidth{\linewidth}{\begin{tabular}{@{}lcc@{}}\toprule
\textbf{Orbital space} & \textbf{Field rotation} & \textbf{Moment rotation} \\\midrule
Diagonal \(d\) & $-1.160$ & $-1.158$ \\
Complete \(d\) & $0.095$ & $0.225$ \\
Diagonal \(d,s\) & $-1.107$ & $-1.095$ \\
Complete \(d,s\) & $0.523$ & $0.719$ \\
\bottomrule\end{tabular}}
\end{table}

The sign of the stiffness at \(\mathbf{q}_{*}\) depends on whether we include the off-diagonal spin density on Fe (Table~II). Keeping only diagonal elements gives a negative stiffness that varies with the choice of \(d\) orbitals. Including the full matrix restores a positive stiffness for both field and moment rotations. A common change of the local \(d\) basis then leaves the energy of a coherent rotation unchanged. Allowing the orbital spin densities to adjust at fixed Fe moment reduces the stiffness from 0.719 to 0.523 meV/\(\mu_{B}^{2}\).

We also checked how closely the on-site field reproduces a uniform rotation. Including the off-diagonal \(d,s\) elements reduces the relative error from 13.95\% to 1.68\%. The remaining error also depends on the nonlocal field and on how we match the Wannier orbitals of opposite spins.

The rank-one and minimum-norm interactions in Eqs.~(9) and (10) give nearly identical relaxed exchange, \(J_{2} = - 10.368\) and \(- 10.370\) meV. Changing the interaction in directions orthogonal to the reference spin density can nevertheless destabilize the soft mode without violating the uniform rotation identity. The uniform identity constrains only the response to a common rotation.

When all orbital spin densities can adjust, both NN interactions are ferromagnetic and \(J_{1}^{P} > J_{1}^{AP}\). The diagonal model gives the opposite ordering of the two bonds. The dominant \(J_{2}\) changes much less. The zero-temperature contour calculation reproduces the local and relaxed exchange and the positive stiffness of the soft mode obtained from the spectral calculation at 300 K.

For the neutral model, the first-order RSA of Eq.~(14) reproduces \(J_{2}\) almost exactly (Table~III and Fig.~4). The weaker NN exchange differs by about 0.015 meV, and the relative error in \(J_{3}\) is larger. Including paths through a third site and the accompanying change in orbital spin density brings the second-order result close to the full inversion. In magnetic RKKY we rotate the on-site fields and keep their orbital form fixed.

\begin{table}[t]
\caption{Exchange in neutral FeO at \(T_{e} = 0\) in meV. We expand the inverse susceptibility to first and second order and compare with full inversion. All calculations use the same rank-one interaction and allow the orbital spin densities to adjust. The electronic and magnetic meshes are \(12^{3}\) and \(6^{3}\), respectively. P and AP denote parallel and antiparallel moments.}
\centering\small\setlength{\tabcolsep}{4pt}
\fitwidth{\linewidth}{\begin{tabular}{@{}lccc@{}}\toprule
\textbf{Bond} & \textbf{First order} & \textbf{Second order} & \textbf{Full inverse} \\\midrule
\(J_{1}^{P}\) & $0.7157$ & $0.7312$ & $0.7313$ \\
\(J_{1}^{AP}\) & $0.4173$ & $0.4314$ & $0.4314$ \\
\(J_{2}\) & $-10.3643$ & $-10.3682$ & $-10.3682$ \\
\(J_{3}^{P}\) & $0.0251$ & $0.0337$ & $0.0337$ \\
\(J_{3}^{AP}\) & $-0.0322$ & $-0.0245$ & $-0.0245$ \\
\(J_{4}\) & $-0.1914$ & $-0.1977$ & $-0.1977$ \\
\(J_{5}^{P}\) & $-0.0818$ & $-0.0731$ & $-0.0731$ \\
\(J_{5}^{AP}\) & $-0.0791$ & $-0.0712$ & $-0.0712$ \\
\bottomrule\end{tabular}}
\end{table}

\begin{figure}[t]
\centering
\includegraphics[width=\linewidth]{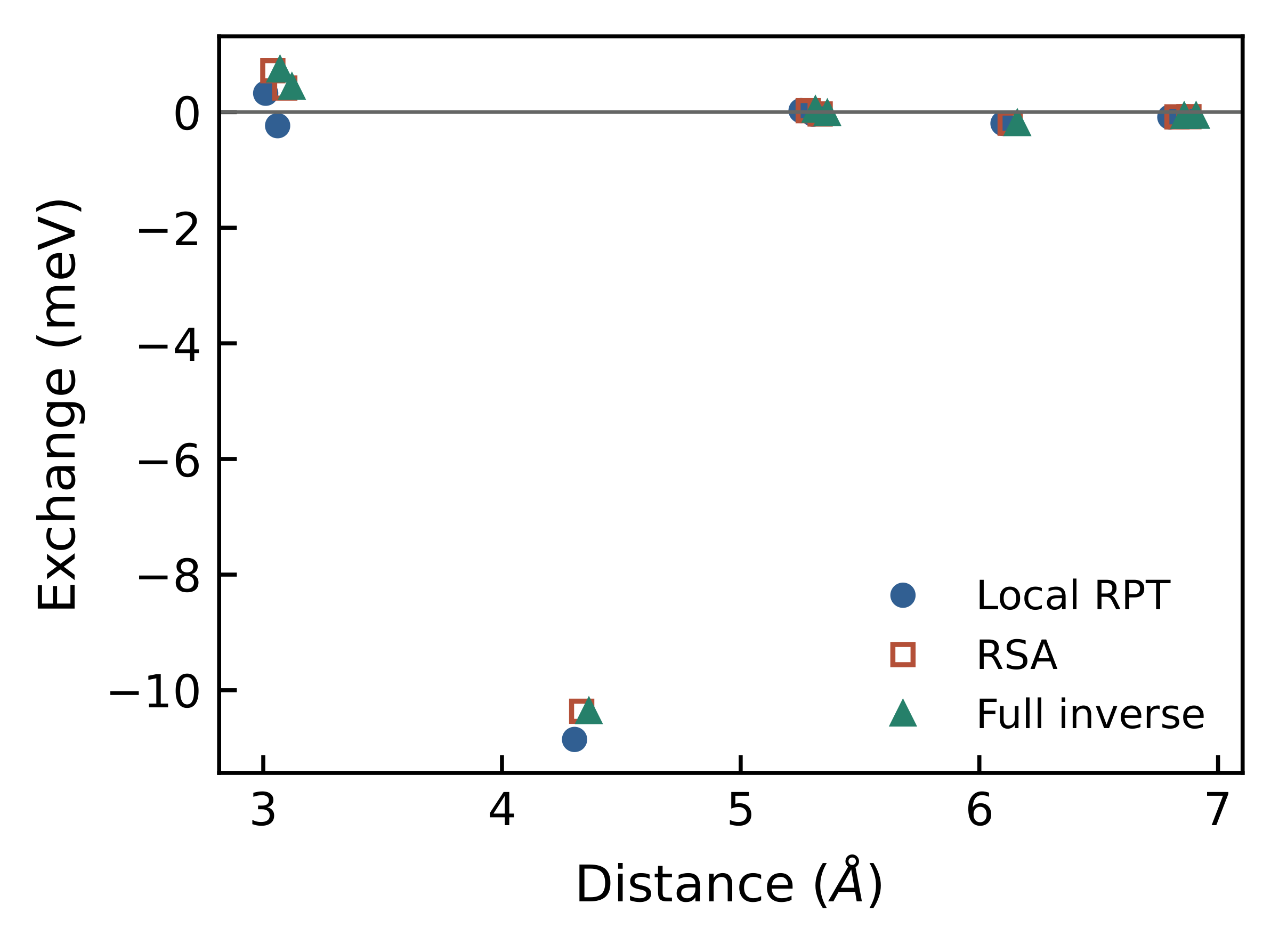}
\caption{Exchange in the first five neighbor shells of neutral FeO from local field rotations, the short-range approximation {[}Eq.~(14){]} and full inversion of the reduced susceptibility. A small horizontal offset separates the P and AP bonds in each shell.}
\end{figure}

\subsection*{D. Independent electronic structures and exchange}

For the same nonorthogonal OpenMX Green function, native JX and JAMES agree within \(2 \times 10^{- 7}\) meV for the tested pairs (Table~I). Defining the local field after Löwdin orthogonalization reduces \(\left| J_{2} \right|\) from 9.40 to 6.31 meV.

In VASP, rotating the interstitial spin-dependent potential together with the nonspherical PAW augmentation gives \(J_{2} = - 5.74\) meV with 24 bands on the \(12^{3}\) mesh and \(- 5.51\) meV with 144 bands on the \(7^{3}\) mesh. Rotating the augmentation alone gives \(- 7.22\) meV. The choice of rotating field thus changes the exchange even at fixed Hamiltonian. Both NN coefficients are FM for the full spatial rotation, as in the multilevel experimental fit. Neither this calculation nor native OpenMX reproduces the opposite NN signs of local QE RPT.

The \(e_{g}\) orbitals account for nearly the same part of \(J_{2}\) in the original OpenMX basis (\(- 11.17\) meV) and in the QE Wannier basis (\(- 11.33\) meV). The exchange obtained from the inverse susceptibility differs more. With all \(d,s\) spin densities included, \(J_{2}\) is \(- 6.43\) meV in OpenMX, \(- 6.12\) meV in VASP and \(- 10.37\) meV in QE.

To understand why the neutral exchange differs, we project the OpenMX and VASP bands onto the same set of 18 orbitals per spin as in QE (five Fe \(d\) and one Fe \(s\) orbital per Fe and three O \(p\) orbitals per O). The spin-averaged hopping between Fe \(e_{g}\) and O \(p\) orbitals is 1.29, 1.32 and 1.34 eV in QE, OpenMX and VASP, respectively. The spin dependence is different. The majority- and minority-spin hopping amplitudes are 1.34 and 1.23 eV in QE, 1.23 and 1.42 eV in OpenMX, and 1.17 and 1.51 eV in VASP. The on-site \(e_{g}\) splittings are 6.39, 7.53 and 6.70 eV.

Along the straight Fe--O--Fe bond, an electron can hop between Fe \(e_{g}\) orbitals directly or via O \(p\) orbitals. For electron energies above the O \(p\) levels, a simple estimate of the oxygen-mediated hopping gives the same sign as the direct hopping in the projected QE Hamiltonian and the opposite sign in OpenMX and VASP. Together with the spin dependence of the Fe--O hopping, this affects the \(e_{g}\) contribution to the exchange. We test this by replacing the corresponding hopping components in the QE Hamiltonian with values extracted from the other two calculations, keeping the electron number and the definition of the rotating field fixed. The two changes reduce \(\left| J_{2} \right|\) from 10.85 meV to 6.69 meV with the OpenMX parameters and to 4.84 meV with the VASP parameters. Including the changes in on-site energies, exchange splittings and spin-averaged Fe--O hopping gives \(J_{2} = - 6.50\) and \(- 5.64\) meV, respectively.

In the two tests that change only the spin-dependent and direct hopping, the QE gap remains 1.664 eV and the Fe moment changes from 3.64 to about \(3.62\,\mu_{B}\). The \(e_{g}\) states controlling superexchange contribute little to either band edge. The gap and total moment can therefore agree across the three calculations even when the exchange differs. The numerical parameters and their dependence on the orbital projection are given in Sec.~S24 of the Supplemental Material.

All three fitted models give a stable neutral AFM-II state. In VASP the stiffness remains positive even if we keep only the diagonal spin densities. With the full matrix and the orbitals free to adjust, the stiffness at \(\mathbf{q}_{*}\) is \(0.769\) meV/\(\mu_{B}^{2}\) in VASP and \(0.523\) meV/\(\mu_{B}^{2}\) in QE.

\section*{V. MAGNETIC CONFIGURATION AND MOMENT FORMATION}

\subsection*{A. Energy and Fe moment as functions of angle}

At each angle between the Fe fields we minimize the free energy over their common amplitude {[}Eqs.~(15) and (16){]}. In neutral FeO at 100 K the mean moment is \(3.788\,\mu_{B}\) for parallel fields, \(3.706\,\mu_{B}\) for perpendicular fields and \(3.644\,\mu_{B}\) for antiparallel fields {[}Fig.~5(a){]}. Cooling to 4.2 K leaves these values unchanged. At 0.10 hole per Fe the moment varies only from about 3.71 to \(3.76\,\mu_{B}\) over the same range of angles.

\begin{figure*}[t]
\centering
\includegraphics[width=\linewidth]{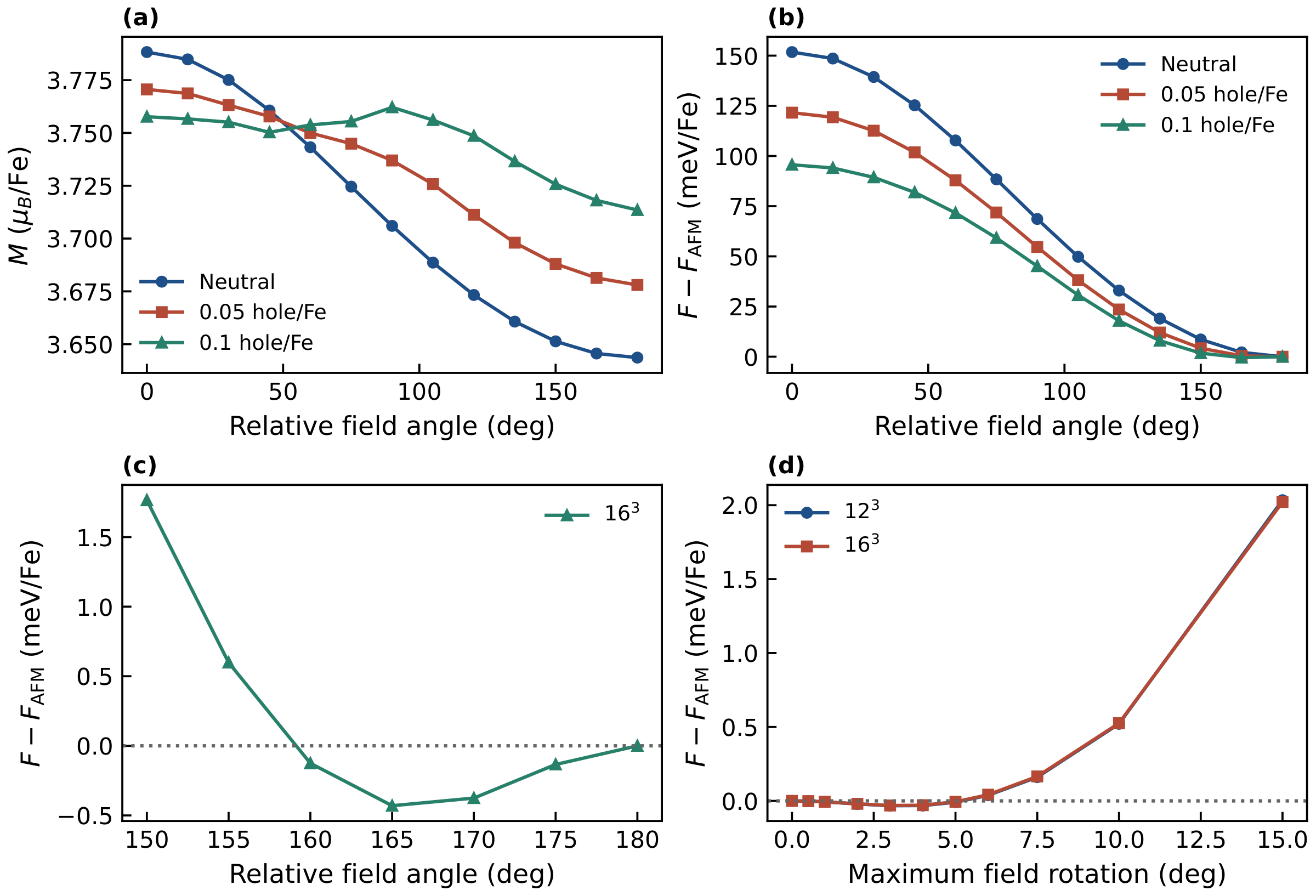}
\caption{Rotation of the two Fe exchange fields at 100 K. (a) Mean moment and (b) free energy relative to the corresponding AFM-II configuration at each filling; \(12^{3}\) mesh. The common field amplitude is relaxed. (c) Fine angular scan near AFM-II at 0.10 hole/Fe on a \(16^{3}\) mesh. (d) Nonuniform rotations at \(\mathbf{q}_{*}\) for 0.10 hole/Fe, with the common field amplitude fixed at its AFM-II optimum. The angle in (d) is the maximum local field rotation rather than the relative sublattice angle. The lines connect the sampled points.}
\end{figure*}

The FM--AFM free-energy difference decreases from 152 meV/Fe in neutral FeO to 122 and 96 meV/Fe at 0.05 and 0.10 hole per Fe {[}Fig.~5(b){]}. We constrain only the fields. On the \(12^{3}\) mesh the angle between the moments differs from that between the fields by at most \({0.64}^{\circ}\).

To examine moment formation, we consider the nonmagnetic limit of Eq.~(16), following Ref.~{[}34{]}. For equal infinitesimal moment magnitudes \(m\) and relative angle \(\phi\), the quadratic energy per Fe is \(a\left( \phi,T_{e} \right)m^{2}/2\), with

\begin{equation*}
\fitwidth{0.88\columnwidth}{$\displaystyle a\left( \phi,T_{e} \right) = \frac{1}{2}\left( X_{11}^{\mathrm{NM}} + X_{22}^{\mathrm{NM}} \right) + X_{12}^{\mathrm{NM}}\cos\phi.$}\tag{21}
\end{equation*}

Here \(X^{\mathrm{NM}}\) is the inverse susceptibility of the spin-averaged Hamiltonian after the internal fields have adjusted. The highest temperature at which \(a\) changes sign defines the Stoner temperature of this model. For both choices of how the magnetic hopping rotates, the FM and AFM-II values differ little compared with the Stoner temperature itself (Supplemental Material). This estimate uses the spin average of the magnetic LDA+\(U\) Hamiltonian without recomputing the nonmagnetic potential.

\subsection*{B. Exchange at fixed field amplitude}

For a constant bilinear interaction \(- \sum_{i \neq j}^{}j_{ij}\mathbf{M}_{i} \cdot \mathbf{M}_{j}\), the exchange between unit vectors is \(J_{ij} = j_{ij}M_{i}M_{j}\). We test this prediction by varying the exchange splitting in AFM-II. At each imposed \(x\) we calculate the Fe moment and the local exchange without minimizing the energy over \(x\).

\begin{figure*}[t]
\centering
\includegraphics[width=\linewidth]{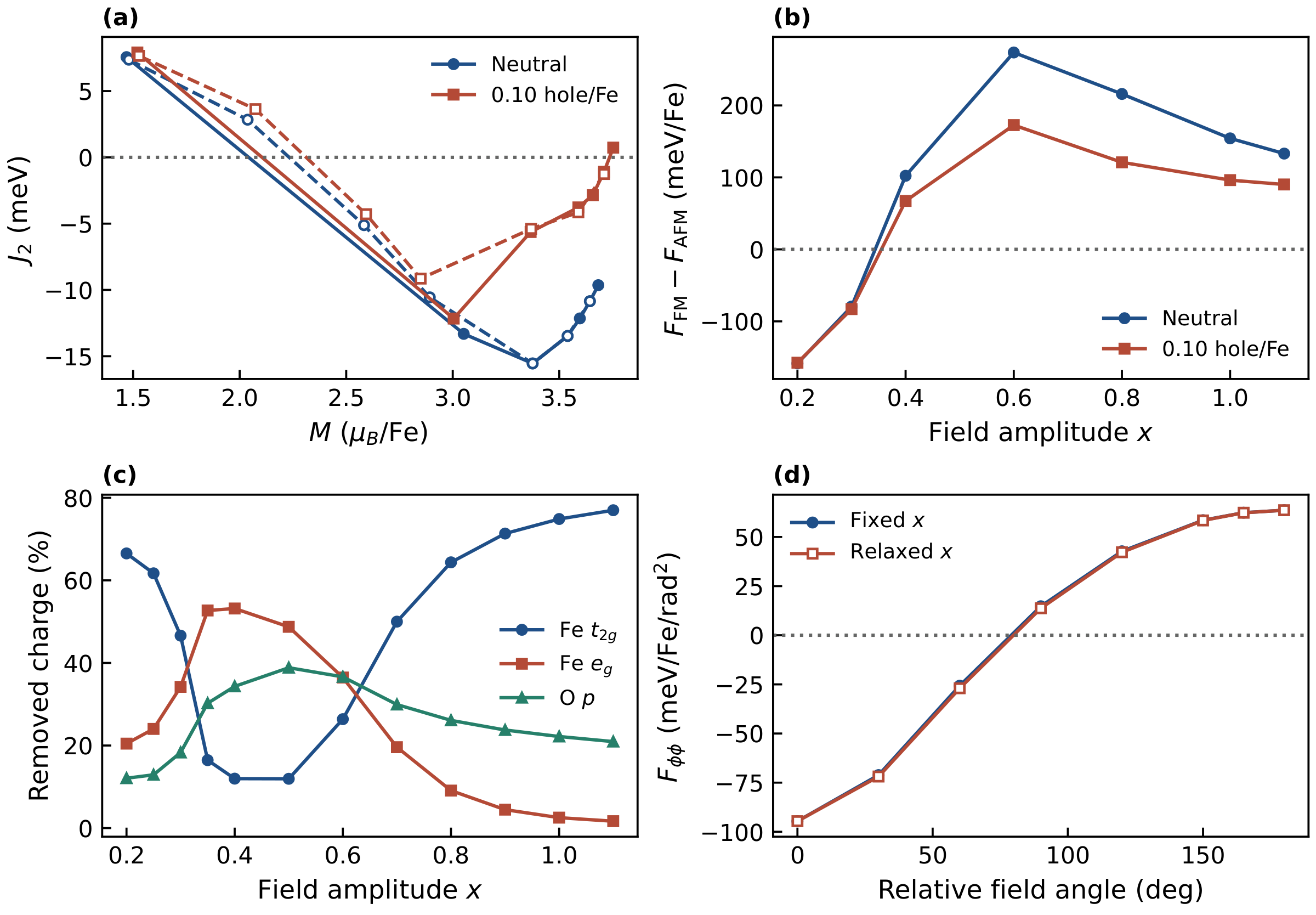}
\caption{Exchange and moment formation at 100 K. (a) Local \(J_{2}\) versus mean Fe moment at imposed field amplitude, neutral and 0.10 hole/Fe. Filled symbols: \(12^{3}\); open symbols: \(16^{3}\) electronic meshes. (b) FM--AFM free-energy difference at the same imposed field amplitude \(x\) (\(12^{3}\) mesh). (c) Orbital distribution of the removed charge at fixed \(x\), for 0.10 hole/Fe (\(16^{3}\) mesh); the small Fe \(s\) contribution is not shown. (d) Collective angular stiffness at the relaxed common amplitude in neutral FeO, before and after relaxation of that amplitude (\(12^{3}\) mesh). This stiffness is a second derivative of Eq.~(16), not an individual bond exchange.}
\end{figure*}

In neutral FeO, reducing \(x\) from 1 to 0.6 decreases the moment from \(3.644\) to \(3.375\,\mu_{B}\), whereas \(J_{2}\) changes from \(- 10.851\) to \(- 15.546\) meV. The ratio \(J_{2}/\left| M_{1}M_{2} \right|\) changes from \(- 0.817\) to \(- 1.365\) meV/\(\mu_{B}^{2}\). Most of the increase comes from the \(e_{g}\)--\(e_{g}\) channel, which changes from \(- 11.33\) to \(- 16.85\) meV, consistent with smaller excitation energies for superexchange. The reference remains insulating over this part of the scan. At still smaller imposed fields the neutral gap closes and the exchange changes sign. At \(x = 0.2\), \(M = 1.48\,\mu_{B}\) and \(J_{2} = + 7.37\) meV on the \(16^{3}\) mesh. The detailed metallic values depend on the Fermi-surface integration. The variation of \(J_{2}\) with \(M\) is shown in Fig.~6(a).

At the same field strength the two alignments can have different moments. In neutral FeO, parallel fields give the lower free energy by 159 meV/Fe at \(x = 0.2\). At \(x = 0.6\), antiparallel fields give the lower energy by 274 meV/Fe {[}Fig.~6(b){]}. The ordering also reverses in the presence of holes. The small preference for FM alignment as the moments first form gives way to AFM-II at the large-moment minimum.

At fixed hole density the orbital character of the removed electrons changes with splitting {[}Fig.~6(c){]}. For 0.10 hole per Fe at \(x = 1\), approximately 75\% of the removed charge has Fe \(t_{2g}\) character and 22\% O \(p\) character. At \(x = 0.4\) these fractions are 12\% and 34\%, and Fe \(e_{g}\) accounts for 53\%. The \(t_{2g}\) contribution to \(J_{2}\) in the doped system falls from \(+ 9.78\) meV at \(x = 1\) to \(+ 0.76\) meV at \(x = 0.6\) (\(16^{3}\) mesh), while the \(e_{g}\) contribution changes from \(- 10.84\) to \(- 7.56\) meV.

When the fields rotate, their common amplitude can also change. At the minimum \(F_{x} = 0\) with \(F_{xx} > 0\), this reduces the angular stiffness. Subscripts denote partial derivatives with respect to \(\phi\) and \(x\),

\begin{equation*}
\fitwidth{0.88\columnwidth}{$\displaystyle F_{\phi\phi}^{\mathrm{rel}} = F_{\phi\phi} - F_{\phi x}^{2}/F_{xx},\quad\quad F_{x} = 0,\quad F_{xx} > 0.$}\tag{22}
\end{equation*}

For neutral FeO at perpendicular fields, the fixed-amplitude and relaxed curvatures are 14.75 and 13.72 meV/Fe/rad\(^{2}\), respectively. The change is small near the equilibrium amplitude {[}Fig.~6(d){]}. This calculation excludes independent changes of the Fe amplitudes and redistribution of the internal orbital spin densities. We retain these variables in the noncollinear response below.

\subsection*{C. Noncollinear exchange and amplitude relaxation}

We now constrain the Fe moment directions to \(\mathbf{e}_{1,2} = \left( \sin\theta,0, \pm cos\theta \right)\). The angle between them is \(180^{\circ} - 2\theta\). We fit the local interaction to the on-site exchange field and solve for the local spin density self-consistently. The remaining magnetic potential is an external field. In the earlier stability calculation we fitted the interaction to a uniform rotation.

As the moments rotate from antiparallel to parallel, their magnitude increases by only 3.7\%. The longitudinal stiffness at \(\mathbf{q}_{*}\) increases from 4.96 to 5.96 eV/\(\mu_{B}^{2}\).

We evaluate Eq.~(12) along the two transverse axes and along each moment. For the longitudinal direction we use the fractional change in moment magnitude. At perpendicular moments the second-neighbor transverse derivatives are \(- 5.29\) meV in the plane and \(- 12.47\) meV perpendicular to it, while the mixed derivative is \(+ 94.67\) meV. The longitudinal derivative is \(+ 337.42\) meV (Fig.~7). With the same out-of-plane derivative, a bilinear interaction would give zero in-plane transverse derivative and a mixed derivative of \(- 12.47\) meV in the adopted local frames.

When the longitudinal stiffness is positive, the moments can lower the cost of a rotation by changing their magnitudes. Writing \(T\) for transverse and \(L\) for longitudinal components, we obtain~{[}17{]}

\begin{equation*}
\fitwidth{0.88\columnwidth}{$\displaystyle X_{\mathrm{rel}}^{TT} = X^{TT} - X^{TL}\left( X^{LL} \right)^{- 1}X^{LT}.$}\tag{23}
\end{equation*}

For perpendicular moments the relative change in amplitude induced by a rotation is only 2--4\%, yet it changes the transverse stiffness by several meV/\(\mu_{B}^{2}\).

\begin{figure*}[t]
\centering
\includegraphics[width=\linewidth]{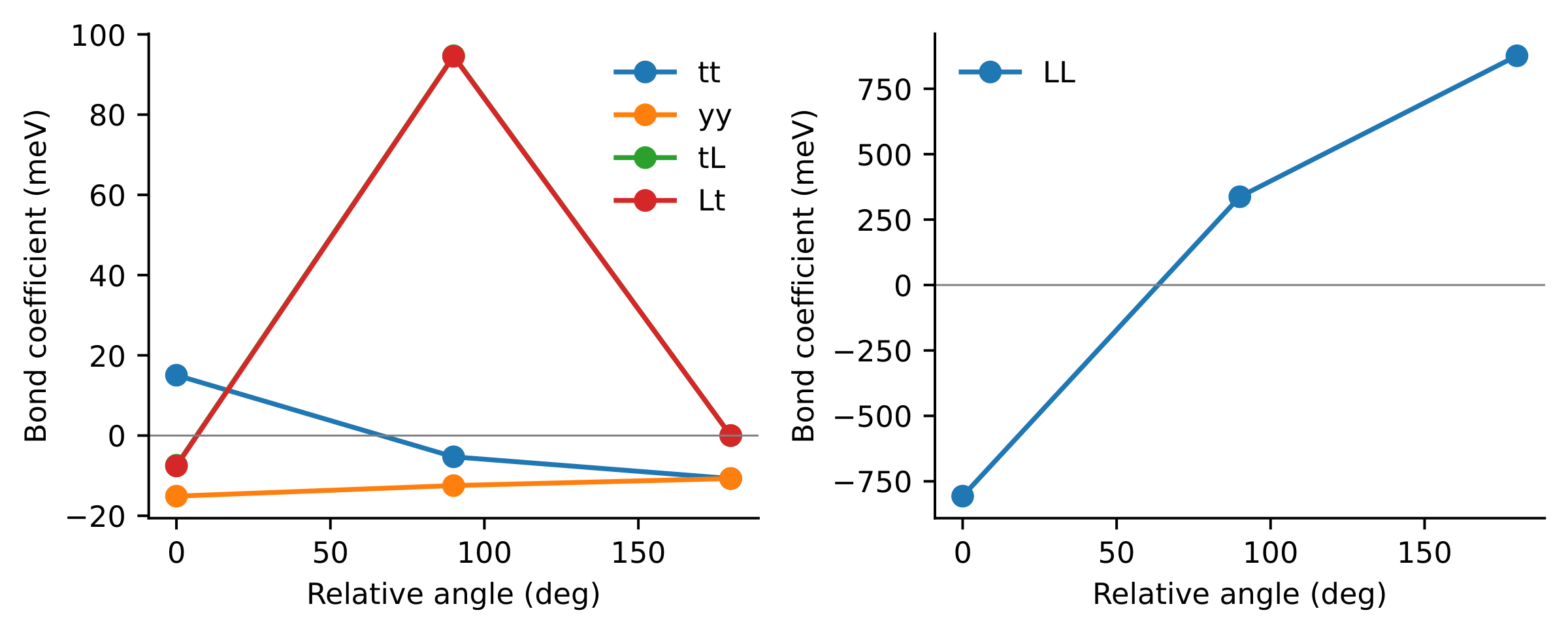}
\caption{Second-neighbor energy derivatives for constrained Fe moments. The transverse directions \(t\) and \(y\) lie in and normal to the plane of the moments, respectively. \(L\) denotes a fractional change in moment magnitude. Mixed derivatives couple a rotation of one moment to a change in the magnitude of the other. Lines connect the calculated angles.}
\end{figure*}

The constraining field also contributes to the torque. Let \(\theta_{i}\) denote an in-plane rotation, \(u_{j}\) a change in moment magnitude and \(\lambda_{i}^{t}\) the component of the constraining field along the tangent \(t\). Changing the magnitude of moment \(i\) changes its torque even at fixed field. The mixed derivative is

\begin{equation*}
\fitwidth{0.88\columnwidth}{$\displaystyle \frac{\partial^{2}F}{\partial\theta_{i}\partial u_{j}} = M_{i}X_{ij}^{tL} + \delta_{ij}\lambda_{i}^{t}.$}
\end{equation*}

For perpendicular moments, including the second term~{[}16, 17{]} changes the mixed angular derivative from 22.44 to 25.78 meV/cell/rad\(^{2}\). Direct differentiation of the rotation energy gives 25.77 meV/cell/rad\(^{2}\). Removing the transverse constraints leaves an unstable mode at each of the three angles tested.

\section*{VI. CARRIER-INDUCED EXCHANGE AND MAGNETIC STABILITY}

We vary the electron number at fixed bond lengths, hopping integrals and Hubbard potential to isolate the effect of band occupation. Let \(\delta n\) be the number of added electrons per Fe. Moving the chemical potential within the neutral gap has almost no effect on exchange. At the QE valence-band edge, holes deplete minority-spin \(t_{2g}\) states {[}Fig.~8(c){]}. The lowest empty states in this Hamiltonian have predominantly Fe \(s\) character. Electron and hole doping therefore modify different electronic transitions.

\begin{figure*}[t]
\centering
\includegraphics[width=\linewidth]{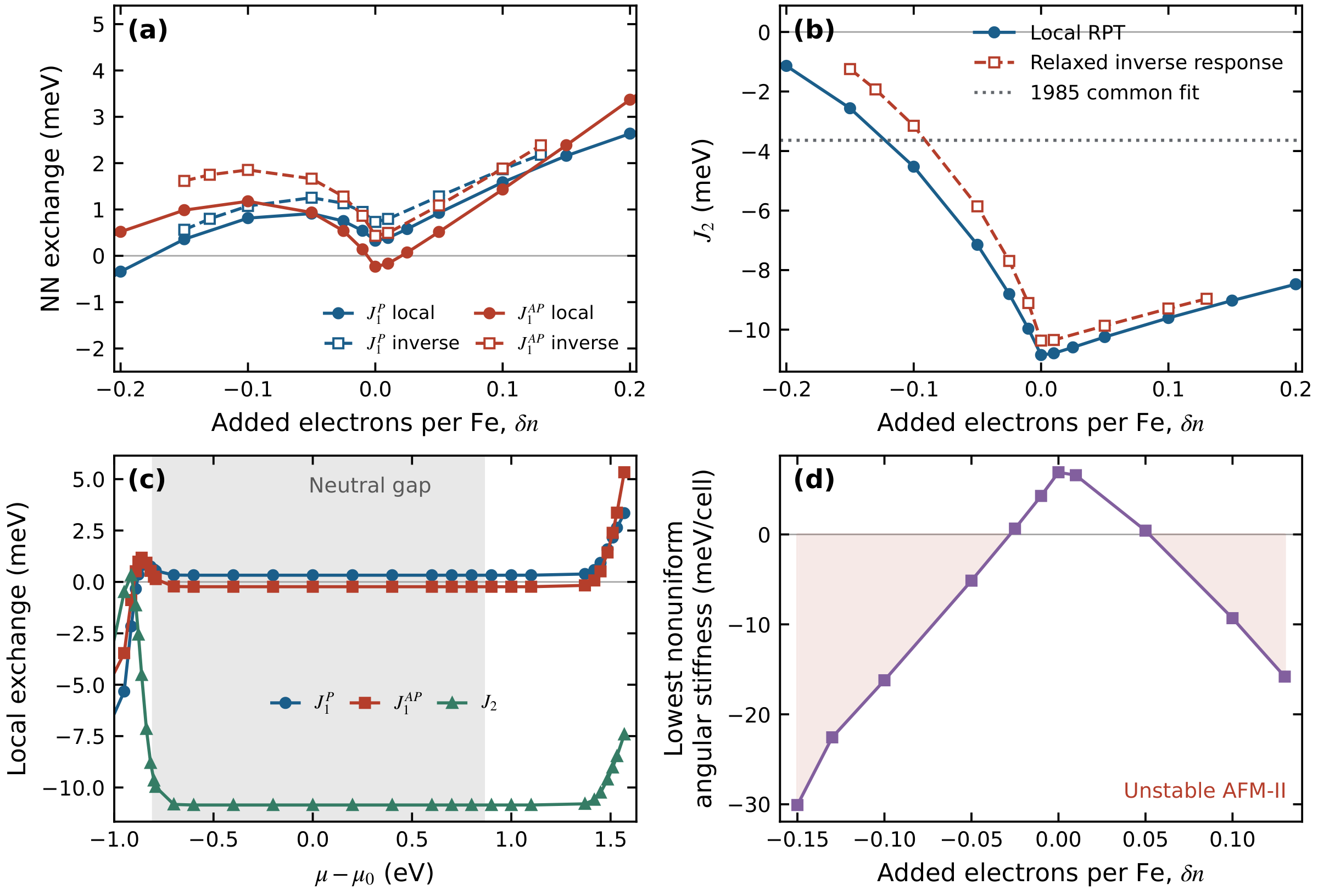}
\caption{Dependence of magnetic exchange and transverse stability on band filling, \(T_{e} = 300\) K. (a) NN exchange for parallel (P) and antiparallel (AP) reference moments, calculated by local RPT and relaxed full-matrix inversion. (b) Second-neighbor exchange. The dotted line gives the single fit to all three neutron samples~{[}5{]}. (c) Local exchange versus chemical potential measured from the neutral chemical potential \(\mu_{0}\); shading marks the neutral band gap. (d) Lowest nonuniform angular stiffness of the relaxed full-matrix model. Negative stiffness means that a rotation lowers the AFM-II energy. Lines connect calculated fillings; \(12^{3}\) electronic mesh, \(6^{3}\) magnetic mesh for inversion.}
\end{figure*}

In the QE calculation at 300 K, hole doping reduces the magnitude of the AFM exchange much more strongly than electron doping {[}Figs.~8(a,b){]}. At 0.10 hole per Fe the local \(J_{2}\) changes from \(- 10.85\) to \(- 4.53\) meV, whereas adding 0.10 electron gives \(- 9.61\) meV. The relaxed full-matrix results are \(- 10.37\), \(- 3.15\) and \(- 9.29\) meV at the corresponding fillings. Both methods give the same electron--hole asymmetry.

The NN interactions can strengthen while AFM \(J_{2}\) weakens. The local AP exchange changes from \(- 0.235\) meV at stoichiometric filling to \(+ 1.18\) meV at 0.10 hole per Fe. The relaxed NN exchanges at this hole concentration are \(J_{1}^{P} = 1.08\) and \(J_{1}^{AP} = 1.85\) meV. Both favor ferromagnetic (FM) alignment. The negative nonuniform stiffness {[}Fig.~8(d){]} shows that AFM-II is unstable at this filling.

The decrease in \(\left| J_{2} \right|\) is mainly due to the \(t_{2g}\) response {[}Fig.~9(a){]}. At 0.13 hole per Fe and 300 K, the local \(J_{2}\) is \(- 3.28\) meV. The \(t_{2g}\)--\(t_{2g}\) contribution changes sign from \(- 0.18\) to \(+ 7.00\) meV, while the \(e_{g}\)--\(e_{g}\) contribution changes from \(- 11.33\) to \(- 10.39\) meV. Mixed orbital terms account for the remainder. The FM sign is consistent with a gain in hopping energy for parallel moments, as in double exchange. Removing minority electrons also increases the Fe moment from 3.64 to \(3.73\,\mu_{B}\) at 0.13 hole per Fe, even as the net AFM interaction weakens.

\begin{figure*}[t]
\centering
\includegraphics[width=\linewidth]{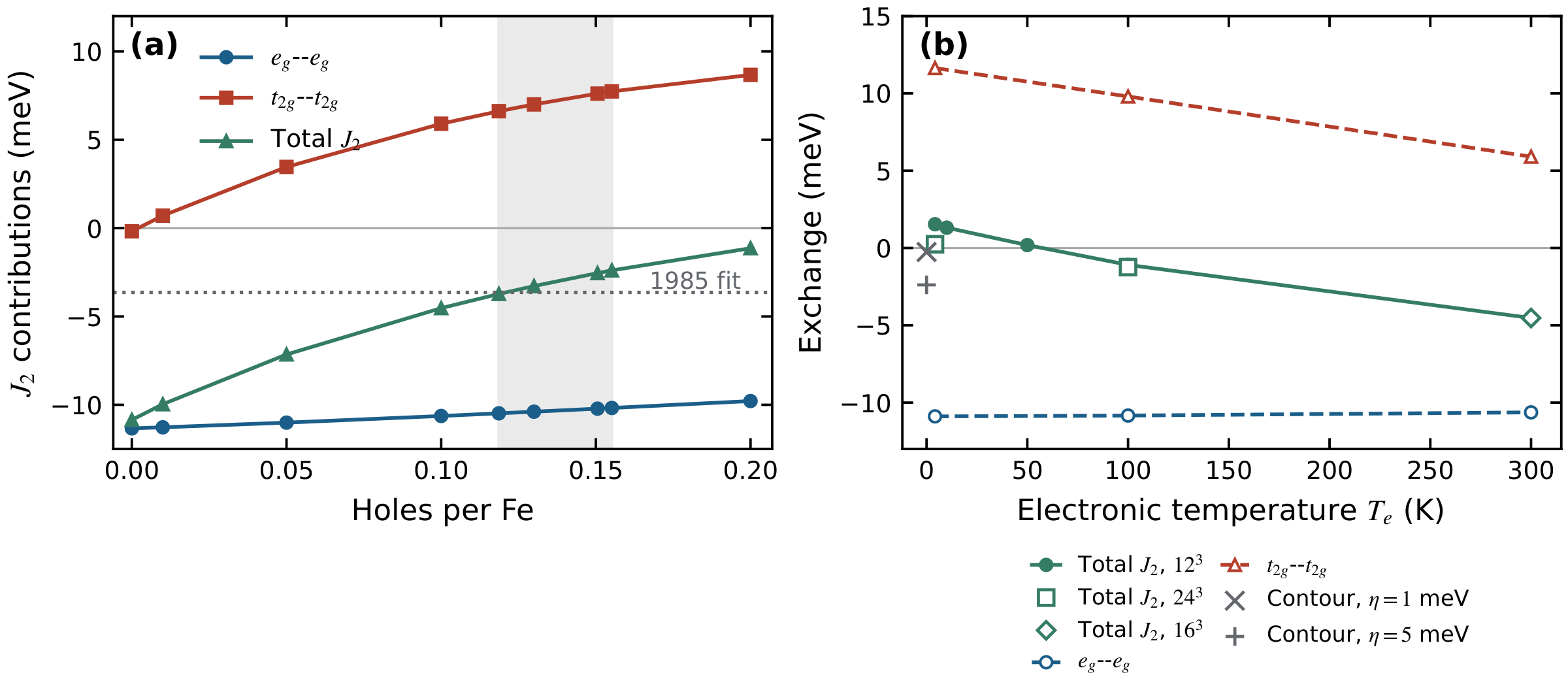}
\caption{Orbital origin of the filling and electronic-temperature dependence of the local \(J_{2}\). (a) Orbital contributions versus hole concentration at 300 K (\(16^{3}\) electronic mesh). The total includes mixed and \(s\) contributions not shown. Shading indicates the formal hole counts of the neutron samples of Ref.~{[}5{]}. (b) At 0.10 hole per Fe, temperature dependence of \(J_{2}\) and of its \(e_{g}\) and \(t_{2g}\) components. The orbital values use the \(16^{3}\) mesh at 300 K and \(24^{3}\) at 100 and 4.2 K. The two contour points at \(T_{e} = 0\) are regulated calculations on the \(24^{3}\) mesh, not extrapolations to zero regulator. Lines connect calculated values.}
\end{figure*}

\subsection*{A. Exchange measured from the band edge}

The density of states near a band edge determines how many carriers enter the band for a given shift of the chemical potential. To compare the three Hamiltonians we measure energy from each neutral valence-band maximum \(E_{v}\) or conduction-band minimum \(E_{c}\). We use \(\varepsilon_{h} = E_{v} - \mu\) for holes and \(\varepsilon_{e} = \mu - E_{c}\) for electrons, so that positive depth lies inside the band. We denote the signed hole population per Fe by \(h = - \delta n\),

\begin{equation*}
\fitwidth{0.88\columnwidth}{$\displaystyle \begin{gathered}h\left( \mu,T_{e} \right) = \frac{N_{0} - N\left( \mu,T_{e} \right)}{2},\\ N\left( \mu,T_{e} \right) = \frac{1}{N_{k}}\sum_{n\mathbf{k}\sigma}^{}f\left( \epsilon_{n\mathbf{k}\sigma} - \mu \right),\end{gathered}$}\tag{24}
\end{equation*}

where \(N_{0}\) is the neutral electron count of the two-Fe cell. Positive \(h\) denotes holes per Fe. At finite \(T_{e}\), \(\mu = E_{v}\) need not correspond to zero holes.

At 100 K the sign change of \(J_{2}\) occurs in a narrow range of hole concentrations, \(h = 0.121\) in QE, 0.110 in OpenMX and 0.115 in VASP {[}Fig.~10(f){]}. At 0.10 hole/Fe, \(J_{2}\) is \(- 1.25\), \(- 0.57\) and \(- 0.91\) meV. Reaching this population requires a depth of 76 meV in QE and about 28 meV in OpenMX and VASP.

The difference is apparent at \(\varepsilon_{h} = 30\) meV. QE gives only 0.0062 hole/Fe and \(J_{2} = - 9.57\) meV. OpenMX and VASP give 0.106 and 0.109 hole/Fe, with \(J_{2} = - 0.19\) and \(- 0.33\) meV, respectively. Despite similar insulating gaps, the three Hamiltonians have different spectral weights near the valence edge.

\begin{figure*}[t]
\centering
\includegraphics[width=\linewidth]{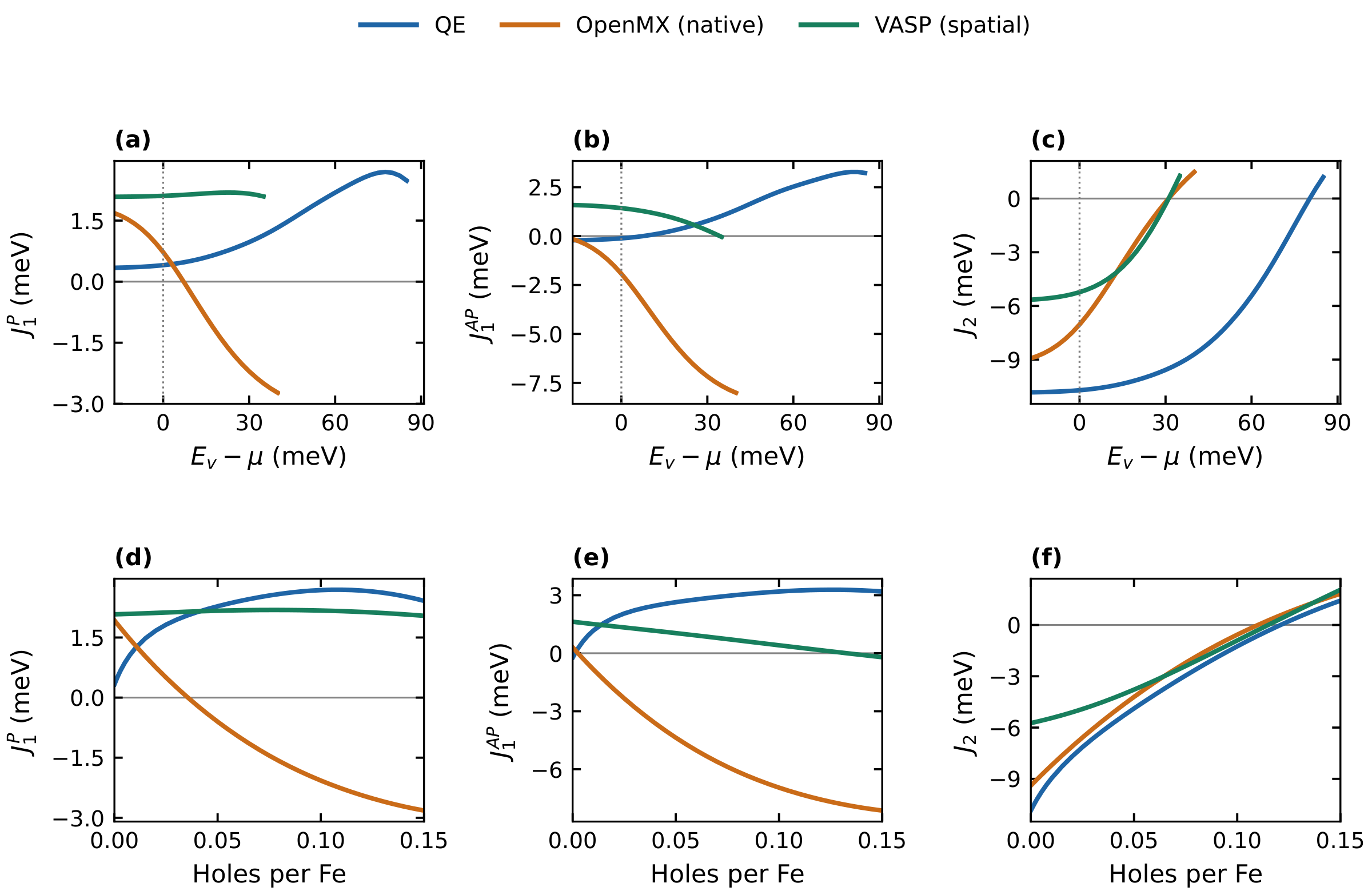}
\caption{Exchange at the valence-band edge of the independent QE, OpenMX and VASP Hamiltonians at \(T_{e} = 100\) K. (a)--(c) Energy dependence measured from each valence-band maximum, with the dotted vertical line at the edge. (d)--(f) The same exchange coefficients versus removed electrons per Fe. The three curves use local Wannier RPT (QE, \(16^{3}\)), the local field in the original JX basis (OpenMX, half-shifted \(16^{3}\)), and full spatial RPT (VASP, \(12^{3}\) k/q, 24 bands). The upper panels show sampled populations up to 0.15 hole/Fe on an energy grid spaced by 2.5 meV near the edge. The lower panels show the hole side of a separate scan of 69 signed populations from \(- 0.15\) to \(+ 0.15\) per Fe.}
\end{figure*}

The NN coefficients have different trends in the three calculations. On adding 0.10 hole/Fe at 100 K, \(J_{1}^{AP}\) changes from \(- 0.23\) to \(+ 3.19\) meV in QE, from \(+ 0.31\) to \(- 6.95\) meV in native OpenMX, and from \(+ 1.63\) to \(+ 0.41\) meV in spatial VASP.

Even at fixed filling, the choice of rotating field matters. At 0.10 hole per Fe, switching to the Löwdin basis in OpenMX changes the sign of \(J_{2}\), giving \(+ 1.09\) meV. In VASP, rotating only the PAW augmentation makes \(J_{2}\) more negative, \(- 3.91\) meV. The Supplemental Material compares these changes with the effects of the integration mesh and the number of bands.

The exchange changes little on first occupying the conduction-band minimum. The three calculations diverge as electrons fill higher conduction states. At 0.10 added electron/Fe the same QE, OpenMX and VASP field-rotation calculations give \(J_{2} = - 9.49\), \(- 3.75\) and \(- 2.57\) meV. The chemical potential is then about 0.635, 1.397 and 0.729 eV above the respective conduction-band minimum. The VASP projection finds that the electrons at this filling predominantly occupy Fe \(t_{2g}\) states, despite the negligible \(t_{2g}\) content at the minimum. The full population, temperature and longer-range exchange curves are given in the Supplemental Material.

\subsection*{B. Electronic temperature and zero-temperature exchange}

Cooling increases the carrier contribution but has almost no effect on the insulating reference {[}Fig.~9(b){]}. At 0.10 hole per Fe, local \(J_{2}\) changes from \(- 4.53\) meV at 300 K to \(- 1.24\) meV at 100 K and about \(+ 0.24\) meV at 4.2 K on the finer meshes. The AFM \(e_{g}\) contribution remains near \(- 11\) meV while the FM \(t_{2g}\) contribution nearly doubles. Only the electronic occupations vary in this calculation.

We also calculate the local exchange with sharp occupations on shifted electronic meshes. At zero temperature the integral in Eq.~(6) can be evaluated on the positive imaginary-time axis. On each mesh we choose the nearest electron count that leaves every degenerate level either full or empty. The neutral result agrees with the complex-energy contour calculation. At 0.05 hole per Fe, the \(32^{3}\) result is \(J_{2} = - 4.38\) meV, and at 0.10 hole per Fe two differently shifted \(32^{3}\) meshes give \(+ 0.23\) and \(+ 0.24\) meV. The separate orbital terms at the latter filling are \(- 10.89\) meV (\(e_{g}\)) and \(+ 11.62\) meV (\(t_{2g}\)). The AFM and FM contributions nearly cancel even without electronic smearing. The sign of the small residual exchange still depends on Fermi-surface integration. The corresponding integration tests and actual sharp-step carrier counts are in the Supplemental Material.

\subsection*{C. Transverse and longitudinal stability at low temperature}

At 100 K we refit the rank-one interaction at each filling and calculate the Fe response throughout the magnetic Brillouin zone. As in the RSA calculation, we retain two variables per Fe. The \(16^{3}\) electronic and \(8^{3}\) magnetic meshes give relaxed \(J_{2} = - 5.56\), \(- 3.23\) and \(+ 0.28\) meV at 0.025, 0.05 and 0.10 hole per Fe, respectively {[}Fig.~11(a){]}.

The lowest transverse mode softens as holes enter the valence band. On the \(24^{3}\) electronic and \(12^{3}\) magnetic meshes the lowest finite-\(q\) angular eigenvalue changes from \(+ 0.05\) meV/cell at 0.025 hole/Fe to \(- 1.10\) meV/cell at 0.030 hole/Fe, near the frustrated wavevector (including its symmetry-related points). At these fillings the relative-sublattice rotation at \(\Gamma\) remains stable. At 0.05 and 0.10 hole per Fe the latter stiffness becomes negative as well {[}Fig.~11(b){]}.

The minimum longitudinal stiffness falls from \(4.96\) eV/\(\mu_{B}^{2}\) in neutral FeO to \(0.18\) eV/\(\mu_{B}^{2}\) at 0.10 hole per Fe on the finer meshes. It stays positive at every hole concentration tested. The moments can therefore lower the energy by rotating while a small change in their magnitudes still costs energy.

Figure~11(c) allows the total charge to vary in the uniform response. We also repeated the \(\Gamma\) calculation at fixed charge for 0.05 added electron per Fe at 100 K. One longitudinal eigenvalue remains negative and the other large and positive (Supplemental Material). The calculation uses the interaction fitted to transverse rotations. The metallic response is still sensitive to the integration mesh, so we cannot infer a concentration for moment collapse.

\begin{figure*}[t]
\centering
\includegraphics[width=\linewidth]{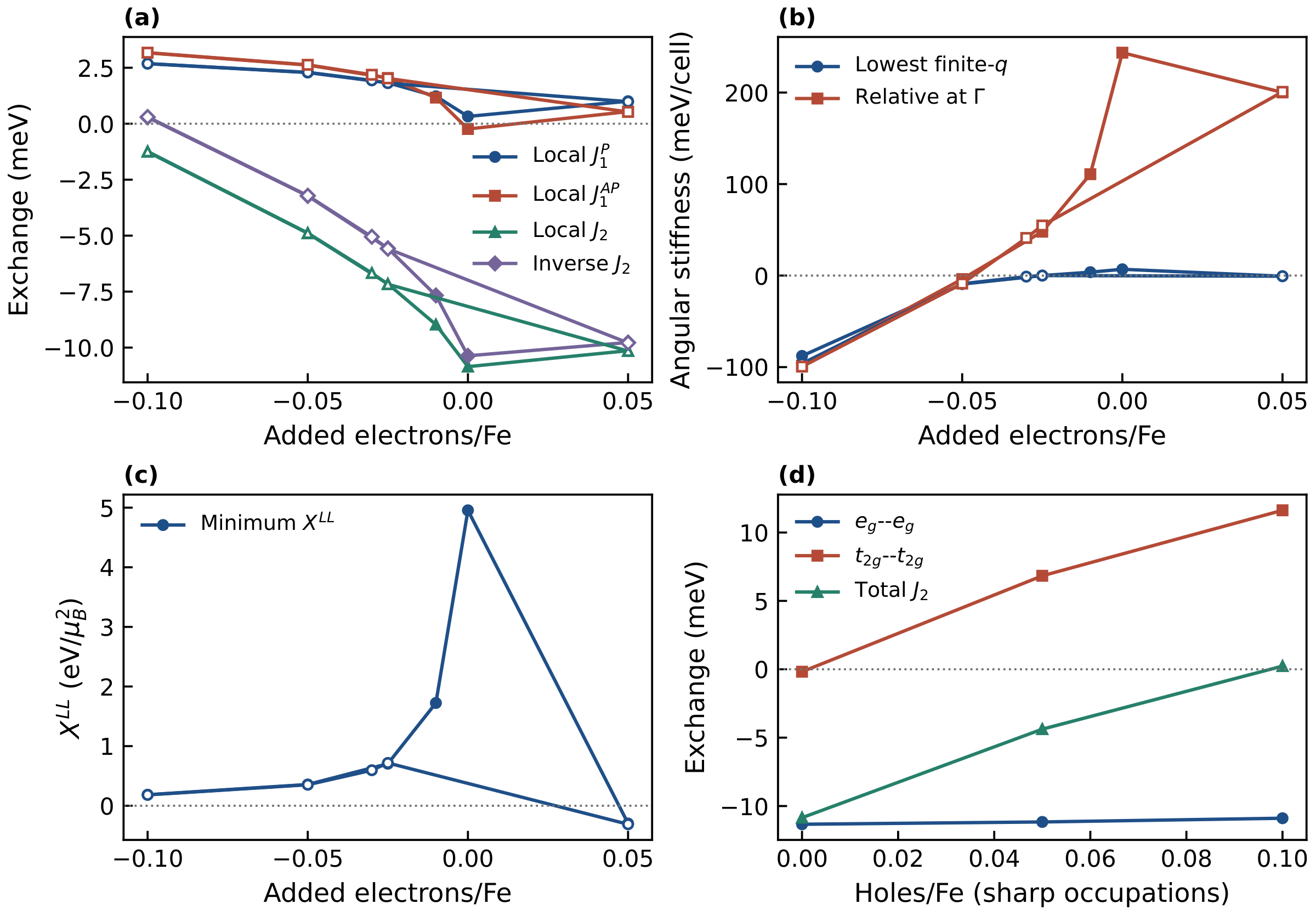}
\caption{Static response at low electronic temperature. (a) Local NN and second-neighbor exchange and relaxed inverse-response \(J_{2}\) at 100 K. (b) Lowest finite-wavevector angular stiffness and the relative-sublattice stiffness at \(\Gamma\) in the relaxed inverse response. (c) Minimum longitudinal inverse-response eigenvalue on the same mesh, without fixing the uniform charge. Filled symbols: \(16^{3}\) electronic and \(8^{3}\) magnetic meshes; open symbols: selected \(24^{3}\) and \(12^{3}\) results. (d) Local \(J_{2}\) and orbital contributions at zero temperature with sharp occupations (\(32^{3}\) shifted mesh for doped states and \(24^{3}\) for neutral). Negative stiffness indicates an instability of the collinear state.}
\end{figure*}

\subsection*{D. How band filling affects the inverse susceptibility}

We calculate the inverse susceptibility at 17 fillings and \(T_{e} = 100\) K using the same \(12^{3}\) electronic and \(6^{3}\) magnetic meshes for all three Hamiltonians. We retain all Fe \(d,s\) spin densities and refit the rank-one interaction of Eq.~(9) at each filling. In OpenMX we use Löwdin orbitals. In VASP we use the normalized all-electron partial wave of the first radial channel inside each PAW sphere.

In all three models the lowest stiffness at finite \(\mathbf{q}\) changes sign between 0.025 and 0.05 hole per Fe. At these fillings \(J_{2}\) still favors antiparallel moments. The energy of a nonuniform rotation depends on all the bonds and on the relative angles between neighboring moments.

At 0.10 hole per Fe, \(J_{2}\) is \(+ 0.45\), \(+ 1.34\) and \(- 1.30\) meV in QE, OpenMX and VASP, respectively. Rotating the two sublattices against each other at \(\Gamma\) lowers the energy in QE and VASP but costs energy in OpenMX {[}Fig.~12(e){]}. In all three calculations the Fe moments grow slightly as holes enter the band.

\begin{figure*}[t]
\centering
\includegraphics[width=\linewidth]{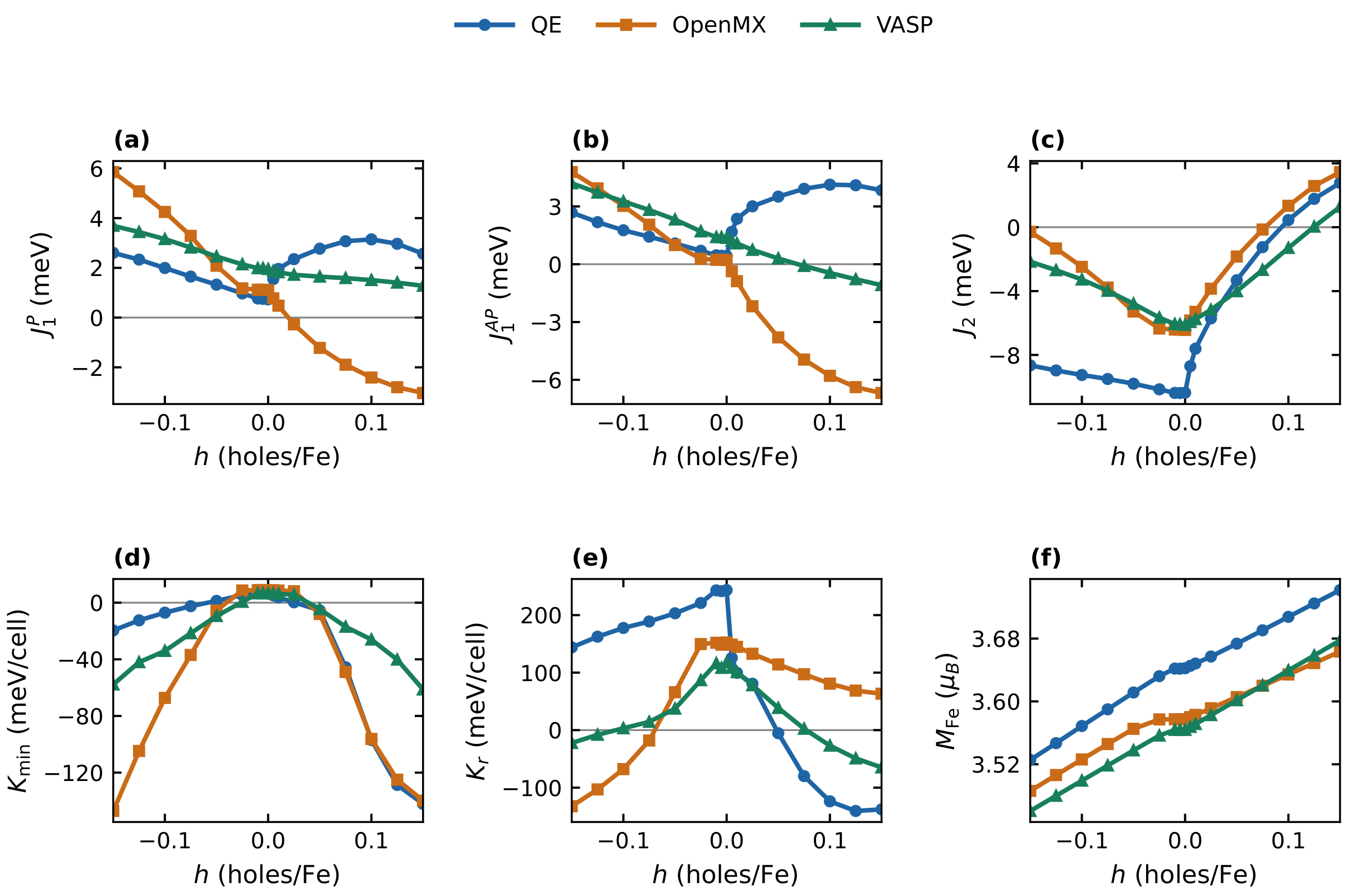}
\caption{Exchange and stability at 100 K in QE, OpenMX and VASP. At each filling we fit the interaction to a uniform rotation and allow the Fe orbital spin densities to adjust. Panels (a)--(c) give \(J_{1}^{P}\), \(J_{1}^{AP}\) and \(J_{2}\). Panel (d) gives the smallest stiffness \(K_{\min}\) at nonzero \(\mathbf{q}\) on the \(6^{3}\) mesh. Panel (e) gives the stiffness \(K_{r}\) for rotating the sublattices against each other at \(\Gamma\). A negative stiffness means the rotation lowers the energy. Panel (f) gives the Fe1 moment using each code's orbital projection. Symbols mark the 17 fillings, with \(h > 0\) for holes and \(h < 0\) for electrons.}
\end{figure*}

The short-range expansion introduces much smaller errors than the differences between the three calculations. Over the 17 fillings, the largest error in \(J_{2}\) falls from 0.092 meV at first order to 0.0067 meV at second order in QE. The Supplemental Material gives the corresponding OpenMX and VASP results.

\subsection*{E. Noncollinear rotations near the instability}

We use Eq.~(16) to follow the energy as the Fe fields rotate away from AFM-II. At 0.10 hole per Fe, the QE energy has a shallow minimum near \(165^{\circ}\), 0.43 meV/Fe below the antiparallel state on the \(16^{3}\) mesh {[}Fig.~5(c){]}.

A rotation with wave vector \(\mathbf{q}_{*}\) mixes spin states at \(\mathbf{k}\) and \(\mathbf{k} + \mathbf{q}_{*}\). Keeping the field amplitude at its AFM-II value, we obtain a minimum when the largest local rotation is about \(3^{\circ}\). The energy gain is 0.031 meV/Fe on the \(16^{3}\) mesh {[}Fig.~5(d){]}. The Fe moments remain close to \(3.71\,\mu_{B}\). For these two rotation patterns the energy varies more weakly with angle than the fitted susceptibility predicts. The fitted model also predicts an instability at a lower hole concentration.

At the same filling we find a shallow minimum in VASP with all field magnitudes fixed and the oxygen fields held in their original directions. The lowest energy sampled is at \(155^{\circ}\), 0.37 meV/Fe below AFM-II. The moment inside the Fe sphere is \(3.72\,\mu_{B}\). In OpenMX the magnetic Fe--O hopping follows Fe and the common field magnitude can adjust. Rotating the fields to \(165^{\circ}\) then raises the energy by 0.81 meV/Fe.

\section*{VII. \protect\Fename{} VACANCIES AND HOLE LOCALIZATION}

Charge neutrality in Fe\(_{1 - x}\)O gives \(2x/(1 - x)\) holes per remaining Fe relative to Fe\(^{2 +}\). The three neutron samples of Kugel \emph{et al.}~{[}5{]} had \(x = 0.056\), 0.070 and 0.072, corresponding to 0.119, 0.151 and 0.155 hole per Fe. If all holes are mobile, the QE model at 300 K gives \(J_{2} = - 3.73\), \(- 2.54\) and \(- 2.39\) meV. The magnitude falls by 36\% over this narrow composition range.

At 4.2 K the measured peaks below 12.4 meV barely shift. A single fit to the three samples gives \(J_{2} = - 3.64\) meV. Cooling the electronic system strengthens the calculated dependence on filling. Moreover, the homogeneous model loses transverse stability well below the formal hole counts of these samples.

To separate the effect of Fe removal from that of carrier occupation, we delete the six Wannier orbitals of one Fe in a \(2 \times 2 \times 2\) magnetic supercell, giving Fe\(_{15}\)O\(_{16}\). All remaining matrix elements are unchanged. Removing Fe without introducing the two compensating holes gives a mean \(J_{2} = - 11.06\) meV. Introducing the holes gives \(- 3.19\) meV, nearly the same as in the vacancy-free cell at the same hole density (\(- 3.189\) meV). With all calculated shells included, AFM-II is unstable in both cells with mobile holes.

Around the vacancy, \(J_{2}\) ranges from \(- 5.46\) to \(- 1.76\) meV and its standard deviation increases from 0.01 meV in the perfect doped cell to 1.10 meV. Scattering from such exchange variations could contribute to the broadening observed by Kugel \emph{et al.} {[}5{]}. A quantitative linewidth requires the disorder-averaged dynamical susceptibility.

\begin{table}[t]
\caption{Local exchange and stability of the frozen vacancy models, Fe\(_{15}\)O\(_{16}\). Exchange and angular stiffness in meV. The lowest nonuniform stiffness includes all discrete exchange coefficients. The insulating localized case uses a scalar shift of 1.5 eV on the selected Fe \(t_{2g}\) orbitals. The calculations do not include self-consistent charge or lattice relaxation.}
\centering\small\setlength{\tabcolsep}{4pt}
\fitwidth{\linewidth}{\begin{tabular}{@{}lcc@{}}\toprule
\textbf{Model} & \(J_{2}\) & \textbf{Min. stiffness} \\\midrule
Stoichiometric, local & $-10.851$ & --- \\
Vacancy, compensated filling & $-11.060$ & --- \\
Perfect cell, itinerant holes & $-3.189$ & $-16.92$ \\
Vacancy, itinerant holes & $-3.194$ & $-17.59$ \\
Vacancy, localized holes & $-10.854$ & $+0.99$ \\
\bottomrule\end{tabular}}
\end{table}

\begin{figure*}[t]
\centering
\includegraphics[width=\linewidth]{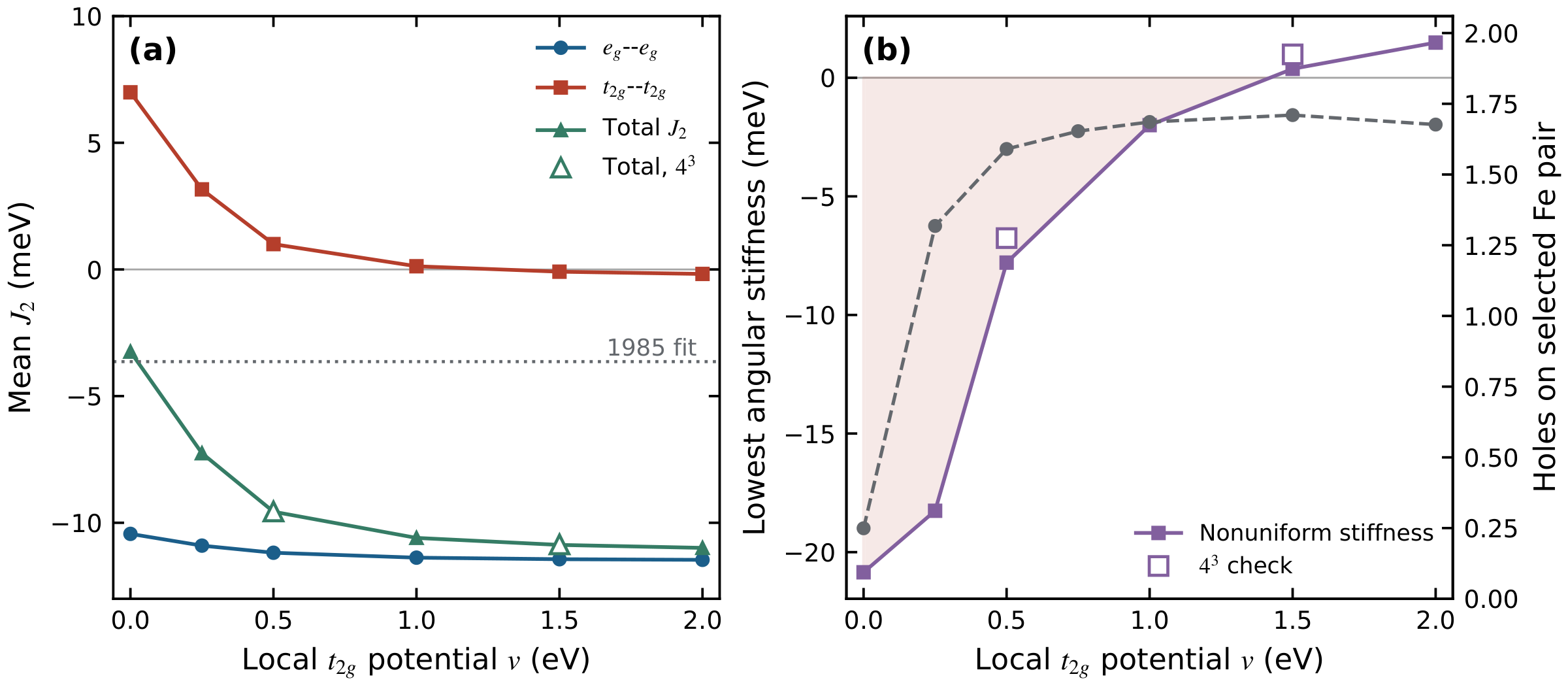}
\caption{Magnetic response to localizing two holes in Fe\(_{15}\)O\(_{16}\). A scalar potential \(v\) shifts the \(t_{2g}\) states of two Fe sites with AP reference moments adjacent to the vacancy; the electron count and magnetic splitting are fixed. (a) Mean \(J_{2}\) and its two principal orbital contributions. (b) Lowest nonuniform angular stiffness (left axis) and the number of removed electrons projected onto the selected Fe pair at the same potential (right axis). Filled symbols: \(3^{3}\) supercell electronic mesh; open symbols: selected \(4^{3}\) checks. The crossing of the stiffness through zero is a stability test for AFM-II in this frozen model, not a calculated phase boundary of wüstite.}
\end{figure*}

To model the hole localization suggested by defect calculations and transport studies {[}2, 3, 10, 11{]}, we add a spin-independent potential to the \(t_{2g}\) orbitals of two Fe atoms adjacent to the vacancy, keeping the number of holes and magnetic splitting fixed. At a shift of 1.5 eV, the two Fe sites accommodate about 1.71 holes. We obtain this number by comparing the two charge densities at the same applied potential. The moment on each increases to about \(4.55\,\mu_{B}\), and the sampled indirect gap reaches 0.90 eV.

The FM \(t_{2g}\) contribution to \(J_{2}\) falls from about 7 meV to nearly zero as the holes localize (Fig.~13). The AFM \(e_{g}\) contribution changes by only about 1 meV. The mean \(J_{2}\) returns to \(- 10.85\) meV, and the spin model becomes stable on the sampled mesh (Table~IV). At an intermediate potential of 0.5 eV the sampled gap is already open (0.18 eV), but the lowest stiffness is still negative. Localizing the holes on Fe sites with parallel moments gives the same trend (Supplemental Material).

\section*{VIII. DISCUSSION}

\subsection*{A. Moment formation, superexchange and itinerant exchange}

The dominant interaction in FeO is the second-neighbor superexchange~{[}7, 8{]}. Its strength depends on the exchange splitting. In the insulator, reducing the splitting strengthens the AFM \(e_{g}\) contribution. In doped FeO it also shifts holes from minority-spin \(t_{2g}\) states to hybridized Fe \(e_{g}\) and O \(p\) states. This shift weakens the FM contribution from the \(t_{2g}\) electrons.

Rotating the moments in FeO changes their magnitude much less than in some configurations of metallic Ni~{[}34{]}. This weak angular dependence is consistent with a large energy gain on forming the Fe moment. Holes lower the longitudinal stiffness, and the large mixed derivatives explain why a small change in magnitude can appreciably lower the energy of a rotation.

\subsection*{B. Nonstoichiometry and the comparison with experiment}

The itinerant-hole model can bring \(J_{2}\) close to the measured value at one composition. It also predicts a strong variation with Fe deficiency, whereas the low-energy neutron peaks barely shift~{[}5{]}. In real wüstite, the magnetic and charge inhomogeneities {[}13, 14{]} involve more than the removal of a single Fe atom. Self-consistent charge and magnetic relaxation in realistic vacancy--interstitial clusters may alter both the average exchange and its spatial variation.

The exchange also depends on which orbitals hybridize with oxygen. Reducing the spin-independent Fe \(e_{g}\)--O hopping by about one-third gives \(J_{2} = - 3.41\) meV for the atomic \(d\) fields and barely changes the gap. The \(t_{2g}\) hopping affects the gap much more than the exchange. Reducing all Fe \(d\)--O hoppings together can destabilize AFM-II at a similar \(J_{2}\). These are model variations. The hopping inferred from the valence spectrum depends on how one identifies the band separation in Ref.~{[}35{]} (Supplemental Material).

Fischer \emph{et al.}~{[}7{]} obtain \(J_{2} = - 3.17\) meV from field rotations and \(- 3.50\) meV from total-energy differences, using a local self-interaction correction. The difference between their two exchange calculations is small compared with the spread between the three LDA+\(U\) Hamiltonians studied here. They also use a larger lattice constant, 4.39~Å, and find that \(\left| J_{2} \right|\) increases upon compression. Our results in Sec.~IV D show how the spin dependence of Fe--O hopping and interference between the direct and oxygen-mediated Fe--Fe hopping can account for much of the spread in exchange at fixed lattice constant. A quantitative comparison with the smaller exchange of Fischer \emph{et al.} requires their electronic structure at the same lattice constant.

The large neutral QE exchange raises the estimated ordering temperature. A two-shell fixed-length spin model using the relaxed full-matrix exchange gives 495 K in mean field and 360 K in the classical random-phase approximation (RPA), compared with the experimental 192--200 K {[}5, 7{]}. These estimates assume that exchange calculated for small rotations about AFM-II also applies in the thermally disordered phase. The neutron fit also includes spin--orbit and magnetoelastic coupling. Describing the measured gap and orbital excitations requires the frequency-dependent response of both spin and orbital moments.

The same two-shell integration with the independent VASP spatial-field exchange gives a classical RPA scale of 214 K on the \(12^{3}\) mesh (24 bands) and 205 K with 144 bands on the \(7^{3}\) mesh. The corresponding neutral OpenMX native and Löwdin scales are 406 K and 232 K. The spatial-field result is closer to the experimental ordering scale, but the approximate quantum factor of 1.5 would raise the VASP estimate to 307--322 K.

\subsection*{C. Magnetic response and the definition of exchange}

Rotating the exchange field and rotating the Fe moment involve different assumptions. In the first calculation we must specify which part of the Fe--O hopping rotates with Fe. In the second we must specify how the exchange field responds when the spin density changes. A uniform rotation fixes the response to that rotation alone. Constrained total energies for nonuniform rotations would test the fitted interaction independently of the accuracy of the short-range expansion.

\section*{IX. CONCLUSIONS}

In FeO the Fe moments can lose their preferred alignment while remaining large. Mobile holes weaken the antiferromagnetic exchange by removing minority-spin \(t_{2g}\) electrons. The instability occurs while second neighbors still favor antiparallel alignment. Its onset therefore cannot be inferred from the sign of \(J_{2}\) alone.

The three calculations agree more closely on the hole count at which \(J_{2}\) changes sign than on the corresponding position of the chemical potential. The difference comes from the distribution of states near the valence edge. Changing the exchange splitting also changes which orbitals the holes occupy. A model with a fixed coupling between variable-length moments misses this redistribution.

In stoichiometric FeO, the spin dependence of the Fe--O hybridization and the interference between direct and oxygen-mediated Fe--Fe hopping explain much of the difference in the exchange calculated from the three electronic structures.

The neutron data constrain both the strength of the exchange and its variation with composition. Mobile holes can account for the measured strength at one composition, but they predict too large a variation with Fe deficiency. Localizing the holes near a vacancy restores stability and leaves the antiferromagnetic exchange too strong. The remaining question is how charge redistribution and changes in Fe--O hybridization around vacancy--interstitial clusters affect the exchange in wüstite.

\section*{ACKNOWLEDGMENTS}

The work at Xiamen University was supported by the National Natural Science Foundation of China (Grant No. T2422016). The work of V.A. was supported by the DOE Established Program to Stimulate Competitive Research (EPSCoR) Grant No. DE-SC0024284. Ames National Laboratory is operated for the U.S. Department of Energy by Iowa State University under Contract No. DE-AC02-07CH11358.

\end{document}


\begin{center}
{\large\bfseries SUPPLEMENTAL MATERIAL\par}
\medskip
{\LARGE\bfseries Magnetic exchange and moment stability in FeO: Orbital contributions and carrier occupation\par}
\medskip
Shiya Chen\(^{1}\), Yang Sun\(^{1,*}\), and Vladimir Antropov\(^{2,3,\dagger}\)\par
\smallskip
{\small\itshape \(^{1}\)Department of Physics, Xiamen University, Xiamen 361005, China\\ \(^{2}\)Department of Physics and Astronomy, Iowa State University, Ames, IA 50011, USA\\ \(^{3}\)Ames National Laboratory, Ames, Iowa 50011, USA\par}
\smallskip
{\small \(^{*}\)Email: yangsun@xmu.edu.cn\quad \(^{\dagger}\)Email: antropov@ameslab.gov}
\end{center}

We use \(\chi^{0}\) for the bare susceptibility and \(X = \chi^{- 1}\) for the inverse interacting atomic response. We write \(\chi\) for the interacting susceptibility. For unit moment directions \(\mathbf{e}_{i}\) and pair exchanges \(J_{ij}\), the ordered-pair convention is \(E = - \sum_{i \neq j}^{}J_{ij}\mathbf{e}_{i} \cdot \mathbf{e}_{j}\). Unless specified otherwise, the calculations use the nonrelativistic Quantum ESPRESSO (QE) LDA+\(U\) Wannier Hamiltonian. For some complete-matrix and constrained noncollinear calculations the full grids are unavailable. We give the reported results and independent static checks.

\section*{S1. ELECTRONIC HAMILTONIANS AND ROTATIONAL DERIVATIVES}

The spin-resolved Wannier Hamiltonian describes AFM-II FeO calculated with Quantum ESPRESSO in LDA+\(U\) (\(U = 4\) eV). The self-consistent plane-wave calculation uses the cubic lattice constant of 4.334~Å, a \(7^{3}\) mesh, and wave-function and charge-density cutoffs of 30 and 240 Ry, respectively; the 18 Wannier functions per spin are constructed from 24 bands. The two-Fe cell contains five \(d\) and one \(s\) orbital per Fe and three \(p\) orbitals per O. We use 24 electrons per cell for neutral FeO. The exchange and orbital response are evaluated at 300 K, 100 K and, for selected fillings, zero electronic temperature. Section~S16 describes the response at lower electronic temperatures and the zero-temperature contour integration. All calculations start from magnetic Hamiltonians. Spin--orbit coupling is omitted in the frozen-field calculations. In Sec.~S10~A the local interaction is determined self-consistently while the residual potential is held fixed or rotated along the specified path. The reference density-functional Hamiltonian is not recalculated.

We denote the spin blocks by \(H^{\uparrow}\) and \(H^{\downarrow}\), their average by \(H_{0}\) and half their difference by \(B\). The Pauli matrix \(\sigma_{z}\) refers to the collinear spin axis. Assuming a common spatial orbital basis, we write

\begin{equation*}
\fitwidth{0.92\linewidth}{$\displaystyle H = H_{0} - B\,\sigma_{z},\quad\quad H_{0} = \left( H^{\uparrow} + H^{\downarrow} \right)/2,\quad B = \left( H^{\downarrow} - H^{\uparrow} \right)/2.$}\tag{S1}
\end{equation*}

The magnetic cell contains \(N\) electrons. We denote the chemical potential by \(\mu\), the electronic temperature by \(T_{e}\) and Boltzmann's constant by \(k_{B}\). For each of the \(N_{k}\) wave vectors \(\mathbf{k}\), the band index \(n\) includes spin. The energies \(\epsilon_{n\mathbf{k}}\) give the grand potential \(\Omega\) and the one-electron free energy \(F\) per cell,

\begin{equation*}
\fitwidth{0.92\linewidth}{$\displaystyle \Omega = - \frac{k_{B}T_{e}}{N_{k}}\sum_{n\mathbf{k}}^{}\ln\left\lbrack 1 + exp\left( \frac{\mu - \epsilon_{n\mathbf{k}}}{k_{B}T_{e}} \right) \right\rbrack,\quad\quad F = \Omega + \mu N.$}
\end{equation*}

We adjust \(\mu\) to keep \(N\) fixed. This band energy omits the double-counting terms of the DFT total energy.

Let \(\theta_{i}^{a}\) be a rotation of the exchange field on site \(i\) about transverse axis \(a\). We write \(V_{i}^{a} = \partial H/\partial\theta_{i}^{a}\) and \(C_{ij}^{ab} = \partial V_{i}^{a}/\partial\theta_{j}^{b}\). At fixed \(N\) the mixed second derivative of \(F\) is

\begin{equation*}
\fitwidth{0.92\linewidth}{$\displaystyle H_{ij}^{B,ab} = \langle C_{ij}^{ab}\rangle - \Pi\left\lbrack V_{i}^{a},V_{j}^{b} \right\rbrack + \frac{N_{i}^{a}N_{j}^{b}}{\partial N/\partial\mu}.$}\tag{S2}
\end{equation*}

The brackets denote the equilibrium electronic average. At fixed \(\mu\), the change in the electronic density matrix contributes \(- \Pi\left\lbrack V_{i}^{a},V_{j}^{b} \right\rbrack\,\delta\theta_{j}^{b}\) to the change in \(\langle V_{i}^{a}\rangle\). The last term accounts for the shift of \(\mu\) needed to conserve \(N\). Here \(N_{i}^{a} = \left( \partial N/\partial\theta_{i}^{a} \right)_{\mu}\), and \(\partial N/\partial\mu\) is evaluated at fixed fields. For two perturbation matrices \(A,B\) with band matrix elements \(A_{nm},B_{nm}\) and Fermi occupations \(f_{n},f_{m}\), the response at fixed \(\mu\) is

\begin{equation*}
\fitwidth{0.92\linewidth}{$\displaystyle \Pi\lbrack A,B\rbrack = \frac{1}{N_{k}}\sum_{nm\mathbf{k}}^{}\frac{f_{n} - f_{m}}{\epsilon_{m} - \epsilon_{n}}Re\left( A_{nm}^{*}B_{nm} \right).$}\tag{S3}
\end{equation*}

The last expression applies to real static angular coordinates. At finite wavevector the full complex bilinear spectral product is retained, with the Hermitian pairing of the two vertices; the real-space Hessian is recovered by Fourier transformation. For a perturbation of wavevector \(\mathbf{q}\), the two states have wavevectors \(\mathbf{k}\) and \(\mathbf{k} + \mathbf{q}\). The degenerate limit of the weight is \(- f'(\epsilon)\). For a collinear transverse perturbation \(N_{i}^{a} = 0\). The second-order contact term cancels the response term for a common rotation of the entire magnetic operator.

When each field acts only on its own site, \(C_{ij}^{ab} = 0\) for \(i \neq j\). A magnetic hopping can depend on the rotations at both ends of a bond. For \(H_{mag}(\theta) = UH_{mag}(0)U^{\dagger}\), let \(S_{i}\) generate the spin rotation on site \(i\). The first derivative is \(- i\left\lbrack S_{i},H_{mag} \right\rbrack\). For commuting generators the mixed derivative is \(- \left\lbrack S_{i},\left\lbrack S_{j},H_{mag} \right\rbrack \right\rbrack\). Otherwise we average the two orders of differentiation for exponential rotation coordinates.

\section*{S2. WANNIER REPRESENTATION AND TRANSVERSE MAGNETIC OPERATORS}

Let \(w_{a\sigma}\) be Wannier orbital \(a\) for spin \(\sigma\) and \(W_{\sigma}\) a unitary change of orbital basis. We use spin operators \(S_{x},S_{y}\) in units of \(\hbar\). The transformations give \({\tilde{H}}^{\sigma} = W_{\sigma}^{\dagger}H^{\sigma}W_{\sigma}\). The transverse spin operator in the two spaces contains the spatial overlap \(O_{ab} = \langle w_{a \uparrow}|w_{b \downarrow}\rangle\). For example,

\begin{equation*}
\fitwidth{0.92\linewidth}{$\displaystyle S_{y} = \frac{1}{2}\begin{pmatrix}
0 & - iO \\
iO^{\dagger} & 0
\end{pmatrix},\quad\tilde{O} = W_{\uparrow}^{\dagger}OW_{\downarrow}.$}\tag{S4}
\end{equation*}

The uniform spin-flip vertex of the full Hamiltonian is \(\left( H^{\uparrow}O - OH^{\downarrow} \right)/2\). Direct subtraction of the spin Hamiltonians assumes \(O = 1\). At finite wavevector, site-resolved matrix elements of the physical magnetic perturbation are required; the uniform overlap alone is not sufficient.

If the spatial subspaces differ, \(O\) need not be unitary. In units of \(\hbar\),

\begin{equation*}
\fitwidth{0.92\linewidth}{$\displaystyle \left\lbrack S_{x},S_{y} \right\rbrack = \frac{i}{2}diag\left( OO^{\dagger}, - O^{\dagger}O \right).$}\tag{S5}
\end{equation*}

Unless the two spatial subspaces coincide, the projected operators need not satisfy the full spin algebra. The singular values of \(O\) distinguish a unitary basis mismatch from a difference in the retained subspaces. The difference between subspaces can be measured by \(1 - Tr\left( O^{\dagger}O \right)/N_{w}\). The spin-resolved hopping matrices do not specify the cross-spin overlaps.

We denote the Green function by \(G\), the perturbation by \(V\) and their matrices in the transformed basis by tildes. With \(\mathcal{W} = diag\left( W_{\uparrow},W_{\downarrow} \right)\), the Green function transforms as \(\tilde{G} = \mathcal{W}^{\dagger}G\mathcal{W}\), and the vertex as

\begin{equation*}
\fitwidth{0.92\linewidth}{$\displaystyle \tilde{V}\left( \mathbf{k},\mathbf{k} + \mathbf{q} \right) = \mathcal{W}^{\dagger}\left( \mathbf{k} \right)V\left( \mathbf{k},\mathbf{k} + \mathbf{q} \right)\mathcal{W}\left( \mathbf{k} + \mathbf{q} \right).$}\tag{S6}
\end{equation*}

The orbital transformations cancel in the trace of the two-vertex response and in the contact term. A uniform unitary rotation of the entire Hamiltonian leaves its spectrum unchanged for any Hermitian generator. The uniform rotational sum rule alone therefore cannot identify the physical spin operator.

\section*{S3. LOCAL EXCHANGE IN AFM FeO}

For the conventional local field-rotation calculation, the Fe vertices are the on-site six-orbital blocks of \(B\). The full spin-dependent electronic Green functions retain Fe--O hybridization. With \(H\left( \mathbf{k} \right) = \sum_{\mathbf{R}}^{}H\left( \mathbf{R} \right)e^{i\mathbf{k} \cdot \mathbf{R}}\), the inverse Fourier phase is negative. For a lattice translation \(\mathbf{R}\) and basis positions \(\boldsymbol{\tau}_{i},\boldsymbol{\tau}_{j}\), the bond vector is \(\mathbf{R} + \boldsymbol{\tau}_{j} - \boldsymbol{\tau}_{i}\).

Let \(s_{i} = \pm 1\) be the sign of the moment on site \(i\). We use the imaginary-time Green function \(G_{ij}^{\sigma}(\tau)\) for spin \(\sigma\) and write \(\beta = 1/\left( k_{B}T_{e} \right)\). For a state of energy \(\epsilon\), we use \(\xi = \epsilon - \mu\) and the occupation \(f(\xi) = \left\lbrack 1 + exp(\beta\xi) \right\rbrack^{- 1}\). For \(0 < \tau < \beta\) the time dependence is

\begin{equation*}
\fitwidth{0.92\linewidth}{$\displaystyle G_{\epsilon}(\tau) = - \left\lbrack 1 - f(\xi) \right\rbrack e^{- \xi\tau},\quad\quad G_{\epsilon}( - \tau) = f(\xi)e^{\xi\tau}.$}
\end{equation*}

With \(B_{i}\) the on-site block of \(B\), the exchange is

\begin{equation*}
\fitwidth{0.92\linewidth}{$\displaystyle J_{ij} = - \frac{s_{i}s_{j}}{2}\int_{0}^{\beta}d\tau\sum_{\sigma}^{}{Tr}\left\lbrack B_{i}G_{ij}^{\sigma}(\tau)B_{j}G_{ji}^{- \sigma}( - \tau) \right\rbrack.$}\tag{S7}
\end{equation*}

The trace runs over orbitals and \(- \sigma\) denotes the opposite spin. The minus sign compensates the sign of \(G_{\epsilon}(\tau)\) for positive \(\tau\). We use 100 Gauss--Legendre points and compare \(7^{3}\) and \(12^{3}\) meshes. The factor \(1/2\) converts the mixed field Hessian to the ordered-pair convention \(E = - \sum_{i \neq j}^{}J_{ij}\mathbf{e}_{i} \cdot \mathbf{e}_{j}\), in agreement with Eq.~(2) and Table~1 of Ref.~{[}33{]}. The reference TB2J outputs {[}25{]} are labeled versions 0.4.4.1 and 0.7.3.rc1; the exact repository revision is not established.

\par\medskip\noindent\begin{minipage}{\linewidth}
\small \textbf{TABLE S1.} Fe1-origin bond averages (meV). P and AP denote parallel and antiparallel reference moments.\par\smallskip
\centering\setlength{\tabcolsep}{5pt}\renewcommand{\arraystretch}{1.12}
\fitwidth{\linewidth}{\begin{tabular}{@{}lcccc@{}}\toprule
\textbf{Distance (Å)} & \textbf{Alignment} & \textbf{Archive} & \(7^{3}\) & \(12^{3}\) \\
\midrule
3.065 & P & $0.3143$ & $0.3269$ & $0.3265$ \\
3.065 & AP & $-0.2288$ & $-0.2332$ & $-0.2346$ \\
4.334 & AP & $-10.8091$ & $-10.8431$ & $-10.8513$ \\
5.308 & P & $0.0276$ & $0.0262$ & $0.0265$ \\
5.308 & AP & $-0.0355$ & $-0.0339$ & $-0.0344$ \\
6.129 & P & $-0.1980$ & $-0.1973$ & $-0.1952$ \\
6.853 & P & $-0.0873$ & $-0.0885$ & $-0.0864$ \\
6.853 & AP & $-0.0793$ & $-0.0809$ & $-0.0803$ \\
\bottomrule\end{tabular}}
\end{minipage}\par\medskip

In Table~S1, the dominant second-neighbor AFM exchange agrees with the conventional TB2J value within 0.4\%. All listed bond classes have the same sign in the two calculations. The weak nearest-neighbor interactions have opposite signs for parallel and antiparallel reference moments. The P and AP bonds also have different magnetic surroundings, so their difference does not isolate the dependence on the relative angle of a single pair.

Reversing the inverse Fourier phase gives nearly zero AP exchange even on a \(16^{3}\) mesh, because the two sublattices are then connected by the wrong translations.

\subsection*{A. Comparison with experiment and previous calculations}

Table~S2 compares the exchange constants in the ordered-pair convention. Fischer et al. {[}7{]} use the same convention as TB2J, including the unit normalization of the moment directions. Korotin et al. {[}8{]} use \(E = \sum_{\langle ij\rangle}^{}\mathcal{J}_{ij}{\hat{\mathbf{S}}}_{i} \cdot {\hat{\mathbf{S}}}_{j}\), with each bond counted once. On replacing the spin operators by classical vectors of length \(S = 2\), the conversion is \(J_{ij} = - S^{2}\mathcal{J}_{ij}/2\). This is a classical energy mapping, not a quantum renormalization of the exchange. In the 1985 multilevel fit, Kugel et al. {[}5{]} quote \(J_{1}^{P} = - 0.17\), \(J_{1}^{AP} = - 0.11\), and \(J_{2} = 0.22\) THz (their Fig.~4). Their spin Hamiltonian has the opposite exchange sign, and the factor of two in their molecular field {[}Eq.~(12){]} fixes the ordered-pair normalization. For \(S = 2\) the corresponding unit-vector coefficient in our convention is \(- S^{2}h\nu_{ij}\), where \(h \times 1\) THz is 4.13567 meV. These are spin-exchange parameters of their multilevel model, not directly measured energy derivatives of the electronic Hamiltonian.

\par\medskip\noindent\begin{minipage}{\linewidth}
\small \textbf{TABLE S2.} Exchange parameters of FeO in meV in the ordered-pair unit-vector convention. The 1978 neutron and Harrison values are taken from Table II of Ref.~{[}7{]}. The 1985 neutron values are converted from the fit in Fig.~4 of Ref.~{[}5{]}. The Korotin value is converted using \(S = 2\). The two present nearest-neighbor values refer to parallel and antiparallel reference moments, respectively. The experimental split need not have the same origin. A dash denotes a value not included in the comparison.\par\smallskip
\centering\setlength{\tabcolsep}{5pt}\renewcommand{\arraystretch}{1.12}
\fitwidth{\linewidth}{\begin{tabular}{@{}lcc@{}}\toprule
\textbf{Method} & \(J_{1}\) & \(J_{2}\) \\
\midrule
Neutron fit (1978) {[}4{]} & \(+ 1.04, + 1.84\) & \(- 3.24\) \\
Neutron multilevel fit (1985) {[}5{]} & \(+ 2.812, + 1.820\) & \(- 3.639\) \\
Harrison {[}6{]} & \(- 2.99\) & \(- 1.56\) \\
Fischer et al., magnetic force theorem {[}7{]} & \(- 0.65\) & \(- 3.17\) \\
Fischer et al., energy differences {[}7{]} & \(+ 0.48\) & \(- 3.50\) \\
Korotin et al., Wannier Green function {[}8{]} & --- & \(- 4.20\) \\
TB2J archive {[}25{]} & \(+ 0.314, - 0.229\) & \(- 10.81\) \\
Present calculation & \(+ 0.327, - 0.235\) & \(- 10.85\) \\
\bottomrule\end{tabular}}
\end{minipage}\par\medskip

Our \(\left| J_{2} \right|\) is 3.35 times the 1978 neutron-derived value, 2.98 times the 1985 fit, and 3.42 times the magnetic-force value of Ref.~{[}7{]}. The difference is not removed by changing the spin normalization or bond-counting convention. The neutron fit gives two ferromagnetic nearest-neighbor couplings. Local field rotations give opposite signs. The neutron measurements were made on nonstoichiometric wüstite. In the 1985 analysis, \(J_{1}^{P} > J_{1}^{AP} > 0\) in our convention; the authors attribute their difference to the trigonal magnetoelastic distortion. This structural splitting must be distinguished from the dependence of electronic derivatives on the magnetic configuration in the present cubic, nonrelativistic model.

The FeO Hamiltonian used here was constructed with LDA+\(U\) and includes Fe \(s\) orbitals. Ref.~{[}8{]} used PBE+\(U\) with \(U = 5\) eV and \(J_{H} = 0.9\) eV and a 16-orbital Fe \(d\)--O \(p\) basis. The difference in \(J_{2}\) cannot be assigned to any one of these choices without calculations using the same electronic structure, magnetic vertices and orbital subspace. These comparisons do not identify the cause of the large \(\left| J_{2} \right|\) obtained from the example Hamiltonian.

\subsection*{B. Orbital decomposition}

We partition the local vertex as \(B_{i}^{\alpha} = \{ P_{i}^{\alpha},B_{i}\}/2\), with \(\alpha = e_{g},t_{2g},s\). The projectors select orbitals by their Wannier labels. Their sum is the Fe-site projector, so summing all nine response channels recovers the total exchange. The decomposition retains off-diagonal vertex elements and all ligand propagation.

\par\medskip\noindent\begin{minipage}{\linewidth}
\small \textbf{TABLE S3.} Principal orbital contributions (meV). Mixed channels include both orders.\par\smallskip
\centering\setlength{\tabcolsep}{5pt}\renewcommand{\arraystretch}{1.12}
\fitwidth{\linewidth}{\begin{tabular}{@{}lccc@{}}\toprule
\textbf{Channel} & \(J_{1}^{P}\) & \(J_{1}^{AP}\) & \(J_{2}^{AP}\) \\
\midrule
\(e_{g} - e_{g}\) & $-0.1413$ & $-0.0898$ & $-11.3307$ \\
\(t_{2g} - t_{2g}\) & $1.1222$ & $0.6203$ & $-0.1783$ \\
\(e_{g} - t_{2g}\) & $-0.8447$ & $-0.6773$ & $0.2444$ \\
\(e_{g} - s\) & $0.0740$ & $-0.0162$ & $0.4219$ \\
\(t_{2g} - s\) & $0.1198$ & $-0.0762$ & $-0.0081$ \\
\(s - s\) & $-0.0035$ & $0.0047$ & $-0.0005$ \\
Total & $0.3265$ & $-0.2346$ & $-10.8513$ \\
\bottomrule\end{tabular}}
\end{minipage}\par\medskip

The \(e_{g}\) channel dominates \(J_{2}\), consistent with the 180-degree Fe--O--Fe superexchange path. The other channels reduce its magnitude by 0.48 meV. The decomposition partitions the magnetic vertices and does not separate oxygen-mediated propagation from direct hopping.

The nearest-neighbor exchange results from cancellation between ferromagnetic \(t_{2g}\) and antiferromagnetic mixed \(e_{g}\)--\(t_{2g}\) contributions. The former decreases from 1.12 to 0.62 meV between the two bond classes. The sum of absolute orbital contributions is approximately six to seven times the net nearest-neighbor exchange, compared with about 1.12 for the second neighbor. The small net nearest-neighbor exchange is therefore sensitive to changes in either orbital contribution. The ratio depends on the orbital partition.

\section*{S4. ROTATION OF NONLOCAL MAGNETIC OPERATORS}

A local spin direction specifies two angles. The spinor rotation \(U_{i}\) that produces this direction is not unique: \(U_{i}' = U_{i}\exp\left( - i\psi_{i}\sigma_{z}/2 \right)\) gives the same direction. For a local magnetic operator the extra angle cancels. For a nonlocal endpoint rotation it does not. In a collinear reference, a magnetic hopping \(- b_{ij}\sigma_{z}\) becomes

\begin{equation*}
\fitwidth{0.92\linewidth}{$\displaystyle - b_{ij}\cos\left( \psi_{ij}/2 \right)\sigma_{z} + ib_{ij}\sin\left( \psi_{ij}/2 \right)1,$}\tag{S8}
\end{equation*}

where \(\psi_{ij} = \psi_{i} - \psi_{j}\). A spin-scalar hopping term appears although the local field directions are unchanged. The full Hermitian operator includes the reverse bond. The additional term changes the Hamiltonian itself; it is not an orbital gauge transformation.

For collective rotations of two groups of AFM cells in FeO, an additional 180-degree spin-frame rotation changes the electronic free energy by \(- 317.09\) meV per doubled cell at the original collinear configuration. The energy difference changes by less than 1 meV between \(6^{3}\) and \(10^{3}\) meshes. Thus the endpoint prescription does not define an energy of the local directions alone.

\subsection*{A. Two-vector consistency and Heisenberg projection}

For a pair energy \(f(c)\) with \(c = \mathbf{e}_{A} \cdot \mathbf{e}_{B} = cos\varphi\), label the transverse axes perpendicular to and within the plane of the two directions by 1 and 2, respectively. The mixed Hessian has diagonal elements

\begin{equation*}
\fitwidth{0.92\linewidth}{$\displaystyle H^{11} = f'(c),\quad\quad H^{22} = cf'(c) - \left( 1 - c^{2} \right)f''(c).$}\tag{S9}
\end{equation*}

The bilinear projection is \(J^{proj} = - \left\lbrack H^{11} + cH^{22} \right\rbrack/\left( 1 + c^{2} \right)\) and the residual is \(\Delta H = H + J^{proj}diag(1,c)\). More generally a two-vector energy must satisfy

\begin{equation*}
\fitwidth{0.92\linewidth}{$\displaystyle H^{22} = cH^{11} - \left( 1 - c^{2} \right)\frac{dH^{11}}{dc}.$}\tag{S10}
\end{equation*}

At perpendicular directions \(H^{22} = dH^{11}/d\varphi\) with the angle in radians. The relation does not apply to an isolated pair of a general multisite energy with other directions fixed, unless the energy reduces to a function of the pair scalar product.

For the endpoint prescription in FeO, the perpendicular collective-cell Hessian is \(H^{11} = - 86.08\), \(H^{22} = + 52.56\) meV per doubled cell. A coarse angular derivative of \(H^{11}\) gives \(- 32.81\) meV, inconsistent with Eq.~(S10). The residual includes the spin-frame dependence of the endpoint rotation and cannot be attributed to a physical higher-order spin interaction. The mixed derivative agrees with finite-angle differentiation of the same spin-frame-dependent energy.

\subsection*{B. Direction-only model}

For comparison, define \(D = \sum_{i}^{}P_{i}\mathbf{e}_{i} \cdot \boldsymbol{\sigma}\) and \(H_{mag} = - \{ B,D\}/2\). Here \(B\) retains the signs of the reference AFM fields, and the projectors label groups of AFM cells. The operator is Hermitian, globally spin covariant, and independent of the extra spin-frame angles. It is a model assumption, not a self-consistent nonlocal potential. In particular, the magnetic hopping between opposite directions vanishes in this model.

For this direction-only model the perpendicular Hessian is \(( - 13.5402, - 3.8656)\) meV. The derivative estimated from \(89^{\circ}\) and \(91^{\circ}\) is \(- 3.8654\) meV, satisfying Eq.~(S10) within angular differentiation error. The absolute residual is smaller by a factor of 13.6 than in the endpoint model.

For \(f(c) = - Jc + Qc^{2}\), the perpendicular Hessian gives \(J = 13.5402\) and \(Q = 1.9328\) meV. Independent finite-angle energies give \(J = 13.6291\) and \(Q = 1.9395\) meV. The \(6^{3}\) mesh gives \(J = 12.2715\) and \(Q = 1.9806\) meV from the Hessian, so the absolute bilinear coefficient requires further convergence. These are collective-cell coefficients, not microscopic Fe--Fe biquadratic interactions.

\section*{S5. SPATIAL ASSIGNMENT OF THE MAGNETIC OPERATOR}

Let \(B_{xc}\left( \mathbf{r} \right)\) be the local exchange-correlation field and \(\Omega_{i}\) the region assigned to atom \(i\).

A nonlocal matrix element in the Wannier representation need not arise from a spatially nonlocal magnetic potential. The contribution of a spatially local exchange-correlation field in an atomic region \(\Omega_{i}\) is

\begin{equation*}
\fitwidth{0.92\linewidth}{$\displaystyle B_{ab}^{(i)} = \int_{\Omega_{i}}^{}w_{a}^{*}\left( \mathbf{r} \right)B_{xc}\left( \mathbf{r} \right)w_{b}\left( \mathbf{r} \right)\, d^{3}r.$}\tag{S11}
\end{equation*}

If that field rotates uniformly in \(\Omega_{i}\), all matrix elements \(B_{ab}^{(i)}\) rotate with it, irrespective of the centers of the two Wannier functions. In the nonrelativistic frozen-field model the magnetic Hamiltonian takes the form \(- \sum_{i}^{}B^{(i)}\,\left( \mathbf{u}_{i} \cdot \boldsymbol{\sigma} \right)\), with the signed reference field included in \(B^{(i)}\). Assigning the matrix element symmetrically to both orbital endpoints is only one choice. We test the alternative that the apparent magnetic metal--ligand hopping originates mainly from the metal field.

For a metal site \(i\) and ligand \(l\), let \(B_{il}\) denote their magnetic hopping, \(\mathbf{u}_{i},\mathbf{u}_{l}\) their field directions relative to the reference state, and \(\alpha\) the fraction assigned to the ligand. The corresponding Hamiltonian is

\begin{equation*}
\fitwidth{0.92\linewidth}{$\displaystyle H_{il}^{mag} = - B_{il}\,\left\lbrack (1 - \alpha)\mathbf{u}_{i} + \alpha\mathbf{u}_{l} \right\rbrack \cdot \boldsymbol{\sigma}.$}\tag{S12}
\end{equation*}

The Hermitian conjugate block is included. Other magnetic matrix elements retain the symmetric endpoint assignment. The parameter \(\alpha = 0\) makes this magnetic hopping follow the metal field; \(\alpha = 1/2\) is the symmetric choice. In FeO, \(\mathbf{u}_{i}\) refers to rotations from the AFM reference with the reference signs retained in \(B\).

The collinear Hamiltonian is identical for all \(\alpha\). For independent angles the contact is linear in the assignment weights and the response quadratic. Averaging the neighboring metal angles and averaging their unit vectors give the same first derivatives but different second derivatives. The shared-O model uses the vector average.

Assigning the Fe--O magnetic hopping to the Fe field reduces the nearest-neighbor correction and restores stability on the sampled mesh. The oxygen block has minimum eigenvalue 5.59 meV and the relaxed Fe block has minimum nonuniform eigenvalue 5.78 meV on the \(6^{3}\) magnetic mesh. The relative Fe-sublattice stiffness at \(\Gamma\) is 225.75 meV/cell.

With a common symmetric assignment, angle averaging of the six surrounding Fe rotations gives a minimum Fe stiffness of \(- 60.58\) meV; vector averaging gives \(- 114.19\) meV. The complete independent-angle Hessian becomes unstable at \(\alpha = 0.0394\), and the oxygen block ceases to be positive definite at \(\alpha = 0.0402\). These thresholds constrain the trial rotation weights; they do not determine the physical oxygen contribution to the field.

\par\medskip\noindent\begin{minipage}{\linewidth}
\small \textbf{TABLE S4.} Orbital dependence of the FeO assignment test, \(12^{3}\) electronic and \(6^{3}\) magnetic meshes. Only the indicated magnetic Fe--O orbital group is assigned symmetrically (\(\alpha = 1/2\)); all remaining Fe--O magnetic hopping follows Fe. The oxygen angles are constrained to the mean of neighboring Fe angles. The last column tests the independently rotated oxygen block. All values in meV.\par\smallskip
\centering\setlength{\tabcolsep}{5pt}\renewcommand{\arraystretch}{1.12}
\fitwidth{\linewidth}{\begin{tabular}{@{}lcccc@{}}\toprule
\textbf{Symmetric block} & \(J_{1}^{P}\) & \(J_{1}^{AP}\) & \(J_{2}\) & \(mineigK_{OO}\) \\
\midrule
None & $0.743$ & $0.789$ & $-9.724$ & $5.59$ \\
\(t_{2g}\)--O & $-0.301$ & $1.798$ & $-9.262$ & $-27.83$ \\
\(e_{g}\)--O & $-0.666$ & $2.114$ & $-9.638$ & $-45.77$ \\
\(s\)--O & $0.670$ & $0.818$ & $-9.607$ & $10.94$ \\
\bottomrule\end{tabular}}
\end{minipage}\par\medskip

In FeO the real-space norms of the magnetic \(t_{2g}\)--O, \(e_{g}\)--O and \(s\)--O hopping blocks are 0.362, 0.265 and 0.628 eV, respectively. Their scalar counterparts have norms 4.627, 6.299 and 7.072 eV. Despite its large norm, the \(s\) magnetic block stabilizes the independently rotated oxygen angles when assigned symmetrically, whereas the \(d\) blocks destabilize them (Table~S4). The different signs reflect the response to the orbital character of the vertex; its norm alone does not determine the stiffness.

Independent finite-angle diagonalization on a \(6^{3}\) electronic mesh, including cell folding at \(\mathbf{q} = (0,1/2,1/2)\), gives stiffnesses of 226.70565, 5.41852 and \(- 61.38735\) meV for the metal-controlled relative Fe rotation at \(\Gamma\), the metal-controlled boundary mode and the symmetric boundary mode, respectively. The perturbation-theory values are 226.70576, 5.41851 and \(- 61.38738\) meV. The opposite signs result from different magnetic perturbations of the same Hamiltonian.

\section*{S6. RECONSTRUCTION OF ATOMIC MAGNETIC OPERATORS}

The metal-controlled hopping model specifies the rotation of the metal--ligand blocks. It does not specify which ligand--ligand matrix elements originate from the same metal field. Equation~(S11) suggests that these terms should be included in a projection of the atomic magnetic operator. Similarly, an atomic Hubbard magnetic operator with matrix \(D_{i}^{U}\) contributes \(L_{i}D_{i}^{U}L_{i}^{\dagger}\), where \(L_{i}\) contains the overlaps of the atomic projectors with the Wannier basis. This projection generally contains both metal--ligand and ligand--ligand blocks. The rotation cannot be determined solely from the centers of the Wannier orbitals.

Let \(U_{eff}\) be the effective on-site interaction and \(n_{i}^{\sigma}\) the orbital occupation matrix for spin \(\sigma\) on site \(i\). In the simplified rotationally invariant DFT+\(U\) functional with orthonormal correlated orbitals, the spin-dependent potential is \(V_{U}^{\sigma} = U_{eff}\left( \frac{1}{2}\mathbf{1} - n_{i}^{\sigma} \right)\) {[}38{]}. Thus the magnetic part in the convention \(H = H_{0} - B\sigma_{z}\) is \(D_{i}^{U} = U_{eff}\left( n_{i}^{\uparrow} - n_{i}^{\downarrow} \right)/2\).

The FeO input uses \(U = 4\) eV. The available Hamiltonian does not specify the Hubbard occupation matrices, their Wannier projections or the spatially resolved exchange-correlation field. We identify the two spin-dependent Wannier bases by their orbital labels.

\subsection*{A. Trial atomic operator}

Let \(D_{i}\) be the same-cell magnetic matrix in the \(d\) orbitals of metal \(i\). Let \(C_{i}\left( \mathbf{k} \right)\) be the magnetic block from that core into the complement, which excludes both metal \(d\) cores. Define an embedded matrix \(L_{i}\left( \mathbf{k} \right)\) with an identity on core \(i\), zero on the other core, and \(C_{i}\left( \mathbf{k} \right)D_{i}^{- 1}\) on the complement. The trial atomic contribution is

\begin{equation*}
\fitwidth{0.92\linewidth}{$\displaystyle B_{i}\left( \mathbf{k},\mathbf{k}' \right) = L_{i}\left( \mathbf{k} \right)D_{i}L_{i}^{\dagger}\left( \mathbf{k}' \right).$}\tag{S13}
\end{equation*}

At equal wavevectors, in the core and complement blocks, this gives

\begin{equation*}
\fitwidth{0.92\linewidth}{$\displaystyle B_{i} = \begin{pmatrix}
D_{i} & C_{i}^{\dagger} \\
C_{i} & C_{i}D_{i}^{- 1}C_{i}^{\dagger}
\end{pmatrix}.$}\tag{S14}
\end{equation*}

This rank-five construction reproduces the specified metal--complement block without reconstructing the atomic wavefunctions. The additional block in the complement follows the metal rotation. The two \(D_{i}\) have opposite signs.

Define \(R\left( \mathbf{k} \right) = B\left( \mathbf{k} \right) - \sum_{i}^{}B_{i}\left( \mathbf{k},\mathbf{k} \right)\). We retain \(R\) in the reference Hamiltonian and assign it symmetrically to the orbital endpoints. For the site projector \(P_{j}\), the total magnetic vertex without its spin matrix is

\begin{equation*}
\fitwidth{0.92\linewidth}{$\displaystyle M_{j}\left( \mathbf{k},\mathbf{k}' \right) = B_{j}\left( \mathbf{k},\mathbf{k}' \right) + \frac{1}{2}\left\lbrack R\left( \mathbf{k} \right)P_{j} + P_{j}R\left( \mathbf{k}' \right) \right\rbrack,$}\tag{S15}
\end{equation*}

where \(B_{j} = 0\) on a ligand. At \(\mathbf{k}' = \mathbf{k}\), \(\sum_{j}^{}M_{j} = B\). The first angular derivative is \(- M_{j}\sigma_{x}\) and the same-site contact term is \(M_{j}\sigma_{z}\) at the reference state. There are no mixed contacts in the independent angle coordinates. The static angular Hessian is the contact minus the bare particle--hole response. We write \(K\) for this angular Hessian and use \(M,L\) for its metal and ligand blocks. If the ligand block is positive definite, the relaxed metal Hessian is

\begin{equation*}
\fitwidth{0.92\linewidth}{$\displaystyle K^{rel} = K_{MM} - K_{ML}K_{LL}^{- 1}K_{LM}.$}\tag{S16}
\end{equation*}

This minimization concerns angles in the frozen-field functional. Relaxation of magnetization in the interacting theory is a different operation {[}23{]}.

\subsection*{B. Exchange and stability}

Tables~S5 and S6 compare exchange and stiffness for different rotations of the same collinear Hamiltonian. The reconstructed atomic \(d\) operator reduces the nearest-neighbor corrections of the symmetric model but leaves the second-neighbor exchange large.

\par\medskip\noindent\begin{minipage}{\linewidth}
\small \textbf{TABLE S5.} Field-rotation exchange in FeO (meV), \(12^{3}\) electronic and \(6^{3}\) magnetic mesh. The symmetric model uses vector averaging.\par\smallskip
\centering\setlength{\tabcolsep}{5pt}\renewcommand{\arraystretch}{1.12}
\fitwidth{\linewidth}{\begin{tabular}{@{}lccc@{}}\toprule
\textbf{Method} & \(J_{1}^{P}\) & \(J_{1}^{AP}\) & \(J_{2}\) \\
\midrule
Fischer et al., total energy {[}7{]} & $0.480$ & $0.480$ & $-3.500$ \\
Local field RPT & $0.326$ & $-0.235$ & $-10.851$ \\
Symmetric nonlocal & $-3.462$ & $4.816$ & $-8.218$ \\
Metal-controlled hopping & $0.751$ & $0.779$ & $-9.726$ \\
Trial \(d\) projector & $1.237$ & $0.513$ & $-9.639$ \\
\bottomrule\end{tabular}}
\end{minipage}\par\medskip

\par\medskip\noindent\begin{minipage}{\linewidth}
\small \textbf{TABLE S6.} Trial \(d\)-projector model: \(\kappa_{L}\) and \(\kappa_{M}\) are the minimum ligand and nonuniform relaxed metal stiffnesses. \(\kappa_{\Gamma}\) is the relative-sublattice stiffness at zero wave vector. All three are in meV. \(N_{k}\) and \(N_{q}\) count electronic and magnetic mesh points.\par\smallskip
\centering\setlength{\tabcolsep}{5pt}\renewcommand{\arraystretch}{1.12}
\fitwidth{\linewidth}{\begin{tabular}{@{}lccccc@{}}\toprule
\(N_{k}\) & \(N_{q}\) & \(J_{1}^{P}\) & \(\kappa_{L}\) & \(\kappa_{M}\) & \(\kappa_{\Gamma}\) \\
\midrule
\(6^{3}\) & \(6^{3}\) & $1.213$ & $9.932$ & $19.523$ & $234.374$ \\
\(12^{3}\) & \(6^{3}\) & $1.237$ & $10.408$ & $19.390$ & $233.435$ \\
\(8^{3}\) & \(8^{3}\) & $1.234$ & $10.422$ & $12.289$ & $233.778$ \\
\bottomrule\end{tabular}}
\end{minipage}\par\medskip

The full and reduced Hessians have no negative eigenvalues on the sampled meshes, apart from roundoff error of the uniform zero mode. Finite-angle calculations at \(\Gamma\) and at a commensurate boundary wavevector reproduce the calculated Hessians to \(1.2 \times 10^{- 4}\) meV or better for a step of 0.0025 rad. This comparison checks the derivatives of the trial magnetic operator in the fixed-filling band free energy; it does not validate the operator against a stationary DFT functional.

\subsection*{C. Failure for weakly split orbitals}

The inversion of \(D_{i}\) assumes that the magnetic coupling to the complement is generated by the metal core. In FeO the smallest magnitude of a \(d\)-block eigenvalue is 1.19 eV. Including the Fe \(s\) orbital reduces it to 0.12--0.14 eV. The inferred complement-projector norm \(\parallel C_{i}D_{i}^{- 1} \parallel\) grows from approximately 0.18 to 2.3--2.5. The combined induced oxygen-block norm is then 1.23 eV, much larger than the 0.225 eV norm of the original oxygen block. Large cancellations between the reconstructed and residual parts preserve the collinear Hamiltonian but not their independently rotated response. On the \(6^{3}\) meshes the ligand-block minimum is \(- 15.52\) meV, and the full Hessian minimum is \(- 31.09\) meV. The ligand-angle block cannot be eliminated by minimization. Inverting the small \(s\) splitting therefore generates an unsuitable trial projector.

\subsection*{D. Finite-wavevector magnetic vertex}

Even a known equal-wavevector factorization \(B_{i}\left( \mathbf{k} \right) = L_{i}\left( \mathbf{k} \right)D_{i}L_{i}^{\dagger}\left( \mathbf{k} \right)\) does not uniquely determine the mixed-wavevector operator in Eq.~(S13). A transformation \(L_{i}\left( \mathbf{k} \right) \rightarrow L_{i}\left( \mathbf{k} \right)Q_{i}\left( \mathbf{k} \right)\) with \(Q_{i}D_{i}Q_{i}^{\dagger} = D_{i}\) leaves \(B_{i}\left( \mathbf{k} \right)\) unchanged, but replaces \(D_{i}\) in the mixed-wavevector product by \(Q_{i}\left( \mathbf{k} \right)D_{i}Q_{i}^{\dagger}\left( \mathbf{k}' \right)\). If the relative transformation at different wavevectors changes, the physical vertex must transform consistently; equality of the diagonal-in-\(\mathbf{k}\) operators alone does not enforce this condition. For a definite \(D_{i}\) even a wavevector-dependent scalar phase demonstrates the ambiguity. The reconstruction with identity core chooses one correspondence between the trial projectors at different wavevectors. The physical finite-\(\mathbf{q}\) vertex requires the actual atomic projectors in a common spatial basis.

\section*{S7. COMPLETE ON-SITE ORBITAL SPIN-DENSITY RESPONSE IN FeO}

To identify the origin of the negative stiffness, we compare field and moment rotations and ligand relaxation in the diagonal and complete orbital response spaces. The static calculations use 300 K and matched electronic and magnetic meshes unless specified otherwise.

\subsection*{A. Oxygen relaxation and the soft mode}

We retain the 18 diagonal orbital spin polarizations (including oxygen), constrain the five \(d\) polarizations on each Fe site to rotate together, and allow the Fe \(s\) polarizations to relax. A positive quadratic penalty \(\gamma_{O}\) on the oxygen response interpolates between unconstrained oxygen polarization and fixed oxygen polarization. After elimination of the \(s\) variables, the oxygen contribution to the Fe restoring matrix is

\begin{equation*}
\fitwidth{0.92\linewidth}{$\displaystyle \Delta K_{O} = - K_{dO}\left( K_{OO} + \gamma_{O}1 \right)^{- 1}K_{Od}.$}\tag{S17}
\end{equation*}

The projected uniform identity is restored by adjusting the on-site Fe interaction at each \(\gamma_{O}\). In this procedure the Fe \(d\) moment, rather than the combined \(d,s\) moment, is the atomic rotation variable.

\par\medskip\noindent\begin{minipage}{\linewidth}
\small \textbf{TABLE S7.} Effect of suppressing oxygen polarization in the diagonal \(d\)-orbital model with relaxed Fe \(s\) polarization, \(16^{3}\) meshes. Exchange in meV; \(\gamma_{O}\) in eV/\(\mu_{B}^{2}\); minimum collective stiffness in meV/\(\mu_{B}^{2}\).\par\smallskip
\centering\setlength{\tabcolsep}{5pt}\renewcommand{\arraystretch}{1.12}
\fitwidth{\linewidth}{\begin{tabular}{@{}lcccc@{}}\toprule
\(\gamma_{O}\) & \(J_{1}^{P}\) & \(J_{1}^{AP}\) & \(J_{2}\) & \(K_{\min}\) \\
\midrule
0 & $2.910$ & $4.028$ & $-11.266$ & $-1.15770$ \\
3 & $2.121$ & $3.227$ & $-12.257$ & $-1.15769$ \\
10 & $0.810$ & $1.893$ & $-13.911$ & $-1.15769$ \\
30 & $-1.088$ & $-0.046$ & $-16.319$ & $-1.15769$ \\
100 & $-2.939$ & $-1.943$ & $-18.682$ & $-1.15769$ \\
\(\infty\) & $-4.386$ & $-3.432$ & $-20.541$ & $-1.15768$ \\
\bottomrule\end{tabular}}
\end{minipage}\par\medskip

Oxygen relaxation strongly changes the absolute values of both nearest-neighbor interactions, but the minimum stiffness hardly changes (Table~S7). The difference \(J_{1}^{P} - J_{1}^{AP}\) is negative even when the oxygen polarization is fixed. For a normalized Fe soft-mode eigenvector at \(\mathbf{q}_{*} = (1/2,1/2,0)\) in magnetic reciprocal coordinates the norm of the induced oxygen polarization is about \(5 \times 10^{- 5}\), compared with 0.0351 for uniform AFM canting. Before the on-site refit, the oxygen relaxation corrections to these stiffnesses are \(- 5.9 \times 10^{- 5}\) and \(- 31.20\) meV/\(\mu_{B}^{2}\). The spin perturbations acting on oxygen from the different Fe sites nearly cancel in the soft mode. This accounts for the weak effect of ligand relaxation on its stiffness even though individual real-space exchange coefficients change substantially.

In the orbital decomposition of the correction in Eq.~(S17), the contributions are \((0.030,0.542,6.724)\) meV for \(J_{1}^{P}\). The three contributions are from \(e_{g}\)--\(e_{g}\), \(t_{2g}\)--\(t_{2g}\) and combined mixed channels, respectively. For \(J_{1}^{AP}\) the corresponding values are \((0.124,0.567,6.769)\) meV. For \(J_{2}\) they are \((8.837,0.691, - 0.253)\) meV. Thus the oxygen correction to nearest-neighbor exchange comes predominantly from mixed orbital terms, whereas the correction to the second-neighbor exchange is predominantly \(e_{g}\)--\(e_{g}\). These components describe the projected inverse-response correction; they do not isolate individual virtual hopping processes.

\subsection*{B. Comparison of matched field and moment Hessians}

To compare rotations of the moments and the exchange fields, we use the same orbital spin densities \(\mathbf{m}\) and fields \(\mathbf{b}\) in both calculations. We assume a positive definite bare susceptibility \(\chi^{0}\) and a Hermitian local interaction \(I\) with \(I\mathbf{m} = \mathbf{b}\). In units of the change in moment, the two stiffness matrices are

\begin{equation*}
\fitwidth{0.92\linewidth}{$\displaystyle K^{M} = \left( \chi^{0} \right)^{- 1} - I,\quad\quad K^{B} = I - I\chi^{0}I.$}\tag{S18}
\end{equation*}

For the field rotation we set \(\delta\mathbf{b} = I\delta\mathbf{m}\). Subtracting the two stiffness matrices gives

\begin{equation*}
\fitwidth{0.92\linewidth}{$\displaystyle K^{M} - K^{B} = \left( 1 - I\chi^{0} \right)\left( \chi^{0} \right)^{- 1}\left( 1 - \chi^{0}I \right) \succcurlyeq 0.$}\tag{S19}
\end{equation*}

Thus a prescribed change in the moment costs at least as much energy as the corresponding change in the field in this quadratic model. The same inequality holds for coherent rotations if the moment and field changes per unit angle, \(V\) and \(W\), satisfy \(V^{\dagger}W = W^{\dagger}V = C\), where \(C\) is the common second-derivative term. The difference between \(V^{\dagger}\left( \chi^{0} \right)^{- 1}V - C\) and \(C - W^{\dagger}\chi^{0}W\) is then \(\left( V - \chi^{0}W \right)^{\dagger}\left( \chi^{0} \right)^{- 1}\left( V - \chi^{0}W \right)\). Projecting both matrices onto the same variables preserves the inequality. Independently chosen rotations of a nonlocal field need not satisfy this condition.

We determine the reference field from \(\mathbf{b} = \chi^{0}(0)^{- 1}\mathbf{m}\) using the diagonal orbital variables with the oxygen and \(s\) polarizations relaxed. In the \(16^{3}\) calculation the matched field-rotation model gives \(J_{1}^{P} = 2.967\), \(J_{1}^{AP} = 4.075\) and \(J_{2} = - 10.734\) meV. The matched coherent moment model gives \(2.910\), \(4.028\) and \(- 11.266\) meV, respectively. The minimum stiffnesses are \(- 1.1600\) and \(- 1.1577\) meV/\(\mu_{B}^{2}\). The matrix identity is satisfied within numerical precision. Both derivatives give the negative mode, in contrast to the archived magnetic RKKY calculation. The change from a field to a moment derivative does not account for the instability with these reference fields and magnetic variables.

\subsection*{C. Off-diagonal spin density}

For orbitals \(a,b\) on one Fe atom, \(\rho_{ab}\) is a \(2 \times 2\) matrix in spin space. The spin density and its bare response to a field coupled to the orbital pair \(c,d\) are

\begin{equation*}
\fitwidth{0.92\linewidth}{$\displaystyle m_{ab}^{\mu} = {Tr}_{spin}\left( \sigma_{\mu}\rho_{ab} \right),\quad\quad\chi_{ab;cd}^{0,\mu\nu} = \Pi\left\lbrack \left| b\rangle\langle a \right|\,\sigma_{\mu},\left| d\rangle\langle c \right|\,\sigma_{\nu} \right\rbrack.$}\tag{S20}
\end{equation*}

Here \(\sigma_{\mu}\) and \(\sigma_{\nu}\) are Pauli matrices. We evaluate the response in the orbital basis by imaginary-time convolution with 80 integration points and check it against direct band summation. For the inversion we express each Hermitian spin-density matrix in an orthonormal basis. Its real components are \(m_{aa}^{\mu}\), \(\sqrt{2}\, Re\, m_{ab}^{\mu}\) and \(\sqrt{2}\, Im\, m_{ab}^{\mu}\) for \(a < b\) in the last two groups. For \(n\) orbitals these groups contain \(n\), \(n(n - 1)/2\) and \(n(n - 1)/2\) components, respectively. We retain all 25 components for the Fe \(d\) shell or all 36 for the \(d,s\) shell. Oxygen enters through the electronic Green functions and its polarization is unconstrained.

For the on-site field \(\mathbf{b}_{loc}\) in each projection the residual of the uniform identity with the actual on-site field is

\begin{equation*}
\fitwidth{0.92\linewidth}{$\displaystyle r_{loc} = \frac{\parallel \chi^{0}(0)\mathbf{b}_{loc} - \mathbf{m} \parallel}{\parallel \mathbf{m} \parallel}.$}\tag{S21}
\end{equation*}

It decreases from 13.95\% for the diagonal \(d,s\) projection to 1.68\% for the complete on-site matrix. The nonzero residual includes the effects of the omitted nonlocal field and of the assumed cross-spin Wannier correspondence. To compare the projected field and moment response on equal terms we again fit \(\mathbf{b}\) to the uniform identity.

\par\medskip\noindent\begin{minipage}{\linewidth}
\small \textbf{TABLE S8.} Lowest transverse stiffness \(K_{*}\) at \(\mathbf{q}_{*} = (1/2,1/2,0)\) in meV/\(\mu_{B}^{2}\) for coherent rotations on \(16^{3}\) meshes. We use the same field fitted to a uniform rotation for both field (\(B\)) and moment (\(M\)) rotations. The last column counts wave vectors at which the lowest moment stiffness is below \(- 10^{- 6}\) meV/\(\mu_{B}^{2}\).\par\smallskip
\centering\setlength{\tabcolsep}{5pt}\renewcommand{\arraystretch}{1.12}
\fitwidth{\linewidth}{\begin{tabular}{@{}lccccc@{}}\toprule
\textbf{Subspace} & \textbf{Dimension} & \(r_{loc}\) \textbf{(\%)} & \(K_{*}^{B}\) & \(K_{*}^{M}\) & \textbf{Count} \\
\midrule
Diagonal \(d\) & $10$ & $13.96$ & $-1.160$ & $-1.158$ & $75$ \\
Complete \(d\) & $50$ & $1.57$ & $0.095$ & $0.225$ & $0$ \\
Diagonal \(d,s\) & $12$ & $13.95$ & $-1.107$ & $-1.095$ & $75$ \\
Complete \(d,s\) & $72$ & $1.68$ & $0.523$ & $0.719$ & $0$ \\
\bottomrule\end{tabular}}
\end{minipage}\par\medskip

The inclusion of off-diagonal spin densities changes the sign of the soft-mode stiffness (Table~S8). The coherent moment response in the complete on-site basis is nonnegative at all points of both the \(12^{3}\) and \(16^{3}\) meshes. In the complete \(d,s\) subspace the soft-mode stiffness changes from 0.718491 to 0.718567 meV/\(\mu_{B}^{2}\) upon mesh refinement. The corresponding \(J_{1}^{P},J_{1}^{AP},J_{2}\) values are \(( - 0.5020, - 1.0078, - 12.8425)\) and \(( - 0.5019, - 1.0077, - 12.8424)\) meV. The sign of \(J_{1}^{P} - J_{1}^{AP}\) is restored without changing the bands or fitting any bond exchange. The coherent calculation still constrains the relative orbital polarizations.

\subsection*{D. Relaxation of the complete orbital matrix}

The field fitted to the uniform identity does not uniquely determine the local interaction matrix. We test two symmetric matrices on each Fe site:

\begin{equation*}
\fitwidth{0.92\linewidth}{$\displaystyle I_{i}^{(1)} = \frac{\mathbf{b}_{i}\mathbf{b}_{i}^{T}}{\mathbf{b}_{i}^{T}\mathbf{m}_{i}},$}\tag{S22}
\end{equation*}

\begin{equation*}
\fitwidth{0.92\linewidth}{$\displaystyle I_{i}^{(2)} = \frac{\mathbf{b}_{i}\mathbf{m}_{i}^{T} + \mathbf{m}_{i}\mathbf{b}_{i}^{T}}{\mathbf{m}_{i}^{T}\mathbf{m}_{i}} - \frac{\left( \mathbf{b}_{i}^{T}\mathbf{m}_{i} \right)\mathbf{m}_{i}\mathbf{m}_{i}^{T}}{\left( \mathbf{m}_{i}^{T}\mathbf{m}_{i} \right)^{2}}.$}\tag{S23}
\end{equation*}

Both interactions give \(I_{i}\mathbf{m}_{i} = \mathbf{b}_{i}\). The first has rank one and is positive semidefinite for \(\mathbf{b}_{i}^{T}\mathbf{m}_{i} > 0\). Among symmetric matrices satisfying the same condition, the second minimizes the sum of the squared matrix elements. Both formulas avoid dividing by small individual components of \(\mathbf{m}_{i}\).

For each of the two circular components, \(\delta M_{x} \pm i\delta M_{y}\), we calculate the orbital stiffness \(K_{\pm} = \left( \chi_{\pm}^{0} \right)^{- 1} - I\). We then minimize the energy over the orbital spin densities at fixed Fe moments. This gives the two-sublattice stiffnesses \(K_{\pm ,eff}\) without an additional energy cost for relative rotations of the orbitals.

At 300 K on the \(16^{3}\) mesh the minimum internal eigenvalue for the rank-one model is 2.9125 eV/\(\mu_{B}^{2}\), the uniform canting stiffness is 18.346 meV/\(\mu_{B}^{2}\), and the soft-mode stiffness is 0.5227 meV/\(\mu_{B}^{2}\). Neither kernel has a negative collective eigenvalue at nonzero sampled wavevectors.

The corresponding \(12^{3}\) values are 2.9125 eV/\(\mu_{B}^{2}\), 18.346 and 0.5226 meV/\(\mu_{B}^{2}\).

For an imposed rotation in the \(xz\) plane the \(y\) component of each moment stays fixed. Its energy cost is set by the average stiffness \(\left( K_{+ ,eff} + K_{- ,eff} \right)/2\) of the two circular components. Averaging the susceptibilities before inversion would allow the moments to move along \(y\) as well. The two procedures agree closely away from \(\Gamma\).

We fit the field to the average bare susceptibility. The relative error in the uniform rotation condition for the circular components is \(7.85 \times 10^{- 4}\). Near \(\Gamma\) a uniform rotation costs almost no energy. Inverting the average interacting susceptibility then magnifies this small error and can produce a spurious gap.

\par\medskip\noindent\begin{minipage}{\linewidth}
\small \textbf{TABLE S9.} FeO exchange in meV from the full orbital response, \(16^{3}\) meshes. The last four rows use the complete \(d,s\) matrix. The relaxed rows use the constrained rotation Hessian; \(h_{orb}\) here is the added stiffness against relative orbital rotations in eV/\(\mu_{B}^{2}\). \(\Delta J_{1} = J_{1}^{P} - J_{1}^{AP}\). Earlier diagonal-response results are included for comparison.\par\smallskip
\centering\setlength{\tabcolsep}{5pt}\renewcommand{\arraystretch}{1.12}
\fitwidth{\linewidth}{\begin{tabular}{@{}lcccc@{}}\toprule
\textbf{Model} & \(J_{1}^{P}\) & \(J_{1}^{AP}\) & \(J_{2}\) & \(\Delta J_{1}\) \\
\midrule
Local RPT & $0.327$ & $-0.235$ & $-10.851$ & $0.561$ \\
Diagonal, relaxed & $3.039$ & $4.150$ & $-10.821$ & $-1.111$ \\
Coherent, full \(d\) & $-0.814$ & $-0.910$ & $-11.830$ & $0.096$ \\
Coherent, full \(d,s\) & $-0.502$ & $-1.008$ & $-12.842$ & $0.506$ \\
Relaxed, rank one (\(h_{orb} = 0\)) & $0.731$ & $0.431$ & $-10.368$ & $0.300$ \\
Relaxed, minimum norm (\(h_{orb} = 0\)) & $0.728$ & $0.428$ & $-10.370$ & $0.300$ \\
Relaxed, rank one (\(h_{orb} = 3\)) & $0.692$ & $0.330$ & $-10.669$ & $0.362$ \\
\bottomrule\end{tabular}}
\end{minipage}\par\medskip

Both relaxed full-matrix kernels give ferromagnetic nearest-neighbor interactions with positive \(\Delta J_{1}\), and a dominant AFM second-neighbor interaction within 4.5\% of local RPT. The reversal of \(\Delta J_{1}\) in the diagonal model is therefore not inherent to the inverse-response method. The two kernels give nearly identical exchange (Table~S9), although neither is derived from the microscopic interaction.

\subsection*{E. Orbital-basis invariance and kernel dependence}

The change of sign of the soft-mode stiffness was independently checked by direct band summation at \(\Gamma\) and \(\mathbf{q}_{*}\). For the complete \(d,s\) moment Hessian the \(12^{3}\) calculation gives \(0.718491\) meV/\(\mu_{B}^{2}\) at \(\mathbf{q}_{*}\), compared with \(- 1.094822\) meV/\(\mu_{B}^{2}\) in the diagonal space. The local uniform-identity residuals are 1.685\% and 13.951\%, respectively.

A change of orbital basis mixes diagonal and off-diagonal elements of the spin density. If \(U\) represents this transformation in the spin-density coordinates, then \(\chi^{0} \mapsto U\chi^{0}U^{T}\), \(\mathbf{m} \mapsto U\mathbf{m}\), and \(I \mapsto UIU^{T}\). Keeping only the diagonal elements therefore makes the result depend on the basis. We tested 100 independent random real orthogonal transformations of the \(d\) orbitals at the two Fe sites, with the same transformations for both spin spaces and the \(s\) orbitals unchanged. The coherent full-matrix stiffness changes by less than \(7 \times 10^{- 13}\) meV/\(\mu_{B}^{2}\); the diagonal moment stiffness ranges from \(- 1.081\) to \(- 0.811\) meV/\(\mu_{B}^{2}\). All these diagonal projections remain unstable. The invariance holds within the assumed common Wannier basis; it does not establish the cross-spin Wannier correspondence.

We also added \(\delta I\left( 1 - \mathbf{m}_{i}\mathbf{m}_{i}^{T}/ \parallel \mathbf{m}_{i} \parallel^{2} \right)\) to the fitted rank-one kernel on each Fe. This leaves \(I_{i}\mathbf{m}_{i} = \mathbf{b}_{i}\) unchanged. At \(\delta I = 2.8\) eV the soft-mode stiffness is reduced from 0.5226 to 0.0432 meV/\(\mu_{B}^{2}\); at 2.9 eV it becomes negative even though the internal block at \(\mathbf{q}_{*}\) remains positive. For larger changes the internal block itself becomes unstable. The uniform identity therefore does not guarantee stability of the complete response, even with the full orbital matrix. No experimental exchange enters this variation of the kernel.

\section*{S8. EXCHANGE COEFFICIENTS FOR DISTANT COORDINATION SHELLS}

\par\medskip\noindent\begin{minipage}{\linewidth}
\small \textbf{TABLE S10.} Exchange in meV between Fe1 and its neighbors out to 9.5~Å~on matched \(16^{3}\) meshes. The bond length is \(r\) and \(n\) counts neighbors of each type. The inverse susceptibility uses the diagonal orbital spin densities. In the last column the stiffness against relative orbital rotations is \(h_{orb} = 3\) eV/\(\mu_{B}^{2}\).\par\smallskip
\centering\setlength{\tabcolsep}{5pt}\renewcommand{\arraystretch}{1.12}
\fitwidth{\linewidth}{\begin{tabular}{@{}lcccccc@{}}\toprule
\(r\) \textbf{(Å)} & \textbf{Alignment} & \(n\) & \textbf{Local} & \textbf{Atomic} & \textbf{Coherent} & \textbf{Relaxed} \\
\midrule
3.065 & P & $6$ & $0.3266$ & $4.9445$ & $2.6894$ & $3.0393$ \\
3.065 & AP & $6$ & $-0.2346$ & $5.0798$ & $3.8717$ & $4.1504$ \\
4.334 & AP & $6$ & $-10.8512$ & $-1.6461$ & $-12.0858$ & $-10.8214$ \\
5.308 & P & $12$ & $0.0265$ & $0.0599$ & $-0.0328$ & $0.0122$ \\
5.308 & AP & $12$ & $-0.0344$ & $0.0353$ & $-0.1225$ & $-0.0549$ \\
6.129 & P & $12$ & $-0.1952$ & $-0.5482$ & $-0.4739$ & $-0.2916$ \\
6.853 & P & $12$ & $-0.0864$ & $-0.0758$ & $-0.0814$ & $-0.0537$ \\
6.853 & AP & $12$ & $-0.0803$ & $-0.0848$ & $-0.1215$ & $-0.0784$ \\
7.507 & AP & $8$ & $-0.0033$ & $-0.0115$ & $0.0038$ & $0.0033$ \\
8.108 & P & $24$ & $-0.0047$ & $-0.0011$ & $-0.0075$ & $-0.0047$ \\
8.108 & AP & $24$ & $-0.0005$ & $0.0128$ & $-0.0025$ & $-0.0003$ \\
8.668 & P & $6$ & $0.1495$ & $0.0441$ & $-0.0230$ & $0.0964$ \\
9.194 & P & $18$ & $-0.0023$ & $0.0107$ & $-0.0059$ & $-0.0032$ \\
9.194 & AP & $18$ & $-0.0058$ & $-0.0071$ & $-0.0075$ & $-0.0065$ \\
\bottomrule\end{tabular}}
\end{minipage}\par\medskip

Table~S10 lists the shell averages for the local and projected inverse-response models. The Fourier coefficients are calculated before averaging over bond classes.

\section*{S9. REAL-SPACE SHORT-RANGE APPROXIMATION FOR THE REDUCED RESPONSE}

At zero temperature we use two variables on each Fe atom, the total spin density and the combination of orbital spin densities that couples to the fitted field. For the rank-one interaction these four variables give the exact atomic susceptibility. We denote their bare response by \(C\left( \mathbf{q} \right)\). Averaging over the magnetic Brillouin zone gives the on-site \(2 \times 2\) blocks of \(d\). The response between sites is \(v = C - d\).

We put the two atomic moments (\(M\)) first and the internal variables (\(r\)) last. Including the interaction strength in the definition of the last two variables gives \(I_{r} = diag(0,0,1,1)\). The first three terms in the expansion of \(C^{- 1} - I_{r}\) are \(A_{0} = d^{- 1} - I_{r}\), \(A_{1} = - d^{- 1}vd^{- 1}\) and \(A_{2} = d^{- 1}vd^{- 1}vd^{- 1}\). For a fixed change of the two Fe moments, the local energy is lowest when the four variables change according to

\begin{equation*}
\fitwidth{0.92\linewidth}{$\displaystyle L = \begin{pmatrix}
1_{2} \\
 - \left( A_{0,rr} \right)^{- 1}A_{0,rM}
\end{pmatrix}.$}\tag{S24}
\end{equation*}

For each circular channel the first- and second-order relaxed inverse responses are

\begin{equation*}
\fitwidth{0.92\linewidth}{$\displaystyle X^{(1)} = L^{\dagger}\left( A_{0} + A_{1} \right)L,$}\tag{S25}
\end{equation*}

\begin{equation*}
\fitwidth{0.92\linewidth}{$\displaystyle X^{(2)} = X^{(1)} + L^{\dagger}A_{2}L - \left\lbrack \left( A_{1}L \right)_{r} \right\rbrack^{\dagger}\left( A_{0,rr} \right)^{- 1}\left( A_{1}L \right)_{r}.$}\tag{S26}
\end{equation*}

The last term in second order accounts for the redistribution of spin density on an atom in response to the fields from its neighbors. For comparison we minimize the quadratic energy given by \(C^{- 1} - I_{r}\) over the internal variables. Their local stiffness is positive for both circular components. We Fourier transform the mean of the two stiffnesses and use the moment factors and normalization of Sec.~S16.

\par\medskip\noindent\begin{minipage}{\linewidth}
\small \textbf{TABLE S11.} Comparison of real-space short-range approximation (RSA), second order and full inversion of the same reduced susceptibility. Neutral FeO, \(T_{e} = 0\), \(12^{3}\) electronic and \(6^{3}\) magnetic meshes. Exchange in meV.\par\smallskip
\centering\setlength{\tabcolsep}{5pt}\renewcommand{\arraystretch}{1.12}
\fitwidth{\linewidth}{\begin{tabular}{@{}lccc@{}}\toprule
\textbf{Bond} & \textbf{RSA} & \textbf{Second order} & \textbf{Full inverse} \\
\midrule
\(J_{1}^{P}\) & $0.715673$ & $0.731234$ & $0.731270$ \\
\(J_{1}^{AP}\) & $0.417294$ & $0.431382$ & $0.431421$ \\
\(J_{2}\) & $-10.364322$ & $-10.368153$ & $-10.368167$ \\
\(J_{3}^{P}\) & $0.025148$ & $0.033704$ & $0.033712$ \\
\(J_{3}^{AP}\) & $-0.032159$ & $-0.024515$ & $-0.024505$ \\
\(J_{4}\) & $-0.191383$ & $-0.197656$ & $-0.197720$ \\
\(J_{5}^{P}\) & $-0.081790$ & $-0.073125$ & $-0.073112$ \\
\(J_{5}^{AP}\) & $-0.079080$ & $-0.071191$ & $-0.071176$ \\
\bottomrule\end{tabular}}
\end{minipage}\par\medskip

The full inversion reproduces the zero-temperature atomic response to within \(5.1 \times 10^{- 17}\) in inverse-response units. The leading RSA term gives the dominant exchange; the second-order paths through other atoms account for most of the difference for the weaker bonds. These are approximations to the same fitted local interaction, not independent determinations of the microscopic DFT+\(U\) kernel. No metallic or relativistic RSA calculation is made here.

\section*{S10. NONCOLLINEAR RESPONSE AND EXCHANGE IN CONSTRAINED FeO}

The large longitudinal stiffness of the ordered insulating AFM reference need not persist when the moments are rotated. To test this dependence we impose directions

\begin{equation*}
\fitwidth{0.92\linewidth}{$\displaystyle \mathbf{e}_{1} = \left( \sin\theta,0,cos\theta \right),\quad\quad\mathbf{e}_{2} = \left( \sin\theta,0, - cos\theta \right).$}\tag{S27}
\end{equation*}

The relative angle \(\phi\) is \(\pi - 2\theta\). We compare rotation of the on-site Fe magnetic fields alone with the direction-dependent anticommutator continuation of the residual potential. In the latter construction the residual spin-dependent matrix \(B_{r}\left( \mathbf{k} \right)\) is continued as \(\{ D_{z},B_{r}\}/2\) and \(\{ D_{x},B_{r}\}/2\) in its \(z\) and \(x\) spin components. \(D_{z}\) equals \(\cos\theta\) on Fe and 1 on O; \(D_{x}\) equals \(+ sin\theta\) on Fe1, \(- sin\theta\) on Fe2 and zero on O, since \(B_{r}\) already contains the signed AFM field. The two prescriptions give the same collinear Hamiltonian at \(\theta = 0\) but different energies in general at other angles.

When the residual field rotates with the moments, increasing \(\theta\) from 0 to 90 degrees raises the mean Fe moment from 3.644 to 3.773 \(\mu_{B}\). The gap decreases from 1.664 to 0.989 eV (\(8^{3}\) mesh). The bare longitudinal stiffness at \(\mathbf{q}_{*}\) increases from 5.455 to 6.218 eV/\(\mu_{B}^{2}\). With \(L\) and \(T\) denoting longitudinal and transverse components and \(\parallel \cdot \parallel_{F}\) the square root of the sum of squared absolute matrix elements, the normalized mixed susceptibility \(\parallel \chi^{0,LT} \parallel_{F}/\left( \parallel \chi^{0,LL} \parallel_{F} \parallel \chi^{0,TT} \parallel_{F} \right)^{1/2}\) reaches 4.68\% near perpendicular moments at this wavevector. Allowing atomic transverse variation lowers the bare longitudinal stiffness by less than 1\% there.

We also kept the rank-one interaction fitted to a common rotation in AFM-II. Writing this interaction as \(I = gg^{\dagger}\), we find that the largest eigenvalue of \(g^{\dagger}\chi^{0}g\) exceeds one in the canted states (1.017 and 1.041 at 45 and 90 degrees, respectively). The frozen potentials are not stationary configurations of that interaction model.

\subsection*{A. Local self-consistency with an external residual field}

For the constrained noncollinear states, the local interaction is calibrated to the actual on-site Fe potential instead of the field fitted to the uniform rotation identity in Sec.~S7. Let \(\mathbf{b}_{i}^{loc}\) be the components of the signed on-site exchange potential in the AFM state and let \(\mathbf{m}_{i}^{0}\) be the corresponding reference spin density. With \(g_{i} = \mathbf{b}_{i}^{loc}/\sqrt{\mathbf{b}_{i}^{loc} \cdot \mathbf{m}_{i}^{0}}\), the interaction energy is

\begin{equation*}
\fitwidth{0.92\linewidth}{$\displaystyle E_{int} = - \frac{1}{2}\sum_{i,\mu}^{}\left( g_{i} \cdot \mathbf{m}_{i}^{\mu} \right)^{2}.$}\tag{S28}
\end{equation*}

The spin components are taken in a common frame; a simultaneous rotation of all of them leaves the local interaction invariant. An overall site-dependent sign of \(g_{i}\) has no effect. The self-consistent exchange potential in spin channel \(\mu\) is \(g_{i}p_{i}^{\mu}\), where \(p_{i}^{\mu} = g_{i} \cdot \mathbf{m}_{i}^{\mu}\). The model reproduces the original collinear Hamiltonian and reference moments because \(I_{i}\mathbf{m}_{i}^{0} = \mathbf{b}_{i}^{loc}\) with \(I_{i} = g_{i}g_{i}^{T}\). The residual magnetic potential is either fixed in its AFM orientation or continued as above. It remains a prescribed source, not a variational magnetic degree of freedom.

For local direction constraints use the in-plane axes \(\mathbf{t}_{1} = \left( \cos\theta,0, - sin\theta \right)\) and \(\mathbf{t}_{2} = \left( \cos\theta,0,sin\theta \right)\), \(\mathbf{y} = (0,1,0)\) and \(\mathbf{l}_{i} = \mathbf{e}_{i}\). We add \(- \sum_{i}^{}\boldsymbol{\lambda}_{i} \cdot {\hat{\mathbf{M}}}_{i}\) to the one-electron Hamiltonian, where \(\boldsymbol{\lambda}_{i}\) is transverse to \(\mathbf{e}_{i}\), and solve for the six \(p_{i}^{\mu}\) and four transverse constraining fields at fixed electron number. The two transverse components of the atomic moments vanish in the local frames. At the solution the free energy is the constrained electronic free energy plus \(\sum_{i\mu}^{}\left( p_{i}^{\mu} \right)^{2}/2\), which removes the interaction double counting. The constraining-field energy has zero expectation for the specified directions.

The Fe moment increases by 3.7\% over the full canting interval for the direction-dependent prescription. The difference between the self-consistent and frozen constrained results is less than \(0.005\,\mu_{B}\) at every sampled angle. The electronic gap decreases to 1.010 eV in the self-consistent parallel state. The moment magnitude is free to relax but changes little when the local exchange field is recalculated. This result applies to Eq.~(S28) with the external residual potential, not to fully self-consistent noncollinear DFT.

To calculate the longitudinal susceptibility at fixed moment directions we choose transverse fields that cancel any transverse change in the moments. Let \(L\) and \(T\) denote the longitudinal and transverse components and \(p\) the six internal fields normalized as in Eq.~(S28). We denote the bare susceptibility under this constraint by \({\overline{\chi}}^{0}\) and the interacting longitudinal susceptibility by \(\chi_{constr}^{LL}\). Eliminating the transverse fields gives

\begin{equation*}
\fitwidth{0.92\linewidth}{$\displaystyle \begin{gathered}{\overline{\chi}}_{ab}^{0} = \chi_{ab}^{0} - \chi_{aT}^{0}\left( \chi_{TT}^{0} \right)^{- 1}\chi_{Tb}^{0},\quad\quad a,b \in \{ L,p\},\\
\chi_{constr}^{LL} = {\overline{\chi}}_{LL}^{0} + {\overline{\chi}}_{Lp}^{0}\left( 1 - {\overline{\chi}}_{pp}^{0} \right)^{- 1}{\overline{\chi}}_{pL}^{0}.\end{gathered}$}\tag{S29}
\end{equation*}

The interaction factors are included in the \(p\) vertices. The internal block is positive at the sampled configurations. The constrained interacting longitudinal stiffness at \(\mathbf{q}_{*}\) increases from 4.958 to 5.964 eV/\(\mu_{B}^{2}\) on the \(8^{3}\) mesh (bare stiffness 5.455 to 6.359 eV/\(\mu_{B}^{2}\)). The \(12^{3}\) mesh gives 4.958, 5.194 and 5.960 eV/\(\mu_{B}^{2}\) at \(\theta = 0,45,90\) degrees. A finite-difference test using longitudinal fields of 1 meV at these angles gives agreement with the analytic uniform constrained susceptibility to about \(10^{- 8}\,\mu_{B}^{2}\)/eV.

The two prescriptions give similar moments and longitudinal stiffnesses but different rotational energies. For the fixed and direction-dependent residual potentials, the free-energy changes from AFM to parallel alignment are \(- 64.59\) and \(+ 131.89\) meV/cell, respectively (\(8^{3}\) mesh). Along the entire canting path the second derivative \(d^{2}F/d\theta^{2}\) at \(\theta = 0,45,90\) degrees is \((168.51, - 173.56, - 741.57)\) and \((324.93, - 3.55, - 702.50)\) meV/cell/rad\(^{2}\), respectively, from finite differences of independently converged configurations. A configuration-independent Heisenberg energy along this path would give \(F - F(0) = A\sin^{2}\theta\), with second derivative \(2A\cos 2\theta\). Neither prescription is quantitatively described by this angular dependence. The two paths use different external residual potentials, so their energies cannot select the physical magnetic ground state.

\subsection*{B. Bond-resolved noncollinear exchange tensors}

During each rotation we hold the residual magnetic potential fixed. Let \(A\) denote the six components of the two Fe moments and \(p\) the six internal field variables. To find the energy cost of changing the Fe moments, we first minimize the energy over \(p\) at fixed \(A\). Where the atomic susceptibility is invertible, this gives the same stiffness as direct inversion. We calculate it as follows.

\begin{equation*}
\fitwidth{0.92\linewidth}{$\displaystyle S = 1 - \chi_{pp}^{0} + \chi_{pA}^{0}\left( \chi_{AA}^{0} \right)^{- 1}\chi_{Ap}^{0},$}\tag{S30}
\end{equation*}

\begin{equation*}
\fitwidth{0.92\linewidth}{$\displaystyle K = \left( \chi_{AA}^{0} \right)^{- 1} - \left( \chi_{AA}^{0} \right)^{- 1}\chi_{Ap}^{0}S^{- 1}\chi_{pA}^{0}\left( \chi_{AA}^{0} \right)^{- 1}.$}\tag{S31}
\end{equation*}

The matrix \(S\) gives the energy cost of changing the internal fields while holding the atomic moments fixed. If \(S\) is positive definite, the internal fields have a minimum even when a rotation of the moments lowers the energy. The resulting moment stiffness is \(K\). We calculate the response from imaginary-time Green functions and check it by direct band summation and Eq.~(S29).

For a bond between distinct sites \(i,j\) with lattice translation \(\mathbf{R}_{ij}\), we sum over \(N_{q}\) magnetic wave vectors to obtain

\begin{equation*}
\fitwidth{0.92\linewidth}{$\displaystyle \mathcal{J}_{ij}^{\mu\nu} = - \frac{M_{i}M_{j}}{2N_{q}}\sum_{\mathbf{q}}^{}K_{ij}^{\mu\nu}\left( \mathbf{q} \right)e^{- i\mathbf{q} \cdot \mathbf{R}_{ij}}.$}\tag{S32}
\end{equation*}

Here \(M_{i} > 0\) is the reference moment magnitude, and \(\mu,\nu \in \{ t,y,l\}\) label components in the local frames. All coefficients are in energy units: the longitudinal variables are fractional changes of the reference moment. The sign of the in-plane coordinate on Fe2 is specified by \(\mathbf{t}_{2}\) above; at parallel alignment \(\mathbf{t}_{1} = - \mathbf{t}_{2}\) even though \(\mathbf{y}\) is common. The explicit variation of the prescribed residual potential is not included in Eq.~(S32).

\par\medskip\noindent\begin{minipage}{\linewidth}
\small \textbf{TABLE S12.} FeO bond tensor components in meV from Eq.~(S32), matched \(12^{3}\) meshes, 300 K. Direction-dependent residual potential, held fixed during the derivatives. \(\phi = 180^{\circ} - 2\theta\) is the relative moment angle for bonds connecting the two magnetic sublattices; same-sublattice moments remain parallel. Values are averaged over bonds from Fe1.\par\smallskip
\centering\setlength{\tabcolsep}{5pt}\renewcommand{\arraystretch}{1.12}
\fitwidth{\linewidth}{\begin{tabular}{@{}lcccccc@{}}\toprule
\(\phi\) & \textbf{Bond} & \(\mathcal{J}^{tt}\) & \(\mathcal{J}^{yy}\) & \(\mathcal{J}^{tL}\) & \(\mathcal{J}^{Lt}\) & \(\mathcal{J}^{LL}\) \\
\midrule
180 & \(J_{1}\), same & $0.322$ & $0.322$ & $0$ & $0$ & $-812.12$ \\
180 & \(J_{1}\), opposite & $-0.237$ & $-0.237$ & $0$ & $0$ & $310.78$ \\
180 & \(J_{2}\) & $-10.713$ & $-10.713$ & $0$ & $0$ & $875.93$ \\
90 & \(J_{1}\), same & $-0.773$ & $0.107$ & $17.08$ & $17.08$ & $-826.04$ \\
90 & \(J_{1}\), opposite & $-1.528$ & $-0.382$ & $37.13$ & $36.96$ & $-313.86$ \\
90 & \(J_{2}\) & $-5.294$ & $-12.469$ & $94.67$ & $94.53$ & $337.42$ \\
0 & \(J_{1}\), same & $-0.161$ & $-0.122$ & $-3.53$ & $-3.53$ & $-1218.59$ \\
0 & \(J_{1}\), opposite & $0.586$ & $-0.623$ & $-6.27$ & $-6.73$ & $-1195.64$ \\
0 & \(J_{2}\) & $15.044$ & $-15.101$ & $-7.40$ & $-7.58$ & $-806.64$ \\
\bottomrule\end{tabular}}
\end{minipage}\par\medskip

In the AFM reference, the transverse \(J_{2}\) agrees closely with local RPT, even though the atomic Hessian of this particular model is not stable. At perpendicular moments \(\mathcal{J}_{2}^{tt}\) and \(\mathcal{J}_{2}^{yy}\) differ by 7.18 meV, and the mixed bond derivative is 94.67 meV (Table~S12). The difference between in-plane and out-of-plane rotation derivatives is not spin-orbit anisotropy.

The large longitudinal coefficients describe derivatives with respect to fractional amplitude variations, not the energy of Heisenberg rotations. The finite mixed response even at parallel Fe moment directions reflects the noncollinear prescribed residual field, which does not in general become a collinear field on all orbitals.

For a variable-magnitude bilinear interaction \(E_{ij} = - 2J_{ij}\mathbf{M}_{i} \cdot \mathbf{M}_{j}/\left( M_{i}^{0}M_{j}^{0} \right)\) (one unordered pair, equivalent to the ordered-pair convention), Eq.~(S32) gives \(\mathcal{J}_{ij}^{\mu\nu} = J_{ij}\mathbf{e}_{i}^{\mu} \cdot \mathbf{e}_{j}^{\nu}\). For the Fe1--Fe2 bond at perpendicular orientations this predicts \(\mathcal{J}^{tt} = 0\), \(\mathcal{J}^{tL} = \mathcal{J}^{Lt} = J_{ij}\). Taking \(\mathcal{J}^{yy} = - 12.469\) meV for the second-neighbor bilinear reference would give a mixed coefficient of \(- 12.469\) meV rather than \(+ 94.67\) meV. Thus the mixed derivative in the calculation cannot be explained by the projection of a single bilinear interaction on the local axes.

The amplitude response to a mixed derivative depends on the longitudinal stiffness. In linear moment coordinates, at fixed transverse variation the minimizing amplitude variation and the corresponding transverse Hessian are

\begin{equation*}
\fitwidth{0.92\linewidth}{$\displaystyle \delta\mathbf{M}_{L} = - \left( K^{LL} \right)^{- 1}K^{LT}\delta\mathbf{M}_{T},$}\tag{S33}
\end{equation*}

\begin{equation*}
\fitwidth{0.92\linewidth}{$\displaystyle K_{rel}^{TT} = K^{TT} - K^{TL}\left( K^{LL} \right)^{- 1}K^{LT}.$}\tag{S34}
\end{equation*}

For perpendicular moments the smallest longitudinal stiffness at the five tested wavevectors is between 5.20 and 6.59 eV/\(\mu_{B}^{2}\). The operator norm of \(\left( K^{LL} \right)^{- 1}K^{LT}\) ranges from 1.96 to 3.78\%. Yet the largest eigenvalue of the positive semidefinite relaxation correction ranges from 2.15 to 9.44 meV/\(\mu_{B}^{2}\). These values refer to the \(8^{3}\) mesh. The latter correction is comparable with the characteristic transverse stiffness, although the induced amplitude variation is small. Thus a small induced change in moment magnitude can substantially lower the transverse stiffness. These are derivatives about a constrained state, not fluctuations about a stable equilibrium.

\subsection*{C. Geometric term in the angular--amplitude Hessian}

For a constrained nonstationary magnetic configuration one must distinguish linear moment coordinates from angular coordinates even in the local limit. At fixed residual potential let \(F\left( \{\mathbf{M}_{i}\} \right)\) be the free energy after internal relaxation, and parameterize \(\mathbf{M}_{i} = \left( M_{i} + u_{i} \right)\mathbf{e}_{i}\left( \vartheta_{i} \right)\), where \(u_{i}\) is an absolute amplitude variation and \(\vartheta_{i}\) is a local in-plane angle. The local moment gradient is \(\nabla_{i}F = \boldsymbol{\lambda}_{i}\) in the sign convention of Sec.~S10~A, with zero longitudinal component when the amplitudes are stationary. The second derivative under a coordinate transformation contains both the transformed linear Hessian and the contraction of the gradient with the second derivative of the coordinate map. In particular,

\begin{equation*}
\fitwidth{0.92\linewidth}{$\displaystyle \frac{\partial^{2}F}{\partial\vartheta_{i}\partial u_{j}} = M_{i}K_{ij}^{tL} + \delta_{ij}\lambda_{i}^{t}.$}\tag{S35}
\end{equation*}

This follows from \(\partial_{\vartheta_{i}}\partial_{u_{i}}\mathbf{M}_{i} = \mathbf{t}_{i}\). For the same one-angle variation, the angular--angular derivative is \(M_{i}M_{j}K_{ij}^{tt} - \delta_{ij}M_{i}\left( \nabla_{i}F \cdot \mathbf{e}_{i} \right)\), which reduces to the first term for relaxed reference amplitudes. The mixed geometric contribution survives as long as the transverse constraining torque is nonzero. It changes no off-site linear moment derivative in Eq.~(S32).

With \(D_{M} = diag\left( M_{i} \right)\) and \(\Lambda = diag\left( \lambda_{i}^{t} \right)\) the angular Hessian relaxed with respect to absolute amplitudes is

\begin{equation*}
\fitwidth{0.92\linewidth}{$\displaystyle \mathcal{H}_{rel} = D_{M}K^{tt}D_{M} - \left( D_{M}K^{tL} + \Lambda \right)\left( K^{LL} \right)^{- 1}\left( K^{Lt}D_{M} + \Lambda \right).$}\tag{S36}
\end{equation*}

At nonzero torque, the Schur complement in angular and amplitude variables must include this chain-rule term. It applies to derivatives with the external residual potential fixed. Along the direction-dependent path, explicit first and second derivatives of that potential must also be included.

\par\medskip\noindent\begin{minipage}{\linewidth}
\small \textbf{TABLE S13.} Mixed sublattice angular derivative of the amplitude-relaxed constrained free energy (meV/cell/rad\(^{2}\)), with and without the term in Eq.~(S35). \(8^{3}\) electronic mesh, direction-dependent reference, fixed residual potential during independently converged finite differences (FD), angular step \({0.5}^{\circ}\).\par\smallskip
\centering\setlength{\tabcolsep}{5pt}\renewcommand{\arraystretch}{1.12}
\fitwidth{\linewidth}{\begin{tabular}{@{}lccc@{}}\toprule
\textbf{Relative angle} & \textbf{Without} \(\Lambda\) & \textbf{With} \(\Lambda\) & \textbf{FD} \\
\midrule
180\(^{\circ}\) & $134.2574$ & $134.2574$ & $134.2553$ \\
90\(^{\circ}\) & $22.4390$ & $25.7775$ & $25.7749$ \\
0\(^{\circ}\) & $-192.9084$ & $-192.7632$ & $-192.7534$ \\
\bottomrule\end{tabular}}
\end{minipage}\par\medskip

Including the torque term changes the mixed derivative in the perpendicular state by 3.34 meV/cell/rad\(^{2}\) and brings it into agreement with the finite-angle result (Table~S13). The residual errors decrease with the angle step. The torque term is required even when the amplitude changes are small.

\subsection*{D. Stability and limits of the constrained model}

The bond tensors converge between the \(8^{3}\) and \(12^{3}\) matched meshes for the direction-dependent continuation: the maximum change among shell-averaged components is 0.032 meV for the transverse elements, 0.029 meV for the mixed elements and 0.866 meV for the longitudinal elements. The direct and Fourier bubble calculations agree to better than \(3 \times 10^{- 10}\) in the response normalization. However, the actual-on-site-field kernel in Eq.~(S28) does not satisfy the full transverse Ward identity, since the residual magnetic potential is an external source.

The smallest fixed-amplitude transverse stiffness over the \(12^{3}\) magnetic mesh is \(- 13.881\), \(- 22.648\) and \(- 32.848\) meV/\(\mu_{B}^{2}\) at \(\theta = 0,45,90\) degrees. Every sampled wavevector has a negative transverse eigenvalue for each of these three reference states. The internal block \(S\) and constrained longitudinal block are positive. These derivatives are valid for the specified constrained functional, but do not determine an equilibrium noncollinear magnon spectrum. The stable response of Sec.~S7 uses a different kernel fitted to the uniform rotation identity.

\section*{S11. MOMENT FORMATION IN THE FROZEN-FIELD MODEL}

We start with the field \(B_{i}\) of the five \(d\) orbitals on each Fe site {[}Eq.~(S13){]}. The remaining field is \(R = B - B_{1} - B_{2}\). Let \(P_{i}\) project onto the orbitals of Fe site \(i\). We give each Fe orbital unit weight on its own site and each O orbital half weight on each site. Thus \(W_{i} = P_{i} + \left( 1 - P_{1} - P_{2} \right)/2\). For each matrix element of \(R\) we average the weights of the two orbitals. At equal wave vectors the field assigned to Fe site \(i\) is

\begin{equation*}
\fitwidth{0.92\linewidth}{$\displaystyle B_{i}^{amp} = B_{i} + \frac{1}{2}\left( W_{i}R + RW_{i} \right).$}
\end{equation*}

Since \(W_{1} + W_{2} = 1\), the two fields sum to \(B\). In the notation of the main paper \({\tilde{B}}_{1} = B_{1}^{amp}\) and \({\tilde{B}}_{2} = - B_{2}^{amp}\). The opposite directions of the fields in AFM-II supply the second minus sign. At \(x = 1\) we recover the original Hamiltonian.

The energy per Fe is the band free energy plus \(x^{2}\left( \mathcal{Q}_{1} + \mathcal{Q}_{2} \right)/4\). Here \(\mathcal{Q}_{i}\) is the expectation value per magnetic cell of the Fe field operator along its local direction in the neutral reference state. On the \(12^{3}\) mesh we obtain \(\mathcal{Q}_{1} = 12.3153\) eV and \(\mathcal{Q}_{2} = 12.3219\) eV. These values are unchanged at the quoted precision between 300 and 4.2 K. They make the neutral AFM-II energy stationary at \(x = 1\). The moment directions can differ slightly from the imposed field directions.

To calculate the linear moment-formation response we diagonalize \(H_{0}\) and obtain the bare response blocks \(C_{SS},C_{SB},C_{BS},C_{BB}\) of the atomic moments (\(S\)) and the two internal fields (\(B\)). With \(Q = diag\left( \mathcal{Q}_{i} \right)\), variation of the internal fields gives

\begin{equation*}
\fitwidth{0.92\linewidth}{$\displaystyle \begin{gathered}D = Q - C_{BB},\\
A = D + C_{BS}C_{SS}^{- 1}C_{SB},\\
X^{NM} = C_{SS}^{- 1} - C_{SS}^{- 1}C_{SB}A^{- 1}C_{BS}C_{SS}^{- 1}.\end{gathered}$}\tag{S37}
\end{equation*}

We minimize over the internal fields when their stiffness at fixed moments is positive. For two small moments of equal magnitude \(m\) at relative angle \(\phi\), the energy per Fe changes by \(am^{2}/2\), where \(a = \left( X_{11}^{NM} + X_{22}^{NM} \right)/2 + X_{12}^{NM}\cos\phi\). We take the highest temperature at which \(a\) changes from negative to positive as the Stoner temperature. Only the occupations change with temperature. We use the spin average of the magnetic LDA+\(U\) Hamiltonian and keep the fitted quadratic field energy fixed.

\par\medskip\noindent\begin{minipage}{\linewidth}
\small \textbf{TABLE S14.} Model linear Stoner temperatures in K, with the reconstructed \(d\) operator calibrated at 100 K (\(12^{3}\) electronic mesh). The large absolute scale is a property of the frozen-band model.\par\smallskip
\centering\setlength{\tabcolsep}{5pt}\renewcommand{\arraystretch}{1.12}
\fitwidth{\linewidth}{\begin{tabular}{@{}lccc@{}}\toprule
\(\phi\) & \textbf{Neutral} & \textbf{0.05 hole/Fe} & \textbf{0.10 hole/Fe} \\
\midrule
0\(^{\circ}\) & $16649$ & $16774$ & $16896$ \\
90\(^{\circ}\) & $16647$ & $16771$ & $16891$ \\
180\(^{\circ}\) & $16644$ & $16767$ & $16886$ \\
\bottomrule\end{tabular}}
\end{minipage}\par\medskip

With the metal-controlled assignment the neutral FM and AFM estimates are 16684 and 16644 K. The angular difference depends on the assignment but is small relative to the local moment-formation scale for both choices. In the low-temperature finite-moment calculation, the relaxed neutral moments at 100 and 4.2 K agree to better than the quoted precision. Neither the weak dependence on angle nor the high linear temperature determines the energy of arbitrary spin spirals.

To evaluate the mixed derivative of \(F(x,\phi)\) let \(V = \partial H/\partial x\) and \(W = \partial H/\partial\phi\). At fixed \(\mu\) the corresponding changes in the electron number per unit \(x\) and \(\phi\) are \(N_{V} = (\partial N/\partial x)_{\mu}\) and \(N_{W} = (\partial N/\partial\phi)_{\mu}\). At fixed \(N\) the electronic response contributes \(- \Pi\lbrack V,W\rbrack + N_{V}N_{W}/(\partial N/\partial\mu)\). We also include the explicit second derivatives of the Hamiltonian and the quadratic field energy. Here we prescribe the field directions. In Eq.~(S28) we prescribe the directions of the moments.

At the minimum with respect to \(x\), \(F_{x} = 0\) and \(F_{xx} > 0\). Allowing \(x\) to adjust gives \(F_{\phi\phi}^{rel} = F_{\phi\phi} - F_{\phi x}^{2}/F_{xx}\). At \(90^{\circ}\) in neutral FeO the stiffness falls from 14.745 to 13.719 meV/Fe/rad\(^{2}\). We checked these derivatives by finite differences in angle and amplitude at \(90^{\circ}\) and 0.10 hole per Fe, using angular steps of 0.002 and 0.004 rad.

\section*{S12. EXCHANGE AT FIXED FIELD AMPLITUDE}

With \(\sigma = + 1\) for spin up and \(- 1\) for spin down, the local magnetic vertices are multiplied by \(x\) in the AFM-II Hamiltonian \(H^{\sigma} = H_{0} - \sigma xB\). We recalculate the band occupations and spin density at each \(x\) and filling. In the orbital decomposition each local vertex is partitioned as \(\{ P^{\alpha},xB_{i}\}/2\); both orders of the mixed orbital pairs are included. The neutral gap in the table refers to the separation of the twelfth and thirteenth bands of the neutral reference, not the gap of the doped metallic state. These are field-rotation derivatives at imposed amplitude, not relaxed moment exchange.

\par\medskip\noindent\begin{minipage}{\linewidth}
\small \textbf{TABLE S15.} Selected local exchange (meV) versus imposed field amplitude at 100 K, \(16^{3}\) electronic mesh. \(M\) is the mean Fe moment, \(n_{h}\) holes/Fe. All orbital pairs, including mixed and \(s\) terms, are retained in the total.\par\smallskip
\centering\setlength{\tabcolsep}{5pt}\renewcommand{\arraystretch}{1.12}
\fitwidth{\linewidth}{\begin{tabular}{@{}lcccccc@{}}\toprule
\(x\) & \(n_{h}\) & \(M\) \textbf{(}\(\mu_{B}\)\textbf{)} & \(J_{1}^{P}\) & \(J_{1}^{AP}\) & \(J_{2}\) & \(J_{2}^{e_{g}e_{g}}\) \\
\midrule
0.20 & $-0.00$ & $1.480$ & $-4.567$ & $11.876$ & $7.367$ & $2.655$ \\
0.20 & $0.10$ & $1.527$ & $-5.157$ & $10.973$ & $7.654$ & $3.430$ \\
0.25 & $-0.00$ & $2.037$ & $-4.265$ & $7.817$ & $2.841$ & $-4.549$ \\
0.25 & $0.10$ & $2.074$ & $-4.651$ & $7.274$ & $3.635$ & $-3.666$ \\
0.30 & $-0.00$ & $2.584$ & $-6.534$ & $2.427$ & $-5.111$ & $-11.841$ \\
0.30 & $0.10$ & $2.593$ & $-6.339$ & $2.309$ & $-4.288$ & $-10.771$ \\
0.35 & $-0.00$ & $2.892$ & $-5.488$ & $-0.353$ & $-10.558$ & $-15.337$ \\
0.35 & $0.10$ & $2.849$ & $-3.375$ & $0.133$ & $-9.146$ & $-13.869$ \\
0.60 & $-0.00$ & $3.375$ & $-0.881$ & $-1.119$ & $-15.546$ & $-16.854$ \\
0.60 & $0.10$ & $3.368$ & $-1.232$ & $-1.147$ & $-5.395$ & $-7.562$ \\
0.80 & $-0.00$ & $3.539$ & $-0.025$ & $-0.585$ & $-13.471$ & $-14.149$ \\
0.80 & $0.10$ & $3.590$ & $-0.814$ & $-3.199$ & $-4.145$ & $-10.850$ \\
1.00 & $-0.00$ & $3.644$ & $0.327$ & $-0.235$ & $-10.851$ & $-11.331$ \\
1.00 & $0.10$ & $3.710$ & $2.685$ & $3.168$ & $-1.255$ & $-10.836$ \\
\bottomrule\end{tabular}}
\end{minipage}\par\medskip

\section*{S13. STATIC CARRIER RESPONSE AT 100 K AND SHARP OCCUPATIONS}

The 100 K inverse response is evaluated on the magnetic mesh by fitting the two rank-one interaction blocks in the 72-operator Fe space at \(\Gamma\). For this interaction we need only the total moment on each Fe atom and the combination of orbital spin densities that couples to its field. The bare response is evaluated by integrating products of Green functions over both complementary halves of the thermal period. Six nodes are used per geometric time panel (54 nodes on each half period). We Fourier transform the mean stiffness of the two circular components to obtain the exchange. The uniform mode is identified by its overlap with the uniform rotation, not by sorting the two eigenvalues at \(\Gamma\). The minimum longitudinal eigenvalue includes the \(\mathbf{q} = 0\) response without fixing the total charge. Positive atomic stiffnesses need not imply positivity in all unprojected orbital directions.

\par\medskip\noindent\begin{minipage}{\linewidth}
\small \textbf{TABLE S16.} Static inverse response at 100 K. \(n_{k}\) and \(n_{q}\) are the linear sizes of the electronic and magnetic meshes. \(J_{2}^{B}\) and \(J_{2}^{M,mod}\) refer to local field rotation and the fitted moment response. \(X_{L}\) is the minimum longitudinal inverse susceptibility. Exchange and angular stiffness in meV, \(X_{L}\) in eV/\(\mu_{B}^{2}\). \(K_{\neq 0}\) is the lowest finite-\(q\) angular eigenvalue; \(K_{r}\) is the relative-sublattice stiffness at \(\Gamma\). \(\delta n\) is the number of electrons added per Fe.\par\smallskip
\centering\setlength{\tabcolsep}{5pt}\renewcommand{\arraystretch}{1.12}
\fitwidth{\linewidth}{\begin{tabular}{@{}lccccccc@{}}\toprule
\(n_{k}\) & \(n_{q}\) & \(\delta n\) & \(J_{2}^{B}\) & \(J_{2}^{M,mod}\) & \(K_{\neq 0}\) & \(K_{r}\) & \(X_{L}\) \\
\midrule
12 & $6$ & $0.000$ & $-10.851$ & $-10.368$ & $6.911$ & $243.562$ & $4.956$ \\
12 & $6$ & $-0.010$ & $-8.947$ & $-7.607$ & $3.755$ & $99.656$ & $1.706$ \\
12 & $6$ & $-0.025$ & $-7.260$ & $-5.709$ & $0.310$ & $80.730$ & $0.758$ \\
12 & $6$ & $-0.050$ & $-4.957$ & $-3.317$ & $-5.471$ & $-5.344$ & $0.356$ \\
12 & $6$ & $-0.100$ & $-1.089$ & $0.452$ & $-96.951$ & $-123.718$ & $0.182$ \\
12 & $6$ & $0.050$ & $-10.163$ & $-9.802$ & $1.271$ & $203.173$ & $-0.275$ \\
16 & $8$ & $0.000$ & $-10.851$ & $-10.368$ & $6.912$ & $243.562$ & $4.956$ \\
16 & $8$ & $-0.010$ & $-8.974$ & $-7.669$ & $3.768$ & $110.792$ & $1.724$ \\
16 & $8$ & $-0.025$ & $-7.153$ & $-5.563$ & $0.015$ & $47.997$ & $0.706$ \\
16 & $8$ & $-0.050$ & $-4.897$ & $-3.226$ & $-9.300$ & $-3.807$ & $0.357$ \\
16 & $8$ & $-0.100$ & $-1.255$ & $0.283$ & $-87.748$ & $-98.257$ & $0.185$ \\
16 & $8$ & $0.050$ & $-10.138$ & $-9.772$ & $-0.643$ & $200.145$ & $-0.297$ \\
24 & $12$ & $-0.025$ & $-7.170$ & $-5.584$ & $0.051$ & $54.720$ & $0.718$ \\
24 & $12$ & $-0.100$ & $-1.237$ & $0.303$ & $-96.154$ & $-99.469$ & $0.183$ \\
24 & $12$ & $-0.030$ & $-6.670$ & $-5.050$ & $-1.101$ & $41.131$ & $0.596$ \\
24 & $12$ & $-0.050$ & $-4.882$ & $-3.213$ & $-8.869$ & $-8.712$ & $0.353$ \\
24 & $12$ & $0.050$ & $-10.153$ & $-9.789$ & $-0.654$ & $200.775$ & $-0.310$ \\
\bottomrule\end{tabular}}
\end{minipage}\par\medskip

The neutral local exchange can also be calculated by integration over positive imaginary time at zero temperature. With sharp occupations, each occupied state at \(\epsilon_{o}\) and empty state at \(\epsilon_{u}\) gives the factor

\begin{equation*}
\fitwidth{0.92\linewidth}{$\displaystyle \int_{0}^{\infty}e^{- \tau\left( \epsilon_{u} - \epsilon_{o} \right)}\, d\tau = \frac{1}{\epsilon_{u} - \epsilon_{o}}.$}\tag{S38}
\end{equation*}

We obtain the local spin-flip response from the product of the two real-space Green functions at \(\tau\) and \(- \tau\). The mesh is shifted and the occupation count chosen so no degenerate level is cut. We use geometric time panels and an upper cutoff of 34 divided by the smallest positive occupied--empty gap on the finite mesh. This gives the interband divided differences for the discrete sharp-occupation problem; the metallic thermodynamic intraband limit requires separate integration. The small residual exchange is not an extrapolation to an infinite mesh.

\par\medskip\noindent\begin{minipage}{\linewidth}
\small \textbf{TABLE S17.} Zero-temperature local exchange (meV) from sharp occupations. \(n_{h}\) is the nominal and \(n_{h}^{act}\) the actual hole count. \(n_{k}\) is the linear electronic mesh size. All meshes are shifted; a star denotes the nonuniform shift \((0.2113,0.367,0.129)\) instead of \((1/2,1/2,1/2)\) in units of mesh spacing.\par\smallskip
\centering\setlength{\tabcolsep}{5pt}\renewcommand{\arraystretch}{1.12}
\fitwidth{\linewidth}{\begin{tabular}{@{}lcccccc@{}}\toprule
\(n_{k}\) & \(n_{h}\) & \(n_{h}^{act}\) & \(J_{1}^{P}\) & \(J_{1}^{AP}\) & \(J_{2}\) & \(J_{2}^{t_{2g}t_{2g}}\) \\
\midrule
24 & $-0.00$ & $-0.000000$ & $0.327$ & $-0.235$ & $-10.851$ & $-0.178$ \\
24 & $0.05$ & $0.049986$ & $2.402$ & $2.577$ & $-4.523$ & $6.704$ \\
24 & $0.10$ & $0.100007$ & $3.480$ & $3.756$ & $0.070$ & $11.466$ \\
32 & $0.05$ & $0.050003$ & $2.543$ & $2.828$ & $-4.377$ & $6.836$ \\
32 & $0.10$ & $0.100006$ & $3.612$ & $3.887$ & $0.233$ & $11.624$ \\
32\(^{*}\) & $0.10$ & $0.100006$ & $3.633$ & $3.861$ & $0.243$ & $11.647$ \\
\bottomrule\end{tabular}}
\end{minipage}\par\medskip

The two differently shifted \(32^{3}\) meshes give nearly equal residual \(J_{2}\) at 0.10 hole/Fe. The small positive residual is much smaller than either orbital contribution. The remaining metallic integration uncertainty precludes assigning a definite sign in the thermodynamic limit.

For nonuniform rotations at \(\mathbf{q}_{*} = (1/2,1/2,0)\), the two Fe transverse fields change sign with the cell phase and the longitudinal field components remain spatially uniform. We use the reconstructed-field model at 100 K with \(\mathbf{k}\) and \(\mathbf{k} + \mathbf{q}_{*}\) spin components in one Hamiltonian. The soft eigenvector of the small-angle frozen-field Hessian gives relative rotation amplitudes approximately \(( - 0.655,0.756)\) at 0.10 hole/Fe. At the AFM optimum of the common field amplitude, two-sided finite-angle differences with steps 0.005--0.020 rad give negative curvature; a fine angular scan gives a minimum near \(3^{\circ}\), with energy gain 0.031 meV/Fe on the \(16^{3}\) mesh. The common amplitude is held fixed in this fine scan (its relaxation enters at fourth order). The two-sublattice canting energy is minimized separately over the common amplitude. Neither result identifies the global ground state, and the thresholds of the fitted inverse response are not thresholds of this different field energy.

\section*{S14. DEPENDENCE OF EXCHANGE ON ELECTRONIC OCCUPATIONS}

The comparison with experiment involves a stoichiometric Hamiltonian and Fe-deficient samples. A missing Fe ion changes both the electronic propagation and the charge distribution. We compare rigid-band doping, a vacancy with extended holes, and a vacancy with localized holes. In contrast to the scalar-hopping changes in Appendix~S17, the vacancy changes electronic propagation through the removal of orbitals. The original exchange splitting is retained and no self-energy is added to LDA+\(U\).

Let \(\delta n = (N - 24)/2\) be the additional electron number per Fe in the two-Fe magnetic cell. At 300 K we determine the chemical potential from the specified electron number, retaining the collinear AFM-II Hamiltonian. The neutral band gap is 1.664 eV, with the band edges at \(- 0.803\) and \(+ 0.861\) eV relative to the neutral chemical potential on the \(12^{3}\) mesh. Exchange is practically independent of the chemical potential inside most of the gap; small changes in chemical potential near a band edge need not correspond to the same electron and hole concentrations. We recalculate the local exchange using the expression in Sec.~S3 with the new occupations, using 64 imaginary-time quadrature points. The low-\(T_{e}\) calculations and zero-temperature integration are described separately in Sec.~S16. In the complete orbital response we refit the two rank-one kernels of Eq.~(S23) at every filling using the new uniform transverse bubble and orbital spin densities. The fit does not give the microscopic filling-dependent DFT+\(U\) kernel.

\par\medskip\noindent\begin{minipage}{\linewidth}
\small \textbf{TABLE S18.} Exchange in meV and minimum nonuniform angular stiffness \(K_{\min}\) in meV per magnetic cell at selected fillings, \(T_{e} = 300\) K. Local calculation: \(12^{3}\) electronic mesh; complete relaxed matrix: \(12^{3}\) electronic and \(6^{3}\) magnetic meshes. The uniform rotation is excluded.\par\smallskip
\centering\setlength{\tabcolsep}{5pt}\renewcommand{\arraystretch}{1.12}
\fitwidth{\linewidth}{\begin{tabular}{@{}lccccccc@{}}\toprule
 & \multicolumn{3}{c}{\textbf{Local RPT}} & \multicolumn{3}{c}{\textbf{Complete matrix, relaxed}} &  \\
\(\delta n\) & \(J_{1}^{P}\) & \(J_{1}^{AP}\) & \(J_{2}\) & \(J_{1}^{P}\) & \(J_{1}^{AP}\) & \(J_{2}\) & \(K_{\min}\) \\
\midrule
\(- 0.15\) & $0.359$ & $0.986$ & \(- 2.562\) & $0.562$ & $1.616$ & \(- 1.246\) & \(- 30.08\) \\
\(- 0.10\) & $0.814$ & $1.177$ & \(- 4.525\) & $1.076$ & $1.854$ & \(- 3.151\) & \(- 16.22\) \\
\(- 0.05\) & $0.912$ & $0.935$ & \(- 7.149\) & $1.253$ & $1.665$ & \(- 5.857\) & \(- 5.14\) \\
\(- 0.025\) & $0.751$ & $0.538$ & \(- 8.804\) & $1.135$ & $1.279$ & \(- 7.692\) & $0.65$ \\
0 & $0.326$ & \(- 0.235\) & \(- 10.851\) & $0.731$ & $0.431$ & \(- 10.368\) & $6.91$ \\
\(+ 0.05\) & $0.928$ & $0.516$ & \(- 10.247\) & $1.282$ & $1.086$ & \(- 9.869\) & $0.42$ \\
\(+ 0.10\) & $1.587$ & $1.432$ & \(- 9.607\) & $1.868$ & $1.884$ & \(- 9.290\) & \(- 9.31\) \\
\bottomrule\end{tabular}}
\end{minipage}\par\medskip

The dominant AFM exchange decreases much more rapidly with hole doping than with electron doping. The local calculation at \(\delta n = - 0.13\) gives \(J_{2} = - 3.28\) meV on the \(16^{3}\) mesh, whereas 0.10 added electron per Fe leaves \(J_{2}\) near \(- 9.6\) meV. The relaxed complete matrix gives \(J_{2} = - 3.15\) meV at \(\delta n = - 0.10\), but has a negative transverse eigenvalue (Table~S18). At this filling the agreement in \(J_{2}\) concerns an unstable AFM-II reference. Both electron and hole doping can destabilize the frustrated reference even though their effects on \(J_{2}\) differ.

The orbital decomposition identifies the source of the filling dependence of \(J_{2}\). On the \(16^{3}\) mesh the \(e_{g}\)--\(e_{g}\) contribution to \(J_{2}\) changes from \(- 11.331\) to \(- 10.388\) meV between zero doping and 0.13 hole per Fe. The \(t_{2g}\)--\(t_{2g}\) contribution changes from \(- 0.178\) to \(+ 7.003\) meV. The reduction of \(\left| J_{2} \right|\) comes mainly from cancellation between the ferromagnetic \(t_{2g}\) and AFM \(e_{g}\) terms. The Fe spin moment increases from 3.642 to \(3.729\,\mu_{B}\) as minority-spin states are depleted. The magnetic fields remain fixed. The orbital contributions are defined by the vertices in Sec.~S3, not by individual hopping paths.

\subsection*{A. Comparison with the compositions used in neutron scattering}

For Fe\(_{1 - x}\)O with oxygen formally O\(^{2 -}\), the mean Fe valence is \(2/(1 - x)\). Relative to divalent Fe the formal oxidation corresponds to \(n_{h} = 2x/(1 - x)\) holes per remaining Fe. Kugel et al. {[}5{]} measured the excitations of crystals with \(x = 0.056\), 0.070 and 0.072. The corresponding formal counts are 0.119, 0.151 and 0.155. Table~S19 gives local exchange at those fillings without changing the bands. The calculated magnitudes are comparable to the neutron-derived exchange. The formal oxidation does not determine the density of mobile holes in the valence band. Real wüstite contains octahedral vacancies, tetrahedral Fe interstitials and mixed valence; the defect arrangement is not determined by \(x\) alone {[}1{]}.

\par\medskip\noindent\begin{minipage}{\linewidth}
\small \textbf{TABLE S19.} Rigid-band calculations at \(T_{e} = 300\) K at formal hole counts corresponding to the three compositions studied in Ref.~{[}5{]}. These are calculated local exchange parameters on the \(16^{3}\) mesh, not composition-resolved experimental exchange constants. The common experimental exchange fits give \(J_{2} = - 3.24\) meV (1978, as tabulated in Ref.~{[}7{]}) and \(- 3.639\) meV (1985, Ref.~{[}5{]}); the latter fit uses the approximately composition-independent excitation energies.\par\smallskip
\centering\setlength{\tabcolsep}{5pt}\renewcommand{\arraystretch}{1.12}
\fitwidth{\linewidth}{\begin{tabular}{@{}lcccc@{}}\toprule
\(x\) & \(n_{h}\) & \(J_{2}^{e_{g}e_{g}}\) \textbf{(meV)} & \(J_{2}^{t_{2g}t_{2g}}\) \textbf{(meV)} & \(J_{2}\) \textbf{(meV)} \\
\midrule
0.056 & $0.11864$ & \(- 10.481\) & $6.618$ & \(- 3.725\) \\
0.070 & $0.15054$ & \(- 10.216\) & $7.614$ & \(- 2.544\) \\
0.072 & $0.15517$ & \(- 10.176\) & $7.738$ & \(- 2.391\) \\
\bottomrule\end{tabular}}
\end{minipage}\par\medskip

Fischer et al. {[}7{]} already cautioned that agreement with the experimental exchange in FeO may be accidental when the calculation is stoichiometric. The 1985 neutron results {[}5{]} place a more restrictive constraint on the filling dependence. The authors find nearly unchanged main-branch peak positions below 3 THz (12.4 meV) in their three samples (Figs.~2 and 3), including the zone-center gap. Their common fit in Fig.~4 uses composition-insensitive peak positions; it does not assign a separate \(J_{2}\) to each composition. The rigid-band calculation instead reduces \(\left| J_{2} \right|\) by 36\% between the formal hole counts for \(x = 0.056\) and 0.072. Although the first row of Table~S19 is close to the 1985 value of \(- 3.639\) meV, the calculated filling dependence is much stronger than the measured dispersion changes. In addition, the itinerant-hole models have an unstable AFM-II reference. The neutron measurements do not determine an itinerant carrier density or composition-resolved exchange constants.

The neutron groups broaden at large wavevector. Kugel et al. consider both a distribution of local magnetic parameters and scattering of magnons by magnetic inhomogeneities, favoring the latter because of the stronger broadening at large \(q\) (Sec.~6 of Ref.~{[}5{]}). The earlier \(x = 0.070\) crystal also had poorer quality and compositional homogeneity than the two newer specimens. Comparison of linewidths requires instrumental resolution, crystal quality and magnetic domains. The periodic frozen vacancy calculation gives the variation of exchange among bonds but not the disorder-averaged susceptibility.

\section*{S15. Fe VACANCIES AND LOCALIZATION OF THE COMPENSATING HOLES}

\subsection*{A. Frozen vacancy Hamiltonian}

We distinguish the change in electronic propagation caused by a vacancy from the change in filling. A \(2 \times 2 \times 2\) magnetic supercell contains 16 Fe and 16 O sites. Deleting the six Wannier orbitals centered on one Fe from both spin Hamiltonians leaves 15 Fe and 16 O and 138 orbitals per spin. All surviving matrix elements are retained, including any projected contribution of the removed Fe field on other orbitals. The compensated control has 186 electrons; the formal neutral vacancy cell has 184. The concentration \(x = 1/16\) is between those of the neutron samples. This model includes scattering from the removed orbitals but omits the self-consistent electrostatic potential, structural relaxation, interstitials and changes in the Hubbard potential. We calculate the local field-rotation exchange; the vacancy Hessian is that of the associated spin model, not the full-matrix interacting response.

On the \(3^{3}\) supercell electronic mesh, introducing zero, one and two holes per vacancy gives mean \(J_{2} = - 11.060\), \(- 6.370\) and \(- 3.246\) meV, respectively. Removing the Fe site without the holes does not reduce the mean interaction. At the same carrier density, \(2/15\) holes per Fe, the vacancy and the perfect-cell calculations give nearly identical mean \(J_{2}\) on the \(4^{3}\) supercell mesh (Table~S20). However, the vacancy gives a wide distribution of individual bonds. The calculated second-neighbor interactions range from \(- 5.46\) to \(- 1.76\) meV. This variation in the local exchange can scatter magnons; the linewidth is not calculated.

The minimum stiffness remains negative for both the vacancy and the uniformly doped reference when all Fourier coefficients on the discrete mesh are included.

\par\medskip\noindent\begin{minipage}{\linewidth}
\small \textbf{TABLE S20.} Local exchange in two \(2 \times 2 \times 2\) supercells at \(2/15\) hole per remaining Fe, \(4^{3}\) electronic mesh. The perfect cell contains 16 Fe with fractional removal of \(32/15\) electrons. \(\sigma\left( J_{2} \right)\) is the standard deviation over surviving bonds, not the uncertainty of the mean. Exchange and spin-model Hessian eigenvalues in meV.\par\smallskip
\centering\setlength{\tabcolsep}{5pt}\renewcommand{\arraystretch}{1.12}
\fitwidth{\linewidth}{\begin{tabular}{@{}lcccccc@{}}\toprule
 & \(J_{1}^{P}\) & \(J_{1}^{AP}\) & \(J_{2}\) & \(\sigma\left( J_{2} \right)\) & \(K_{\min}^{2\, shells}\) & \(K_{\min}^{all}\) \\
\midrule
Perfect, doped & $0.507$ & $1.095$ & \(- 3.189\) & $0.011$ & \(- 9.43\) & \(- 16.92\) \\
Fe vacancy & $0.159$ & $0.534$ & \(- 3.194\) & $1.098$ & \(- 10.67\) & \(- 17.59\) \\
\bottomrule\end{tabular}}
\end{minipage}\par\medskip

The \(e_{g}\) and \(t_{2g}\) contributions to \(J_{2}\) at \(2/15\) holes per Fe are \(( - 10.386,7.094)\) meV without the vacancy and \(( - 10.362,7.001)\) meV with the vacancy. Thus the same cancellation accounts for the small mean AFM exchange in both models. The average Fe moment is about \(3.74\,\mu_{B}\) in either case. At fixed filling the vacancy changes the distribution of bonds much more than their mean. The full-range spin Hessian on the discrete mesh contains periodic aliases, and the metallic response is not yet mesh converged.

\subsection*{B. Localizing the vacancy holes}

The uniform metallic state obtained with extended holes does not include the charge localization associated with Fe vacancies. In a DFT+\(U\) study of vacancies, Wdowik et al. {[}2{]} found that unoccupied Fe\(^{3 +}\) states reduce the gap and that structural relaxation alters force constants beyond the immediate neighbors of the defect. Their comparison with inelastic neutron and nuclear resonant x-ray data concerns the lattice dynamics, not an independent measurement of \(J_{2}\). To test the role of localized holes in the present magnetic model, we introduce a positive spin-independent shift \(v\left( P_{a}^{t_{2g}} + P_{b}^{t_{2g}} \right)\) on the three \(t_{2g}\) orbitals at each of two Fe neighbors of the vacancy, leaving the magnetic splitting unchanged. Both antiparallel (AP) and parallel (P) Fe pairs are examined. The two holes and the vacancy concentration are fixed.

To count the removed electrons on the selected sites, we use

\begin{equation*}
\fitwidth{0.92\linewidth}{$\displaystyle h_{ab}(v) = Tr\{\left( P_{a} + P_{b} \right)\left\lbrack \rho_{186}(v) - \rho_{184}(v) \right\rbrack\},$}\tag{S39}
\end{equation*}

where \(P_{a},P_{b}\) project on all six Fe-centered orbitals and \(\rho_{N}(v)\) is the spin-summed one-particle density matrix at the indicated electron number. Both density matrices are evaluated with the same shifted Hamiltonian. Subtraction of the unshifted compensated density would also count the redistribution of the remaining electrons caused by \(v\). Neither projected count measures the ionic oxidation state.

As the holes accumulate on the selected sites, their Fe moments increase and a gap opens. At \(v = 1.5\) eV the AP pair contains approximately 1.71 of the two holes, has a mean spin moment of \(4.545\,\mu_{B}\) and a sampled indirect gap of 0.898 eV on the \(3^{3}\) mesh. Further increasing \(v\) does not monotonically increase this projected hole count; at sufficiently large shift other bands determine the highest occupied states.

\par\medskip\noindent\begin{minipage}{\linewidth}
\small \textbf{TABLE S21.} Local exchange (meV) and stability at selected localizing shifts for the AP pair. \(K_{\min}\) excludes the uniform mode and includes all Fourier coefficients on the discrete mesh. The last two rows check the \(4^{3}\) electronic mesh; the P pair at \(v = 1.5\) eV on the \(3^{3}\) mesh gives \(J_{2} = - 10.895\) meV and \(K_{\min} = 5.769\) meV.\par\smallskip
\centering\setlength{\tabcolsep}{5pt}\renewcommand{\arraystretch}{1.12}
\fitwidth{\linewidth}{\begin{tabular}{@{}lcccccc@{}}\toprule
\textbf{Mesh} & \(v\) \textbf{(eV)} & \textbf{Gap (eV)} & \(J_{2}^{e_{g}e_{g}}\) & \(J_{2}^{t_{2g}t_{2g}}\) & \(J_{2}\) & \(K_{\min}\) \\
\midrule
\(3^{3}\) & $0$ & \(- 0.030\) & \(- 10.437\) & $6.991$ & \(- 3.246\) & \(- 20.85\) \\
\(3^{3}\) & $0.25$ & $0.018$ & \(- 10.901\) & $3.160$ & \(- 7.254\) & \(- 18.26\) \\
\(3^{3}\) & $0.50$ & $0.182$ & \(- 11.182\) & $1.001$ & \(- 9.562\) & \(- 7.79\) \\
\(3^{3}\) & $1.00$ & $0.541$ & \(- 11.375\) & $0.127$ & \(- 10.596\) & \(- 2.00\) \\
\(3^{3}\) & $1.50$ & $0.898$ & \(- 11.437\) & \(- 0.088\) & \(- 10.873\) & $0.38$ \\
\(3^{3}\) & $2.00$ & $1.216$ & \(- 11.462\) & \(- 0.177\) & \(- 10.990\) & $1.48$ \\
\(4^{3}\) & $0.50$ & $0.175$ & \(- 11.161\) & $0.990$ & \(- 9.553\) & \(- 6.76\) \\
\(4^{3}\) & $1.50$ & $0.898$ & \(- 11.419\) & \(- 0.088\) & \(- 10.854\) & $0.99$ \\
\bottomrule\end{tabular}}
\end{minipage}\par\medskip

Localization suppresses the ferromagnetic \(t_{2g}\) contribution, while the \(e_{g}\) contribution remains strongly AFM (Table~S21). The magnitude of \(J_{2}\) therefore increases toward that of stoichiometric FeO. For the AP pair at \(v = 1.5\) eV, the mean \(J_{2}\) returns to \(- 10.85\) meV on the \(4^{3}\) mesh and the minimum nonuniform stiffness becomes positive. The P pair gives the same mean exchange within 0.05 meV on the \(3^{3}\) mesh. The positive eigenvalues establish local stability only on the sampled meshes; the two-shell truncation alone is insufficient near the stability boundary. The defect model has no charge, orbital or magnetic self-consistency.

\subsection*{C. Experimental constraints on the defect model}

Elastic neutron scattering in the same study shows nuclear satellite peaks near the (200) reflection and magnetic satellites near \((3/2,1/2,1/2)\) (Figs.~14 and 15). The nuclear satellite displacement along {[}100{]} changes from 0.364 to 0.38 in units \(2\pi/a\) between the \(x = 0.056\) and 0.072 crystals, and the reported satellite-to-Bragg intensity ratios are about 0.1\% and 2.8\%. The elastic-scattering conditions do not allow a detailed structural refinement. The main magnetic satellite displacement is approximately half the nuclear displacement, suggestive of correlated magnetic and structural modulations; the authors regard this assignment as provisional. The ordering and possible interactions among vacancy--interstitial clusters are absent from the single periodic vacancy model. The observed satellites cannot be assigned to the unstable mode of homogeneous doped AFM-II using this model.

Polarized neutron diffraction and Mössbauer measurements reveal local variations in magnetic order and charge state near Fe vacancies. Wilkinson et al. {[}13{]} studied Fe\(_{0.926}\)O and Fe\(_{0.943}\)O by diffraction at 45 K, and Fe\(_{0.918}\)O by Mössbauer spectroscopy at 4.2 and 78 K. Antiferromagnetic correlations persist near the defects, but the spin orientation changes between the cluster and intercluster regions. The hyperfine spectra require inequivalent divalent and trivalent Fe environments in their model.

Reverse Monte Carlo refinement of neutron total scattering by Saines et al. {[}14{]} indicates that vacancies aggregate near tetrahedral-interstitial clusters and that the spin structure contains a noncollinear component in addition to AFM-II. The noncollinear component motivates a calculation for realistic defect clusters, but cannot be identified with the unstable mode of the homogeneous hole model. For nearly stoichiometric FeO, the 12 K diffraction results of Fjellvåg et al. {[}15{]} give a main moment component of \(3.8(4)\,\mu_{B}\) along {[}111{]} and a smaller perpendicular component of \(1.3(3)\,\mu_{B}\) in a multiphase sample. The moment benchmark of \(3.32\,\mu_{B}\) is therefore not a unique value for all compositions and defect arrangements.

Transport and optical measurements on Fe\(_{0.93}\)O by Schrettle et al. {[}11{]} show an optical gap near 1 eV at room temperature and thermally activated or hopping conduction at low temperature, with an electronic excitation transferring optical weight to low frequencies on heating. Their magnetic susceptibility and heat capacity give \(T_{N} = 195(2)\) K, consistent with the experimental scale in Table~S33.

The reported Curie--Weiss temperature is \(- 245\) K and the effective paramagnetic moment is \(6.26\,\mu_{B}\) per Fe. Neither can be compared directly with the ordered spin moment or the zero-temperature ordered-state longitudinal response; the paramagnetic susceptibility has not been calculated here.

The transport results do not support a homogeneous metallic state with all the formal vacancy holes itinerant at low temperature. The gap of 0.90 eV in the localized-hole example is close to the optical scale, but a sampled one-electron indirect gap and an optical absorption edge are different observables. Within the vacancy model, the reduction of \(\left| J_{2} \right|\) requires extended holes; localizing the holes restores insulating behavior and sampled magnetic stability but increases \(\left| J_{2} \right|\). The charge redistribution and magnetic structure of vacancy--interstitial clusters remain to be calculated.

\section*{S16. LOW ELECTRONIC TEMPERATURES AND ZERO-TEMPERATURE STATIC RESPONSE}

The occupation-dependent calculations in Sec.~S14 use \(T_{e} = 300\) K, whereas the neutron dispersion was measured at 4.2 K {[}5{]}. We vary \(T_{e}\) at fixed filling and fixed \(H^{\uparrow},H^{\downarrow}\) to isolate the occupation dependence from thermal spin disorder and changes in the self-consistent potential. For the static response, independent integration of the Green functions in complex energy tests the accuracy of the spectral calculation.

\subsection*{A. Electronic-temperature dependence of exchange}

The imaginary-time integral for local \(J_{ij}\) is evaluated with Gauss--Legendre quadrature on panels whose widths increase geometrically from each endpoint of \(\lbrack 0,\beta\rbrack\), where \(\beta = \left( k_{B}T_{e} \right)^{- 1}\). The shortest panel is \(0.25\,{eV}^{- 1}\); six nodes per panel are used in the calculations. The short panels resolve the electronic time scale as \(\beta\) grows on cooling.

At neutral filling the chemical potential is placed at midgap when the electron number no longer determines it numerically. The neutral local \(J_{2} = - 10.8513\) meV is unchanged, to the quoted precision, between 300 and 4.2 K. This insensitivity is expected for a 1.664 eV insulator at these temperatures.

\par\medskip\noindent\begin{minipage}{\linewidth}
\small \textbf{TABLE S22.} Local \(J_{2}\) in meV on the \(12^{3}\) electronic mesh. \(n_{h} = - \delta n\) is the number of holes per Fe. The metallic results near zero exchange are not converged at low \(T_{e}\).\par\smallskip
\centering\setlength{\tabcolsep}{5pt}\renewcommand{\arraystretch}{1.12}
\fitwidth{\linewidth}{\begin{tabular}{@{}lccccc@{}}\toprule
\(n_{h}\) & \textbf{300 K} & \textbf{100 K} & \textbf{50 K} & \textbf{10 K} & \textbf{4.2 K} \\
\midrule
0 & \(- 10.851\) & \(- 10.851\) & \(- 10.851\) & \(- 10.851\) & \(- 10.851\) \\
0.010 & \(- 9.967\) & \(- 8.947\) & \(- 8.581\) & \(- 8.387\) & \(- 8.368\) \\
0.025 & \(- 8.804\) & \(- 7.260\) & \(- 7.176\) & \(- 7.286\) & \(- 7.274\) \\
0.050 & \(- 7.149\) & \(- 4.957\) & \(- 4.567\) & \(- 4.523\) & \(- 4.583\) \\
0.100 & \(- 4.525\) & \(- 1.089\) & \(+ 0.191\) & \(+ 1.316\) & \(+ 1.539\) \\
\bottomrule\end{tabular}}
\end{minipage}\par\medskip

Hole doping introduces a strong occupation-dependent exchange (Table~S22). On a \(24^{3}\) electronic mesh, the local \(J_{2}\) at 0.10 hole/Fe changes from \(- 1.237\) meV at 100 K to \(+ 0.242\) meV at 4.2 K. In contrast, the \(e_{g}\)--\(e_{g}\) contribution changes by only 0.26 meV between 300 and 4.2 K, whereas the ferromagnetic \(t_{2g}\)--\(t_{2g}\) contribution increases from 5.909 to 11.640 meV (Table~S23). Lowering \(T_{e}\) therefore strengthens the cancellation of the AFM superexchange by the occupation-dependent response of the partially filled \(t_{2g}\) states.

The small residual \(J_{2}\) is sensitive to the sampling of those states: at 4.2 K the two meshes give \(+ 1.539\) and \(+ 0.242\) meV. The mesh dependence prevents a determination of the residual exchange sign in the zero-temperature metallic limit. The electron-doped exchange depends much less on temperature.

\par\medskip\noindent\begin{minipage}{\linewidth}
\small \textbf{TABLE S23.} Orbital contributions to local \(J_{2}\) at 0.10 hole per Fe (meV). The mixed and \(s\) terms are included in the total but not shown separately.\par\smallskip
\centering\setlength{\tabcolsep}{5pt}\renewcommand{\arraystretch}{1.12}
\fitwidth{\linewidth}{\begin{tabular}{@{}lcccc@{}}\toprule
\(T_{e}\) \textbf{(K)} & \textbf{Mesh} & \(e_{g}\)\textbf{--}\(e_{g}\) & \(t_{2g}\)\textbf{--}\(t_{2g}\) & \textbf{Total} \(J_{2}\) \\
\midrule
300 & \(16^{3}\) & \(- 10.631\) & $5.909$ & \(- 4.526\) \\
100 & \(24^{3}\) & \(- 10.836\) & $9.802$ & \(- 1.237\) \\
4.2 & \(24^{3}\) & \(- 10.890\) & $11.640$ & \(+ 0.242\) \\
\bottomrule\end{tabular}}
\end{minipage}\par\medskip

\subsection*{B. Longitudinal and transverse response at low electronic temperature}

We repeat the static spectral calculation with the 72 independent on-site spin-density components and refit the same two rank-one interaction blocks at each filling and \(T_{e}\). As at 300 K, the longitudinal kernel is taken from the transverse model. The static low-temperature checks cover selected wavevectors, not the full magnetic Brillouin zone at each temperature.

At \(\mathbf{q}_{*} = (1/2,1/2,0)\) in magnetic reciprocal coordinates, the neutral eigenvalues of the inverse response are unchanged. For 0.025 hole/Fe the lowest transverse eigenvalue remains small and positive on the \(12^{3}\) mesh, and the longitudinal eigenvalue remains much smaller than in the insulator. For 0.10 hole/Fe, the transverse eigenvalue is negative at all tested temperatures, and its magnitude increases markedly on cooling (Table~S24). The lowest longitudinal eigenvalue at this wavevector remains positive. The Fe moments remain large even when the transverse stiffness becomes negative.

\par\medskip\noindent\begin{minipage}{\linewidth}
\small \textbf{TABLE S24.} Lowest eigenvalues of \(X^{TT}\) and \(X^{LL}\) at \(\mathbf{q}_{*}\), \(12^{3}\) electronic mesh. Transverse and longitudinal units are meV/\(\mu_{B}^{2}\) and eV/\(\mu_{B}^{2}\), respectively.\par\smallskip
\centering\setlength{\tabcolsep}{5pt}\renewcommand{\arraystretch}{1.12}
\fitwidth{\linewidth}{\begin{tabular}{@{}lcccccc@{}}\toprule
 & \multicolumn{2}{c}{\textbf{Neutral}} & \multicolumn{2}{c}{\textbf{0.025 hole/Fe}} & \multicolumn{2}{c}{\textbf{0.10 hole/Fe}} \\
\(T_{e}\) \textbf{(K)} & \(X^{TT}\) & \(X^{LL}\) & \(X^{TT}\) & \(X^{LL}\) & \(X^{TT}\) & \(X^{LL}\) \\
\midrule
300 & $0.523$ & $4.956$ & $0.051$ & $1.801$ & \(- 1.173\) & $0.569$ \\
100 & $0.523$ & $4.956$ & $0.025$ & $1.660$ & \(- 2.979\) & $0.408$ \\
50 & $0.523$ & $4.956$ & $0.071$ & $1.704$ & \(- 6.920\) & $0.352$ \\
10 & $0.523$ & $4.956$ & $0.102$ & $1.697$ & \(- 10.925\) & $0.297$ \\
4.2 & $0.523$ & $4.956$ & $0.091$ & $1.663$ & \(- 10.702\) & $0.286$ \\
\bottomrule\end{tabular}}
\end{minipage}\par\medskip

The fixed-charge response at \(\Gamma\) provides a distinct test of electron doping. At 0.05 added electron/Fe, the lower longitudinal eigenvalue is 0.076 eV/\(\mu_{B}^{2}\) at 300 K on the \(12^{3}\) mesh. On the \(16^{3}\) mesh it is \(- 0.238\) at 100 K and \(- 0.473\) eV/\(\mu_{B}^{2}\) at 4.2 K, while the upper eigenvalue is 4.657 and 4.744 eV/\(\mu_{B}^{2}\), respectively. The negative eigenvalue indicates an amplitude instability in the assumed kernel even with the uniform charge fixed. Its location cannot define a phase boundary because the metallic integration is not converged and the longitudinal kernel is not a DFT+\(U\) derivative.

\subsection*{C. Complex-energy contour integration at zero temperature}

Let \(C\) enclose the occupied energies counterclockwise in the complex \(z\) plane. In the insulating state, static exchange and susceptibility can be evaluated directly at zero electronic temperature. Let \(P_{a}\left( \mathbf{k},\mathbf{k} + \mathbf{q} \right)\) be a vertex for a magnetic-density variable conjugate to the applied field. With \(G\left( \mathbf{k},z \right) = \left\lbrack z - H\left( \mathbf{k} \right) \right\rbrack^{- 1}\), the zero-temperature bare response is

\begin{equation*}
\fitwidth{0.92\linewidth}{$\displaystyle \chi_{ab}^{0}\left( \mathbf{q},0 \right) = - \frac{1}{2\pi iN_{k}}\oint_{C}^{}dz\sum_{\mathbf{k}}^{}{Tr}\left\lbrack P_{a}\left( \mathbf{k},\mathbf{k} + \mathbf{q} \right)G\left( \mathbf{k} + \mathbf{q},z \right) \times P_{b}\left( \mathbf{k} + \mathbf{q},\mathbf{k} \right)G\left( \mathbf{k},z \right) \right\rbrack.$}\tag{S40}
\end{equation*}

The counterclockwise contour encloses the occupied spectrum and excludes the empty spectrum. The trace includes the spin factors appropriate to the chosen variables. The residue of the product of two Green functions gives the static band-summation weight \(\left( f_{n} - f_{m} \right)/\left( \epsilon_{m} - \epsilon_{n} \right)\); the degenerate limit is \(- f'(\epsilon)\). For energy-independent magnetic vertices the lower contour is related to the upper one by Hermitian conjugation in the magnetic-variable indices. If \(\mathcal{A}\left( \mathbf{q} \right)\) is the integral of the trace divided by \(N_{k}\) along the upper path from below the spectrum to the chemical potential, Eq.~(S40) is \(\chi^{0} = \left( \mathcal{A} - \mathcal{A}^{\dagger} \right)/(2\pi i)\). The anti-Hermitian part must be taken after the matrix integration; taking real or imaginary parts of individual elements would in general lose the complex intersublattice response.

The real-space local exchange follows from the same Green-function products with the local \(B_{i}\) vertices and the ordered-pair normalization of Sec.~S3. For nonlocal field rotations one must additionally retain the second-order contact term. Complex-energy Green functions also enter the finite-frequency response in other formulations {[}32{]}; the frequency-dependent calculation is considered separately.

The upper integration path is parameterized by

\begin{equation*}
\fitwidth{0.92\linewidth}{$\displaystyle z(t) = E_{mid} - a\cos t + i\left( b\sin t + \eta t/\pi \right),\quad\quad 0 \leq t \leq \pi,$}\tag{S41}
\end{equation*}

where \(a = \left( \mu - E_{low} \right)/2\), \(E_{mid} = \left( \mu + E_{low} \right)/2\), \(E_{low}\) lies below the entire spectrum by 2 eV, and \(b = 0.65a\). We integrate \(dz/dt\) times the matrix integrand by Gauss--Legendre quadrature, using geometric refinement near \(t = \pi\) for metallic fillings. The parameter \(\eta\) is zero in the insulating benchmark.

The integrated density matrix is obtained from the same contour by replacing the product by a single Green function with the corresponding minus sign in the upper-path absorptive part. With \(P\) the projection onto the two Fe moments, the atomic inverse susceptibility of the adopted interacting model is

\begin{equation*}
\fitwidth{0.92\linewidth}{$\displaystyle X\left( \mathbf{q},0 \right) = \left\{ P\lbrack\left( \chi^{0}\left( \mathbf{q},0 \right) \right)^{- 1} - I\rbrack^{- 1}P^{\dagger} \right\}^{- 1}.$}\tag{S42}
\end{equation*}

Here \(\chi^{0}\) and \(I\) act in the full orbital spin-density space and the projection precedes the final inversion. We retain the fitted interaction \(I\) when changing the integration method.

\par\medskip\noindent\begin{minipage}{\linewidth}
\small \textbf{TABLE S25.} Zero-temperature contour convergence of local exchange in insulating FeO, \(12^{3}\) electronic mesh, \(\eta = 0\). Values in meV are printed to six decimal places for this numerical check.\par\smallskip
\centering\setlength{\tabcolsep}{5pt}\renewcommand{\arraystretch}{1.12}
\fitwidth{\linewidth}{\begin{tabular}{@{}lccc@{}}\toprule
\textbf{Nodes} & \(J_{1}^{P}\) & \(J_{1}^{AP}\) & \(J_{2}\) \\
\midrule
16 & \(0.326506\) & \(- 0.234552\) & \(- 10.851277\) \\
32 & \(0.326496\) & \(- 0.234558\) & \(- 10.851280\) \\
64 & \(0.326496\) & \(- 0.234558\) & \(- 10.851280\) \\
128 & \(0.326496\) & \(- 0.234558\) & \(- 10.851280\) \\
\bottomrule\end{tabular}}
\end{minipage}\par\medskip

Thirty-two quadrature points suffice for the neutral exchange on the \(12^{3}\) electronic mesh (Table~S25). The Fe spin moments from the contour are \(+ 3.64225\) and \(- 3.64506\,\mu_{B}\). At four representative wavevectors the maximum absolute differences between the contour and an independent zero-temperature band summation of the bare 72-component response matrices are below \(2.2 \times 10^{- 13}\) in the adopted susceptibility units.

The full projected inverse response reproduces the neutral soft mode, \(X_{\min}^{TT}\left( \mathbf{q}_{*},0 \right) = 0.523\) meV/\(\mu_{B}^{2}\), and the longitudinal eigenvalue 4.956 eV/\(\mu_{B}^{2}\). Fourier transforming the relaxed atomic Hessian on a \(6^{3}\) magnetic mesh gives \(J_{2} = - 10.368\) meV and minimum nonuniform angular stiffness 6.911 meV/cell. With the same Hamiltonian and kernel, the two integrations agree. Finite electronic temperature accounts for neither the large neutral exchange nor the positive soft-mode stiffness.

\subsection*{D. Metallic endpoint and Fermi-surface convergence}

For a metallic filling the contour ends at \(\mu + i\eta\). When \(\eta > 0\), Eq.~(S41) gives the regulated occupation and its derivative

\begin{equation*}
\fitwidth{0.92\linewidth}{$\displaystyle f_{\eta}(\epsilon) = \frac{1}{2} + \frac{1}{\pi}\arctan\frac{\mu - \epsilon}{\eta},\quad\quad - f_{\eta}'(\epsilon) = \frac{\eta}{\pi\left\lbrack (\epsilon - \mu)^{2} + \eta^{2} \right\rbrack}.$}\tag{S43}
\end{equation*}

The chemical potential is determined by the electron count with \(f_{\eta}\). This is a Lorentzian regulator, not a finite Fermi--Dirac temperature. As \(\eta \rightarrow 0^{+}\), its derivative with respect to the chemical potential tends to the Fermi-surface delta function. The tails of \(f_{\eta}\) transfer weight between otherwise filled and empty states; at a given regulated filling the sharp-step count at the same chemical potential can be different. A finite mesh with a contour ending on the real axis does not, in general, recover the thermodynamic intraband response by itself. The Brillouin-zone integration must be converged at fixed \(\eta\) before taking \(\eta \rightarrow 0^{+}\). A Fermi-surface quadrature, for example an adaptive or tetrahedron integration, is needed to improve the metallic limit.

\par\medskip\noindent\begin{minipage}{\linewidth}
\small \textbf{TABLE S26.} Local exchange at 0.10 regulated hole/Fe. \(n_{h}^{step}\) is the sharp-step hole count at the same chemical potential, not the regulated count used to set \(\mu\). The finite-temperature rows use Fermi--Dirac occupations.\par\smallskip
\centering\setlength{\tabcolsep}{5pt}\renewcommand{\arraystretch}{1.12}
\fitwidth{\linewidth}{\begin{tabular}{@{}lcccc@{}}\toprule
\textbf{Mesh} & \(\eta\) \textbf{(meV) or} \(T_{e}\) & \textbf{Nodes} & \(n_{h}^{step}\) & \(J_{2}\) \textbf{(meV)} \\
\midrule
\(12^{3}\) & $5$ meV & $64$ & $0.07378$ & \(- 2.09898\) \\
\(12^{3}\) & $5$ meV & $128$ & $0.07378$ & \(- 2.09911\) \\
\(24^{3}\) & $5$ meV & $64$ & $0.07143$ & \(- 2.38531\) \\
\(12^{3}\) & $1$ meV & $80$ & $0.09491$ & \(+ 0.62087\) \\
\(24^{3}\) & $1$ meV & $80$ & $0.09559$ & \(- 0.25694\) \\
\(24^{3}\) & $100$ K & -- & -- & \(- 1.23727\) \\
\(24^{3}\) & $4.2$ K & -- & -- & \(+ 0.24158\) \\
\bottomrule\end{tabular}}
\end{minipage}\par\medskip

At 0.10 hole/Fe, doubling the contour node count at fixed mesh and regulator changes \(J_{2}\) by only \(1.3 \times 10^{- 4}\) meV, whereas reducing \(\eta\) or refining the electronic mesh changes it by meV (Table~S26). The sharp-step count also depends appreciably on \(\eta\). At 0.025 regulated hole/Fe it is only 0.01845 on the \(24^{3}\) mesh with \(\eta = 1\) meV, and 0.00427 with \(\eta = 5\) meV. The Lorentzian tails thus change the effective band filling in the dilute limit.

The contour calculation confirms the reduction of \(\left| J_{2} \right|\) by holes. The contour and 4.2 K results did not establish the sign of the residual exchange near 0.10 hole/Fe. The sharp-occupation results below confirm its small magnitude. At 0.13 regulated hole/Fe the \(24^{3}\), 1 meV contour gives \(J_{2} = + 1.467\) meV, also requiring the zero-regulator limit. A positive \(J_{2}\) in these tests does not determine the doped ground state.

\par\medskip\noindent\begin{minipage}{\linewidth}
\small \textbf{TABLE S27.} Local and relaxed full-matrix exchange from contour integration, \(12^{3}\) electronic mesh and \(6^{3}\) magnetic mesh for the inverse response. Exchange in meV; \(K_{\min}\) is the lowest nonuniform atomic angular eigenvalue in meV/cell. The finite-\(\eta\) row is not an unregulated metallic result.\par\smallskip
\centering\setlength{\tabcolsep}{5pt}\renewcommand{\arraystretch}{1.12}
\fitwidth{\linewidth}{\begin{tabular}{@{}lcccccccc@{}}\toprule
 &  & \multicolumn{3}{c}{\textbf{Local}} & \multicolumn{3}{c}{\textbf{Relaxed matrix}} &  \\
\(n_{h}\) & \(\eta\) \textbf{(meV)} & \(J_{1}^{P}\) & \(J_{1}^{AP}\) & \(J_{2}\) & \(J_{1}^{P}\) & \(J_{1}^{AP}\) & \(J_{2}\) & \(K_{\min}\) \\
\midrule
0 & $0$ & $0.326$ & \(- 0.235\) & \(- 10.851\) & $0.731$ & $0.431$ & \(- 10.368\) & $6.911$ \\
0.025 & $1$ & $1.594$ & $1.816$ & \(- 7.669\) & $2.078$ & $2.797$ & \(- 6.258\) & $1.357$ \\
\bottomrule\end{tabular}}
\end{minipage}\par\medskip

For 0.025 regulated hole/Fe the \(12^{3}\) contour calculation gives \(X_{\min}^{TT}\left( \mathbf{q}_{*},0 \right) = 0.107\) meV/\(\mu_{B}^{2}\) and \(X_{\min}^{LL}\left( \mathbf{q}_{*},0 \right) = 1.898\) eV/\(\mu_{B}^{2}\). The contour result confirms the finite-filling longitudinal softening. The relaxed inverse response on the \(6^{3}\) magnetic mesh gives the exchange in Table~S27. For the separable rank-one kernel, a reduced Dyson equation with two atomic moment vertices and two interaction vertices gives the same atomic projection as the full response calculation. Positivity of the resulting atomic angular Hessian on the sampled mesh does not establish positivity of all internal orbital modes. The newer 100 K full-zone calculations below extend this test; the zero-regulator metallic inverse response remains unestablished.

Cooling increases the filling dependence of the rigid-band exchange. The 300 K comparison with formal vacancy hole counts (Sec.~S14) therefore cannot be extrapolated to the 4.2 K neutron data of Ref.~{[}5{]}, whose peak positions below 3 THz change little with composition. Neither the itinerant-hole assumption nor the frozen AFM-II configuration is justified at those formal hole concentrations. In particular, the near-zero residual exchange does not imply a change of sign of the experimental \(J_{2}\). The convergence problems of metallic FeO do not affect the neutral insulating benchmark.

\section*{S17. SENSITIVITY OF FeO EXCHANGE TO THE SCALAR ELECTRONIC HAMILTONIAN}

We vary the original spin-resolved FeO Hamiltonian, \(H^{\sigma} = H_{0} - \sigma B\), keeping 18 orbitals per spin, 24 electrons per AFM cell and an electronic temperature of 300 K. The magnetic exchange convention is \(E = - \sum_{i \neq j}^{}J_{ij}\mathbf{e}_{i} \cdot \mathbf{e}_{j}\). The scalar Fe--O hopping is varied independently of \(B\). Separate calculations lower the on-site O \(p\) energy by \(\delta\) or scale the on-site Fe \(d\) magnetic matrix by \(\eta\). The chemical potential is recalculated at fixed filling. These are changes to a frozen one-electron Hamiltonian, not self-consistent DFT+\(U\) calculations.

We calculate the local exchange from the imaginary-time Green functions and the on-site Fe exchange fields. In the original Hamiltonian the \(12^{3}\) mesh gives \(J_{2} = - 10.8513\) meV, whereas the total-energy calculation of Fischer et al.~{[}7{]} gives \(J_{2} = - 3.50\) meV in the same exchange convention.

\subsection*{A. Orbital dependence of the exchange}

Table~S28 compares changes of the different electronic parameters. Reducing scalar \(e_{g}\)--O hopping to 66\% of its original value decreases \(\left| J_{2} \right|\) by 68\%. The same reduction of the \(t_{2g}\)--O hopping decreases \(\left| J_{2} \right|\) by only 1.3\%. Removing scalar \(e_{g}\)--O hopping altogether leaves only \(- 0.249\) meV of second-neighbor exchange. The sensitivity to \(e_{g}\) hopping is consistent with the 180-degree Fe--O--Fe superexchange path in this Wannier model. This is a hopping modification, not an additive decomposition of exchange into independent orbital contributions.

\par\medskip\noindent\begin{minipage}{\linewidth}
\small \textbf{TABLE S28.} Local RPT exchange (meV), Fe\(_{1}\) moment (\(\mu_{B}\)) and sampled one-electron gap (eV) on the \(12^{3}\) electronic mesh. Each change is applied separately. P and AP denote parallel and antiparallel reference moments.\par\smallskip
\centering\setlength{\tabcolsep}{5pt}\renewcommand{\arraystretch}{1.12}
\fitwidth{\linewidth}{\begin{tabular}{@{}lccccc@{}}\toprule
\textbf{Hamiltonian} & \(J_{1}^{P}\) & \(J_{1}^{AP}\) & \(J_{2}\) & \(m\) & \textbf{gap} \\
\midrule
Original & $0.327$ & $-0.235$ & $-10.851$ & $3.642$ & $1.664$ \\
All \(d\)--\(p\) \(\times 0.675\) & $0.244$ & $1.005$ & $-3.479$ & $3.819$ & $2.023$ \\
\(e_{g}\)--\(p\) \(\times 0.66\) & $0.772$ & $0.087$ & $-3.429$ & $3.792$ & $1.664$ \\
\(e_{g}\)--\(p\) \(\times 0.69\) & $0.744$ & $0.072$ & $-3.911$ & $3.780$ & $1.664$ \\
\(t_{2g}\)--\(p\) \(\times 0.66\) & $0.175$ & $1.076$ & $-10.712$ & $3.677$ & $1.999$ \\
No scalar \(e_{g}\)--\(p\) & $0.564$ & $-0.343$ & $-0.249$ & $3.921$ & $1.664$ \\
\(\delta = 5\) eV & $0.110$ & $0.798$ & $-3.417$ & $3.863$ & $2.042$ \\
\(\eta = 2\) & $0.350$ & $0.375$ & $-3.421$ & $3.851$ & $0.775$ \\
\bottomrule\end{tabular}}
\end{minipage}\par\medskip

The different sensitivities of the gap and exchange follow from the orbital character of the sampled band edges. In the original model the valence-band maximum has 76.7\% \(t_{2g}\) and 23.1\% O \(p\) weight. The conduction-band minimum has 99.5\% Fe \(s\) weight. Neither has appreciable \(e_{g}\) weight. Scaling the \(e_{g}\)--O hybridization by 0.69 changes the gap by less than 0.02 meV on this mesh. These are properties of the retained Wannier Hamiltonian, not an assignment of the experimental gap edges. Agreement of a calculated gap and moment with experiment would not by itself establish the superexchange energy scale.

Removing the off-site scalar Fe \(d\)--Fe \(d\) hopping changes \(J_{2}\) from \(- 10.88\) to \(- 10.25\) meV on the \(6^{3}\) mesh. Removing magnetic Fe \(d,s\)--O hopping changes it to \(- 9.91\) meV. The exchange is much more sensitive to the scalar \(e_{g}\)--O hopping.

\subsection*{B. Nonlocal RPT and AFM stability}

We use the reconstructed atomic \(d\) magnetic operators of Sec.~S6, with the same rotation of the residual magnetic operator. For each Hamiltonian in Table~S29 we include the contact term in the angular Hessian. We minimize over oxygen rotations only when the oxygen block is positive definite. The resulting Fe Hessian is \(K_{FF} - K_{FO}K_{OO}^{- 1}K_{OF}\).

\par\medskip\noindent\begin{minipage}{\linewidth}
\small \textbf{TABLE S29.} Relaxed nonlocal RPT exchange in meV. \(K_{\min}\) is the smallest nonuniform full Hessian eigenvalue in meV/cell; \(K_{\Gamma}^{opt}\) is the relative Fe mode of the reduced Hessian. Magnetic mesh \(6^{3}\). The first and last rows use electronic mesh \(12^{3}\), other rows \(6^{3}\).\par\smallskip
\centering\setlength{\tabcolsep}{5pt}\renewcommand{\arraystretch}{1.12}
\fitwidth{\linewidth}{\begin{tabular}{@{}lccccc@{}}\toprule
\textbf{Hamiltonian} & \(J_{1}^{P}\) & \(J_{1}^{AP}\) & \(J_{2}\) & \(K_{\min}\) & \(K_{\Gamma}^{opt}\) \\
\midrule
Original & $1.237$ & $0.513$ & $-9.639$ & $7.78$ & $233.44$ \\
All \(d\)--\(p\) \(\times 0.675\) & $0.858$ & $1.517$ & $-3.049$ & $-2.39$ & $47.24$ \\
\(\delta = 5\) eV & $0.785$ & $1.246$ & $-3.181$ & $-2.07$ & $52.66$ \\
\(\eta = 2\) & $0.726$ & $0.784$ & $-3.092$ & $4.76$ & $64.27$ \\
\(e_{g}\)--\(p\) \(\times 0.69\) & $1.558$ & $0.624$ & $-3.408$ & $5.10$ & $79.71$ \\
\bottomrule\end{tabular}}
\end{minipage}\par\medskip

Selective reduction of \(e_{g}\) hopping leaves the AFM reference stable on the sampled wavevectors. In contrast, the uniform scalar \(d\)--\(p\) reduction and the O-level shift yield a negative eigenvalue of the full Hessian even though their oxygen-angle blocks are positive. The former instability persists on the \(8^{3}\) mesh. A model fitted to \(J_{2}\) alone can therefore have an unstable AFM reference. The selected stable model still overestimates \(J_{1}^{P}\) relative to the single \(J_{1} = 0.48\) meV reported by Fischer et al. The fitted exchange magnitude cannot be treated as an independent prediction.

At fixed \(e_{g}\) hopping multiplier 0.69 the relaxed \(J_{2}\) is \(- 3.422\), \(- 3.410\), and \(- 3.408\) meV on electronic/magnetic meshes \(6^{3}/6^{3}\), \(8^{3}/8^{3}\), and \(12^{3}/6^{3}\), respectively. The corresponding relative Fe stiffnesses are 79.86, 79.90, and 79.71 meV/cell. The full Hessians have the uniform zero mode and positive remaining sampled eigenvalues. This does not establish stability at every wavevector.

\section*{S18. ELECTRONIC-STRUCTURE CONSTRAINTS ON THE FeO EXCHANGE SCALE}

\subsection*{A. Hopping amplitudes}

We use the same spin-resolved FeO Wannier Hamiltonian, with 24 electrons per AFM-II cell. Only the scalar \(e_{g}\)--O \(p\) block and its Hermitian conjugate are scaled, by a factor \(\lambda\). The magnetic operator is unchanged. For a nearest-neighbor Fe--O bond, we compute the singular values of its scalar \(5 \times 3\) Fe \(d\)--O \(p\) block. These are invariant under rotations within the two orbital spaces; identification with ideal \(pd\sigma\) and \(pd\pi\) amplitudes is approximate. For the octahedral hybridization, the six nearest-neighbor blocks are concatenated and the root-mean-square singular value is taken within each Fe orbital group. All values refer to this Wannier basis.

\par\medskip\noindent\begin{minipage}{\linewidth}
\small \textbf{TABLE S30.} Nearest-bond and octahedral scalar hybridization energies in the two FeO models.\par\smallskip
\centering\setlength{\tabcolsep}{5pt}\renewcommand{\arraystretch}{1.12}
\fitwidth{\linewidth}{\begin{tabular}{@{}lcc@{}}\toprule
\textbf{Quantity (eV)} & \textbf{Original} & \(\lambda = 0.69\) \\
\midrule
Largest bond singular value & $1.286$ & $0.888$ \\
Other bond singular values & 0.702, 0.615 & 0.702, 0.615 \\
Octahedral \(e_{g}\) hybridization & $2.226$ & $1.536$ \\
Octahedral \(t_{2g}\) hybridization & $1.322$ & $1.322$ \\
\bottomrule\end{tabular}}
\end{minipage}\par\medskip

The \(\sigma\)-like to mean \(\pi\)-like bond hopping ratio decreases from 1.95 to 1.35. The reduction of the \(\sigma\)-like hopping relative to the \(\pi\)-like hopping must be checked against electronic structure or spectroscopy using consistent orbital and hybridization definitions.

\subsection*{B. Independent band-structure constraint}

Gillen and Robertson obtained a predominantly \(t_{2g}\) valence-band edge and a parabolic Fe \(4s\) conduction band in their screened-exchange calculation of FeO {[}35{]}. They report a separation of about 1.1 eV between the upper valence band and the lower group of hybridized bands. The fundamental gap is 2.45 eV (2.3 eV at the experimental lattice constant). The present Wannier model has a fundamental gap of 1.664 eV. Selective \(e_{g}\) hopping scaling leaves it almost unchanged.

For the two spin channels, \(E_{12}\) denotes the uppermost occupied band, and \(E_{11}\) the next lower band. We distinguish the separation of maxima from the gap between the band groups:

\begin{equation*}
\fitwidth{0.92\linewidth}{$\displaystyle \Delta_{top} = \max_{\mathbf{k},\sigma}E_{12} - \max_{\mathbf{k},\sigma}E_{11},\quad\quad\Delta_{gap} = \min_{\mathbf{k},\sigma}E_{12} - \max_{\mathbf{k},\sigma}E_{11}.$}\tag{S44}
\end{equation*}

The two definitions differ by the width of the upper valence band. The reported separation is between the detached band and the top of the lower valence-band group. Because the detached band has finite dispersion and the full reference bands are unavailable, we apply both criteria on a \(24^{3}\) mesh. Neither fit uses \(J_{2}\) as a target. We vary the \(e_{g}\) block because of the sensitivity of \(J_{2}\) to this hopping.

\par\medskip\noindent\begin{minipage}{\linewidth}
\small \textbf{TABLE S31.} Calculated valence-band separations and fundamental gap (eV) on a \(24^{3}\) mesh.\par\smallskip
\centering\setlength{\tabcolsep}{5pt}\renewcommand{\arraystretch}{1.12}
\fitwidth{\linewidth}{\begin{tabular}{@{}lcccc@{}}\toprule
\textbf{Model} & \(\lambda\) & \(\Delta_{top}\) & \(\Delta_{gap}\) & \textbf{Fundamental gap} \\
\midrule
Original & $1$ & $0.547$ & $0.107$ & $1.664$ \\
Previous exchange fit & $0.690$ & $1.136$ & $0.736$ & $1.664$ \\
Fit maxima & $0.710$ & $1.100$ & $0.700$ & $1.664$ \\
Fit internal gap & $0.350$ & $1.500$ & $1.100$ & $1.664$ \\
\bottomrule\end{tabular}}
\end{minipage}\par\medskip

\subsection*{C. Exchange after fitting the valence-band separation}

The local exchange is evaluated with the on-site Fe magnetic vertices. The atomic-projector RPT calculation uses the reconstructed \(d\)-orbital magnetic operator and symmetric rotation of the residual operator; the oxygen angles are eliminated by minimization of the rotational energy. The exchange convention is \(E = - \sum_{i \neq j}^{}J_{ij}\mathbf{e}_{i} \cdot \mathbf{e}_{j}\). All RPT results below use a \(12^{3}\) electronic mesh. The nonlocal calculation uses a \(6^{3}\) magnetic mesh. Stability refers only to the sampled wavevectors.

\par\medskip\noindent\begin{minipage}{\linewidth}
\small \textbf{TABLE S32.} Local and reconstructed-projector exchange (meV) for the two spectral fits and the reference Hamiltonians.\par\smallskip
\centering\setlength{\tabcolsep}{5pt}\renewcommand{\arraystretch}{1.12}
\fitwidth{\linewidth}{\begin{tabular}{@{}lcccc@{}}\toprule
\textbf{Model} & \textbf{Local} \(J_{2}\) & \textbf{RPT} \(J_{1}^{P}\) & \textbf{RPT} \(J_{1}^{AP}\) & \textbf{RPT} \(J_{2}\) \\
\midrule
Original & $-10.851$ & $1.237$ & $0.513$ & $-9.639$ \\
Previous exchange fit & $-3.911$ & $1.558$ & $0.624$ & $-3.408$ \\
Fit maxima & $-4.253$ & $1.543$ & $0.625$ & $-3.711$ \\
Fit internal gap & $-0.610$ & $1.669$ & $0.425$ & $-0.539$ \\
\bottomrule\end{tabular}}
\end{minipage}\par\medskip

All exchange values are in meV. For the maxima fit the minimum nonuniform eigenvalue of the relaxed Fe Hessian is 9.671 meV, and the relative sublattice stiffness at \(\Gamma\) is 87.066 meV/cell. For the internal-gap fit these values are 5.675 and 13.767 meV, respectively. The oxygen blocks are positive definite for both fits. The result for the maxima fit is close to the Fischer total-energy estimate of \(J_{2} = - 3.50\) meV {[}7{]}, but the internal-gap fit gives too small an exchange. The nearest-neighbor interactions remain less satisfactorily described. No new finite-angle checks were performed in these calculations.

\subsection*{D. Spectroscopic constraints and limitations}

Rubio-Zuazo \emph{et al.} fitted FeO film core-level spectra using a charge-transfer cluster model with \(U_{dd} = 7.0\) eV, \(\Delta = 6.0\) eV and hybridization parameter \(V = 2.0\) eV {[}36{]}. These parameters are not the one-electron Wannier \(d\)--\(p\) energy separation, DFT+\(U\) parameter, or a single bond hopping. No direct conversion is established here. The cluster results do not uniquely justify reducing the \(e_{g}\) hopping. Inverse photoemission also finds Fe \(d\) weight above the conduction-band edge {[}37{]}; this is compatible with an \(s\)-like minimum and nearby \(d\) bands, rather than a test of their precise energies.

The spectra allow more than one choice of Fe \(e_{g}\)--O hopping. To distinguish these choices one needs orbital-resolved bands and exchange for the same structure, including the overlaps between opposite-spin Wannier functions and the field induced by a change in spin density.

\section*{S19. COMPARISON WITH THE MAGNETIC PROPERTIES OF FeO}

Table~S33 compares the magnetic-force result, two frozen-field models and the full-matrix inverse response for the same unmodified Hamiltonian. Ordering temperatures in the random-phase approximation (RPA) are also given. The neutron-derived \(J_{2}\) of Ref.~{[}4{]}, as tabulated by Fischer et al. {[}7{]}, is \(- 3.24\) meV; the revised multilevel fit {[}5{]} gives \(- 3.639\) meV after conversion. The relaxed full-matrix value is \(- 10.37\) meV. Despite the positive stiffness of the relaxed full-matrix model, \(\left| J_{2} \right|\) exceeds the two neutron fits by factors of 3.2 and 2.85. Calculations using other electronic potentials give exchange values closer to the neutron fits (Table~S2).

The 1985 fit distinguishes P and AP bonds through the trigonal distortion; the 1978 values as tabulated by Fischer are not assigned to the calculated bond classes.

\par\medskip\noindent\begin{minipage}{\linewidth}
\small \textbf{TABLE S33.} Exchange and the two-shell ordering-temperature estimates. Exchange in meV, temperatures in K. The last column multiplies the classical RPA estimate by \((S + 1)/S\) for \(S = 2\), as in Ref.~{[}7{]}. The 1978 experimental exchange and transition temperature are taken from Ref.~{[}7{]}; the 1985 parameters are from Ref.~{[}5{]}. No ordering-temperature estimate is made from the 1985 fit using the spin-only model in this table. The last model uses a fitted hopping scale; all other present models use the original electronic Hamiltonian.\par\smallskip
\centering\setlength{\tabcolsep}{5pt}\renewcommand{\arraystretch}{1.12}
\fitwidth{\linewidth}{\begin{tabular}{@{}lcccccc@{}}\toprule
\textbf{Model} & \(J_{1}^{P}\) & \(J_{1}^{AP}\) & \(J_{2}\) & \textbf{MFA} & \textbf{RPA} & \(1.5\, T_{N}^{RPA}\) \\
\midrule
Fischer, MFT & \(- 0.65\) & \(- 0.65\) & \(- 3.17\) & $147$ & $96$ & $145$ \\
Fischer, energy differences & $0.48$ & $0.48$ & \(- 3.50\) & $162$ & $107$ & $160$ \\
Local RPT & $0.327$ & \(- 0.235\) & \(- 10.851\) & $530$ & $396$ & $594$ \\
Metal-controlled hopping & $0.751$ & $0.779$ & \(- 9.726\) & --- & --- & --- \\
Atomic \(d\) operator & $1.237$ & $0.513$ & \(- 9.639\) & $481$ & $366$ & $549$ \\
Complete matrix, coherent & \(- 0.502\) & \(- 1.008\) & \(- 12.842\) & --- & --- & --- \\
Complete matrix, relaxed & $0.731$ & $0.431$ & \(- 10.368\) & $495$ & $360$ & $541$ \\
Atomic \(d\), scaled \(e_{g}\) hopping & $1.558$ & $0.624$ & \(- 3.408\) & $202$ & $161$ & $242$ \\
Neutron (1978) & \multicolumn{2}{c}{1.04, 1.84} & \(- 3.24\) & \multicolumn{3}{c}{192} \\
Neutron (1985) & $2.812$ & $1.820$ & \(- 3.639\) & \multicolumn{3}{c}{\(\sim 200\) (observed)} \\
\bottomrule\end{tabular}}
\end{minipage}\par\medskip

\subsection*{A. Ordering-temperature scale}

The ordering-temperature estimates in Table~S33 use a separate, fixed-length two-shell Heisenberg model. They are not obtained from a temperature-dependent electronic response. For AFM-II, there are six P and six AP nearest neighbors and six AP second neighbors per Fe. Let \(Q\) denote the AFM-II ordering wave vector and \(\langle\cdots\rangle_{\mathbf{k}}\) a normalized Brillouin-zone average. Write \(J_{Q} = 6\left( J_{1}^{P} - J_{1}^{AP} - J_{2} \right)\) and \(A = J_{Q} - J_{+ +}\left( \mathbf{k} \right)\), \(D = J_{+ -}\left( \mathbf{k} \right)\), with the intra- and intersublattice Fourier sums defined by the two-shell exchange. The classical mean-field and harmonic RPA scales are

\begin{equation*}
\fitwidth{0.92\linewidth}{$\displaystyle k_{B}T_{N}^{MFA} = \frac{2J_{Q}}{3},\quad\quad k_{B}T_{N}^{RPA} = \frac{2}{3}\left\langle \frac{A}{A^{2} - |D|^{2}} \right\rangle_{\mathbf{k}}^{- 1}.$}\tag{S45}
\end{equation*}

The midpoint integral over the fcc primitive reciprocal cell was checked on \(64^{3}\), \(128^{3}\) and \(192^{3}\) grids (the final two differ by less than 0.2 K). The last column includes an approximate quantum rescaling. Fischer et al. report 146 K (RPA) and 162 K (Monte Carlo) for their own exchange set, with the quantum factor included; these are distinct from the present two-shell calculation. The RPA estimate of about 360 K with the relaxed full-matrix exchange already substantially exceeds 192 K before applying the quantum factor. Because the calculated P and AP bonds are derivatives about AFM-II, extending these parameters to the disordered phase is an additional approximation. The ordering temperatures serve as estimates of the exchange energy scale.

\section*{S20. INDEPENDENT ELECTRONIC STRUCTURES AND EXCHANGE}

The OpenMX and VASP calculations use the same cubic AFM-II cell as QE, with two Fe and two O atoms and \(a = 4.334\)~Å. We obtain each insulating reference state independently in collinear LDA+\(U\) without spin--orbit coupling (Table~S34). We keep the ordered-pair convention and fit neither Hamiltonian to the experimental exchange.

\subsection*{A. Electronic structure and orbital projections}

The OpenMX 4.0.1 calculation~{[}27, 28{]} uses the LSDA-CA functional, scalar-relativistic Fe\_CA19S and O\_CA19 pseudopotentials, Fe6.0S-s2p1d1 and O5.0-s2p2d1 numerical atomic orbitals, a 150 Ry real-space integration cutoff, and \(U = 4\) eV in the simplified Hubbard functional with dual occupations. The \(4^{3}\) and \(7^{3}\) self-consistent meshes use a 100 K electronic temperature. The latter restarts from the former. There are 46 spatial orbital functions and 40 valence electrons in the magnetic cell. For the exchange integrals the fixed Hamiltonian is evaluated on denser electronic meshes. The VASP 6.6.1 calculations~{[}29, 30{]} use the LDA-CA PAW datasets, Dudarev \(U_{eff} = 4\) eV, a 408.1708 eV plane-wave cutoff and Gaussian occupation width 0.1360569 eV for the reference density. The insulating state is obtained by releasing an initial orbital seed and converging the ordinary Hamiltonian; the \(12^{3}\) and \(16^{3}\) self-consistent calculations use the unconstrained insulating density. Higher empty bands are obtained by diagonalization at fixed density. These calculations are independent of the 18-orbital QE/Wannier Hamiltonian. The different numbers of retained electrons and the Hubbard projectors must be taken into account in comparisons.

\par\medskip\noindent\begin{minipage}{\linewidth}
\small \textbf{TABLE S34.} Electronic structure of neutral FeO. \(N_{0}\) is the number of electrons per magnetic cell. The VASP moments are integrated inside the PAW spheres in the self-consistent calculation. The response calculation uses six Fe orbitals. The \(16^{3}\) gaps quoted in the main text use the interpolated \(7^{3}\) Hamiltonian for OpenMX and a self-consistent \(16^{3}\) calculation for VASP.\par\smallskip
\centering\setlength{\tabcolsep}{5pt}\renewcommand{\arraystretch}{1.12}
\fitwidth{\linewidth}{\begin{tabular}{@{}lcccc@{}}\toprule
\textbf{Hamiltonian and mesh} & \textbf{gap (eV)} & \(\left| M_{Fe} \right|\) \textbf{(}\(\mu_{B}\)\textbf{)} & \(\left| M_{O} \right|\) \textbf{(}\(\mu_{B}\)\textbf{)} & \(N_{0}\) \\
\midrule
QE/Wannier & $1.6641$ & $3.644$ & \(< 0.003\) & $24$ \\
OpenMX \(4^{3}\) & $1.885$ & $3.804$ (Mulliken) & \(< 10^{- 7}\) & $40$ \\
OpenMX \(7^{3}\) & $1.877$ & $3.802$ (Mulliken) & \(< 10^{- 7}\) & $40$ \\
OpenMX \(12^{3}\), half-shifted & $1.908$ & $3.581$ (Löwdin) & \(< 10^{- 7}\) & $40$ \\
OpenMX \(16^{3}\), half-shifted & $1.890$ & --- & --- & $40$ \\
VASP \(7^{3}\) & $1.6668$ & $3.647$ & \(\simeq 0\) & $28$ \\
VASP \(12^{3}\) & $1.6596$ & $3.647$ & \(\simeq 0\) & $28$ \\
VASP \(16^{3}\) & $1.6573$ & $3.647$ & \(\simeq 0\) & $28$ \\
\bottomrule\end{tabular}}
\end{minipage}\par\medskip

The Löwdin projection of the OpenMX valence edge on the shifted \(12^{3}\) mesh gives 62.1\% Fe \(t_{2g}\), 28.0\% O \(p\), and 7.4\% Fe \(e_{g}\), compared with 77\%, 23\% and negligible \(e_{g}\) in the original Wannier Hamiltonian. The OpenMX conduction edge has 46.0\% Fe \(s\) and only 0.28\% Fe \(t_{2g}\). The sampled VASP conduction edge has 37.85\% Fe \(s\), 25.38\% O \(s\), and 36.41\% outside-sphere remainder, with negligible Fe \(t_{2g}\). In VASP at 0.10 hole/Fe, the removed charge has 79.54\% Fe \(t_{2g}\), 2.06\% Fe \(e_{g}\) and 12.08\% O \(p\) character. At 0.10 added electron/Fe, the added charge has 63.11\% Fe \(t_{2g}\), 5.97\% Fe \(e_{g}\), 6.66\% Fe \(s\), 4.01\% O \(p\), 4.46\% O \(s\) and 15.12\% outside the retained sphere channels, with a small Fe \(p\) contribution. The PAW weights are integrated using the sphere radial metric; they are not Wannier populations. The conduction minimum has little \(t_{2g}\) weight, but higher conduction states contribute to the occupation at finite electron concentration. The minority \(a_{1g}\) occupation of the neutral VASP state is 0.9323, compared with 0.9841 in the QE basis. The basis-dependent singular values of the nearest Fe--O scalar \(d\)--\(p\) hopping block are \((2.312,0.632,0.618)\) eV in OpenMX (including both oxygen radial \(p\) functions), compared with \((1.29,0.70,0.62)\) eV in QE. The largest singular value is sensitive to the retained basis.

\subsection*{B. Field-rotation exchange: local and spatial magnetic operators}

Let \(S\left( \mathbf{k} \right)\) be the overlap matrix in OpenMX. We use the orthogonal Hamiltonian \({\tilde{H}}^{\sigma} = S^{- 1/2}H^{\sigma}S^{- 1/2}\) to construct eigenvalues and Green functions. With the original local vertex \(B_{i} = \left( H_{ii}^{\downarrow} - H_{ii}^{\uparrow} \right)/2\) the Green function entering the exchange is

\begin{equation*}
\fitwidth{0.92\linewidth}{$\displaystyle G^{\sigma}(z) = S^{- 1/2}\left\lbrack z - {\tilde{H}}^{\sigma} \right\rbrack^{- 1}S^{- 1/2}.$}\tag{S46}
\end{equation*}

This is equivalent to \(\left( zS - H^{\sigma} \right)^{- 1}\). Using the local block of \(\left( {\tilde{H}}^{\downarrow} - {\tilde{H}}^{\uparrow} \right)/2\) as the vertex defines a different field rotation because the orthogonalization mixes the basis on neighboring atoms. JAMES reproduces the native JX exchange with the original Green function and vertex; the Löwdin exchange is a separate calculation.

For the VASP spatial field we split the smooth potential into four local regions by the Voronoi partition associated with the two Fe and two O sites, sharing equal-distance grid points among the sites. The local field operator has the form

\begin{equation*}
\fitwidth{0.92\linewidth}{$\displaystyle B_{i} = \Theta_{i}\left( \mathbf{r} \right)\,\frac{V^{\downarrow}\left( \mathbf{r} \right) - V^{\uparrow}\left( \mathbf{r} \right)}{2} + \sum_{ab}^{}\left| p_{ia}\rangle\frac{D_{i,ab}^{\downarrow} - D_{i,ab}^{\uparrow}}{2}\langle p_{ib} \right|,$}\tag{S47}
\end{equation*}

where \(\Theta_{i}\) assigns the smooth potential, \(p_{ia}\) are PAW projectors, and \(D^{\sigma}\) are the actual spin-dependent on-site PAW matrices including the nonspherical Hubbard contribution. All local fields, including oxygen, have separate rotation coordinates. The Fe--Fe field-rotation coefficients are reported without relaxation of oxygen. The augmentation-only calculation omits the first term in Eq.~(S47). It is useful for estimating the effect of the smooth magnetic potential but does not rotate the full spin-dependent Hamiltonian. The Voronoi partition provides one specified local-rotation constraint.

\par\medskip\noindent\begin{minipage}{\linewidth}
\small \textbf{TABLE S35.} Independent neutral field rotations and exchange, in meV. Native JX, JXORIG and the original-basis spectral integral use the local field in the same atomic orbital basis. The other OpenMX local results define the field after Löwdin orthogonalization. Meshes are electronic unless a magnetic mesh is specified. The QE rows give the local Wannier results.\par\smallskip
\centering\setlength{\tabcolsep}{5pt}\renewcommand{\arraystretch}{1.12}
\fitwidth{\linewidth}{\begin{tabular}{@{}lccc@{}}\toprule
\textbf{Method} & \(J_{1}^{P}\) & \(J_{1}^{AP}\) & \(J_{2}\) \\
\midrule
QE local RPT & $0.327$ & $-0.235$ & $-10.851$ \\
QE TB2J & $0.314$ & $-0.229$ & $-10.809$ \\
OpenMX native JX, \(6^{3}\) & $1.929$ & $0.304$ & $-9.402$ \\
OpenMX native JX, \(8^{3}\) & $1.929$ & $0.307$ & $-9.396$ \\
JAMES JXORIG, \(8^{3}\) & $1.929$ & $0.307$ & $-9.396$ \\
OpenMX native orbital integral, \(12^{3}\) & $1.929$ & $0.307$ & $-9.397$ \\
OpenMX Löwdin spectral, \(4^{3}\) & $0.634$ & $0.334$ & $-6.052$ \\
OpenMX Löwdin spectral, \(6^{3}\) & $0.667$ & $0.311$ & $-6.316$ \\
JAMES JX (400 poles), \(8^{3}\), 100 K & $0.672$ & $0.313$ & $-6.313$ \\
JAMES ellipse (112 nodes), \(8^{3}\), \(T_{e} = 0\) & $0.672$ & $0.313$ & $-6.313$ \\
VASP spherical radial field with Hubbard term, \(7^{3}\) & $2.784$ & $2.432$ & $-5.207$ \\
VASP spherical radial field with Hubbard term, \(12^{3}\) & $2.781$ & $2.429$ & $-5.198$ \\
VASP exact augmentation, \(12^{3}\) k / \(6^{3}\) q, 24 bands & $0.907$ & $0.860$ & $-7.215$ \\
VASP full spatial field, \(7^{3}\) k/q, 24 bands & $2.081$ & $1.631$ & $-5.745$ \\
VASP full spatial field, \(12^{3}\) k / \(6^{3}\) q, 24 bands & $2.080$ & $1.628$ & $-5.736$ \\
VASP full spatial field, \(7^{3}\) k/q, 144 bands & $1.859$ & $1.460$ & $-5.510$ \\
\bottomrule\end{tabular}}
\end{minipage}\par\medskip

In Table~S35, the neutral OpenMX \(6^{3}\) native calculation uses the \(4^{3}\) self-consistent state, while the \(8^{3}\) result uses the \(7^{3}\) state. On the same half-shifted \(8^{3}\) response mesh the maximum difference between native JX and JAMES JXORIG over six tested pairs is \(2 \times 10^{- 7}\) meV after converting the signs and normalization into the ordered-pair convention. The 64- and 112-node elliptical contours differ by less than \(3 \times 10^{- 9}\) meV; the neutral 400-pole finite-temperature and 112-node results differ by less than \(2 \times 10^{- 13}\) meV. The difference between the native and Löwdin exchange is not an integration error. A separate JAMES local-field calculation with the Löwdin vertex gives a contact--bubble difference of 56.23 meV for Fe at \(6^{3}\) in the pair-once convention, and the native pair-once local Green-function sum \(J_{0} = 134.315\) meV at \(8^{3}\). The fitted uniform inverse-response kernel discussed below is distinct from this local field.

The VASP direct spectral calculation uses the smooth and PAW matrices of the actual insulating Hamiltonian. For example, reconstructing the smooth vertex from the \(12^{3}\) wave functions agrees with exported matrix elements to \(4.45 \times 10^{- 8}\) eV. Held-out finite-\(q\) matrix elements test the occupied-state weighted spatial compression. With 144 empty-plus-occupied bands at \(7^{3}\), the occupied--empty generalized PAW uniform-rotation matrix-element check has a maximum difference of 0.001095 eV and relative RMS error \(4.07 \times 10^{- 4}\). This single-matrix-element check tests the field reconstruction. The contact--bubble deficit also depends on the retained empty bands; it is not removed by shifting the diagonal response. JAMES transforms the spatial response to real space with the same normalization as the independent discrete transform (maximum discrepancy \(4.8 \times 10^{- 13}\) meV for the 144-band neutral comparison). The exact augmentation-only exchange computed independently and using native JAMES agrees to within \(2.3 \times 10^{- 6}\) meV for the first three shells.

\par\medskip\noindent\begin{minipage}{\linewidth}
\small \textbf{TABLE S36.} Band-cutoff convergence of the neutral VASP full spatial response on a \(7^{3}\) electronic and magnetic mesh. All cutoffs in this table are taken from the same 144-band fixed-density eigensystem. The uniform difference is the absolute contact--bubble difference divided by the contact term. Exchange is in meV.\par\smallskip
\centering\setlength{\tabcolsep}{5pt}\renewcommand{\arraystretch}{1.12}
\fitwidth{\linewidth}{\begin{tabular}{@{}lcccc@{}}\toprule
\textbf{Bands} & \(J_{1}^{P}\) & \(J_{1}^{AP}\) & \(J_{2}\) & \textbf{Uniform difference (\%)} \\
\midrule
24 & $2.0747$ & $1.6243$ & $-5.7374$ & $2.6986$ \\
48 & $1.4955$ & $1.2106$ & $-5.4141$ & $0.9417$ \\
72 & $1.6372$ & $1.3323$ & $-5.4225$ & $0.7886$ \\
96 & $1.8470$ & $1.4417$ & $-5.6920$ & $0.5996$ \\
120 & $1.8902$ & $1.4996$ & $-5.5991$ & $0.4807$ \\
144 & $1.8591$ & $1.4596$ & $-5.5097$ & $0.3994$ \\
\bottomrule\end{tabular}}
\end{minipage}\par\medskip

The 24-band spatial result at \(12^{3}\) k and \(6^{3}\) q agrees closely with the corresponding \(7^{3}\) result, but the band cutoff affects the NN exchange nonmonotonically (Table~S36). The change in \(J_{2}\) from 120 to 144 bands is 0.09 meV. Increasing the cutoff does not remove the difference from the local QE value. On the \(16^{3}\) electronic mesh, the reconstructed smooth vertex agrees with the exported matrix elements to \(4.91 \times 10^{- 8}\) eV. The full projection is incomplete on this mesh, so this check applies only to the vertex.

\par\medskip\noindent\begin{minipage}{\linewidth}
\small \textbf{TABLE S37.} Neutral OpenMX/JAMES exchange for different definitions on a \(6^{3}\) mesh, in meV. These expressions use locally assigned fields or a scalar atomic response; the complete orbital relaxed response is presented separately. The passive-oxygen scalar fit in Table~S37 is unstable at some wavevectors.\par\smallskip
\centering\setlength{\tabcolsep}{5pt}\renewcommand{\arraystretch}{1.12}
\fitwidth{\linewidth}{\begin{tabular}{@{}lccc@{}}\toprule
\textbf{Method} & \(J_{1}^{P}\) & \(J_{1}^{AP}\) & \(J_{2}\) \\
\midrule
Moment/field (magnetic RKKY) & $1.867$ & $1.788$ & $-1.058$ \\
Local field & $0.667$ & $0.311$ & $-6.316$ \\
Linear nonlocal magnetic vertex & $-0.277$ & $0.392$ & $-5.746$ \\
Half-angle nonlocal magnetic vertex & $0.145$ & $0.306$ & $-6.326$ \\
Scalar atomic inverse, fitted scalar kernel & $-1.177$ & $-1.475$ & $-5.890$ \\
Relaxed passive-O scalar response & $4.696$ & $4.499$ & $-2.677$ \\
\bottomrule\end{tabular}}
\end{minipage}\par\medskip

The passive-oxygen scalar fit in Table~S37 is sensitive to the tiny static oxygen moment and does not give a stable reference throughout the Brillouin zone. A scalar Fe inverse response cannot replace the complete orbital response. The linear and half-angle prescriptions assign the nonlocal field differently from the reconstructed QE atomic \(d\) operator.

\subsection*{C. Orbital decomposition and neutral shell averages}

In the native OpenMX orbital integral on the \(8^{3}\) mesh, the neutral \(e_{g}\)--\(e_{g}\) contribution to \(J_{2}\) is \(- 11.168\) meV and the \(t_{2g}\)--\(t_{2g}\) contribution is \(- 0.175\) meV. The respective QE values are \(- 11.33\) and approximately \(- 0.18\) meV. For \(J_{1}^{P}\) the native OpenMX \(t_{2g}\)--\(t_{2g}\) and mixed \(e_{g}\)--\(t_{2g}\) contributions are \(+ 2.042\) and \(- 1.053\) meV, compared with \(+ 1.12\) and \(- 0.84\) meV in QE. For \(J_{1}^{AP}\) the corresponding values are \(+ 1.112\) and \(- 0.983\) meV in OpenMX, and \(+ 0.62\) and \(- 0.68\) meV in QE. Both orbital decompositions indicate dominant AFM \(e_{g}\) superexchange for \(J_{2}\). The individual NN terms depend more strongly on the local orbitals. Table~S38 compares the shell averages. At 0.10 hole/Fe and 100 K the same native OpenMX \(8^{3}\) calculation gives \(- 6.521\) and \(+ 6.135\) meV for the \(e_{g}\) and \(t_{2g}\) channels of \(J_{2}\). In QE we find a nearly unchanged \(e_{g}\) contribution and a growing FM \(t_{2g}\) contribution. The minority-spin holes favor FM exchange in both models, but the \(e_{g}\) contribution changes more in OpenMX. A decomposition of the complete VASP spatial operator into these orbital channels has not been established.

\par\medskip\noindent\begin{minipage}{\linewidth}
\small \textbf{TABLE S38.} Exchange averaged over each shell in neutral FeO (meV). The OpenMX native orbital integral uses a shifted \(12^{3}\) mesh, and JAMES Löwdin uses an \(8^{3}\) mesh. VASP uses the 144-band spatial response on \(7^{3}\) k/q; the farther shells beyond those calculated are left blank. The numbers of bonds are \(n\). These are physical shell averages of the earlier neutral calculations.\par\smallskip
\centering\setlength{\tabcolsep}{5pt}\renewcommand{\arraystretch}{1.12}
\fitwidth{\linewidth}{\begin{tabular}{@{}lcccccc@{}}\toprule
\(r\) \textbf{(Å)} & \(n\) & \textbf{Bond} & \textbf{QE local} & \textbf{OpenMX native} & \textbf{OpenMX Löwdin} & \textbf{VASP spatial} \\
\midrule
3.065 & $6$ & P & $0.3266$ & $1.929$ & $0.6719$ & $1.8591$ \\
3.065 & $6$ & AP & $-0.2346$ & $0.307$ & $0.3129$ & $1.4596$ \\
4.334 & $6$ & AP & $-10.8512$ & $-9.397$ & $-6.3134$ & $-5.5097$ \\
5.308 & $12$ & P & $0.0265$ & $0.019$ & $0.0350$ & $0.0078$ \\
5.308 & $12$ & AP & $-0.0344$ & $-0.010$ & $0.0111$ & $-0.0118$ \\
6.129 & $12$ & P & $-0.1952$ & $-0.176$ & $-0.1319$ & $-0.1116$ \\
6.853 & $12$ & P & $-0.0864$ & $-0.069$ & $-0.0524$ & $-0.0589$ \\
6.853 & $12$ & AP & $-0.0803$ & $-0.069$ & $-0.0546$ & $-0.0514$ \\
7.507 & $8$ & AP & $-0.0033$ & $0.002$ & $-0.0046$ & --- \\
8.108 & $24$ & P & $-0.0047$ & $-0.001$ & $-0.0021$ & --- \\
8.108 & $24$ & AP & $-0.0005$ & $-0.002$ & $-0.0017$ & --- \\
8.668 & $6$ & P & $0.1495$ & $0.095$ & $0.0249$ & --- \\
9.194 & $18$ & P & $-0.0023$ & $-0.001$ & $-0.0020$ & --- \\
9.194 & $18$ & AP & $-0.0058$ & $-0.003$ & $-0.0025$ & --- \\
\bottomrule\end{tabular}}
\end{minipage}\par\medskip

\section*{S21. EXCHANGE AS A FUNCTION OF BAND-EDGE ENERGY AND CARRIER COUNT}

The chemical potential can lie anywhere in the gap at zero temperature. We therefore measure the hole energy from the valence-band maximum \(E_{v}\) and the electron energy from the conduction-band minimum \(E_{c}\). The depths are \(E_{v} - \mu\) and \(\mu - E_{c}\), respectively. We calculate the electron count \(N\) from the band occupations at the same electronic temperature as the exchange. The signed number of holes per Fe is \(h = \left( N_{0} - N \right)/2\), where \(N_{0}\) is the neutral count per two-Fe cell. At the temperatures studied, placing \(\mu\) in the middle of the gap reproduces \(N_{0}\) to numerical accuracy. Placing it at a band edge gives a finite carrier population because of thermal broadening.

For the dense local RPT curves in QE and OpenMX, the real-space matrix spectral densities are accumulated on an energy grid with linear weight assignment. The finite-temperature static Green-function product can be evaluated with an energy convolution (a discrete Hilbert transform), using the divided difference of the occupation factors and its degenerate derivative. We use 2.5 meV energy bins on the \(16^{3}\) QE and shifted \(16^{3}\) OpenMX native meshes. The QE \(24^{3}\) check uses 1.25 meV bins, and the Löwdin OpenMX orbital calculation uses 4 meV bins. VASP directly accumulates the finite-wavevector spin-flip spectral response from the smooth and augmentation matrix elements. There are 18 active occupation bands per spin in this population interval, with all 24 or 144 bands retained in the other Green function. For denominators below 0.5 meV we use the average Fermi derivative. No new self-consistent charged calculation is made at any population. The occupations and the static energy denominator are evaluated at 100 and 300 K. In the local calculations the spin-dependent vertices remain fixed; in the VASP field-rotation calculation the partition and PAW field are also fixed.

\par\medskip\noindent\begin{minipage}{\linewidth}
\small \textbf{TABLE S39.} Carrier density and second-neighbor exchange directly measured from the valence-band maximum at 100 K, using the three primary field-rotation calculations. At large positive depth some populations exceed the \(0.15\) hole/Fe interval used for the main comparison; these rows are frozen-band diagnostics only. \(J_{2}\) in meV.\par\smallskip
\centering\setlength{\tabcolsep}{5pt}\renewcommand{\arraystretch}{1.12}
\fitwidth{\linewidth}{\begin{tabular}{@{}lcccccc@{}}\toprule
 & \multicolumn{2}{c}{\textbf{QE local}} & \multicolumn{2}{c}{\textbf{OpenMX native}} & \multicolumn{2}{c}{\textbf{VASP spatial}} \\
\(E_{v} - \mu\) \textbf{(meV)} & \(h\) & \(J_{2}\) & \(h\) & \(J_{2}\) & \(h\) & \(J_{2}\) \\
\midrule
0 & $0.00061$ & $-10.711$ & $0.02063$ & $-7.038$ & $0.01647$ & $-5.231$ \\
10 & $0.00149$ & $-10.509$ & $0.04293$ & $-4.837$ & $0.03550$ & $-4.476$ \\
20 & $0.00323$ & $-10.140$ & $0.07282$ & $-2.365$ & $0.06589$ & $-2.923$ \\
30 & $0.00625$ & $-9.574$ & $0.10647$ & $-0.193$ & $0.10944$ & $-0.334$ \\
50 & $0.02300$ & $-7.356$ & $0.17692$ & $2.686$ & $0.23697$ & $6.518$ \\
75 & $0.09637$ & $-1.482$ & $0.26782$ & $4.498$ & $0.44638$ & $12.917$ \\
\bottomrule\end{tabular}}
\end{minipage}\par\medskip

The primary comparison uses 69 signed populations between \(- 0.15\) and \(+ 0.15\) per Fe (spacing 0.005 plus extra points at \(\pm 0.001,\allowbreak \pm 0.002,\allowbreak \pm 0.003,\allowbreak \pm 0.0075\)). The band-energy tables use 2.5 meV spacing near both edges, through 0.35 eV depth, and 10 meV farther into the valence and conduction bands (up to 0.75 and 1.65 eV, respectively). The energy scan extends to larger carrier counts at fixed Hamiltonian. Figure~S1 relates the energy depth to the carrier count and the change in \(J_{2}\). Table~S39 gives selected valence-edge values. Figure~S2 shows how the NN and second-neighbor exchange vary as electrons enter the conduction band.

\par\medskip\noindent\begin{minipage}{\linewidth}
\centering\includegraphics[width=0.94\linewidth]{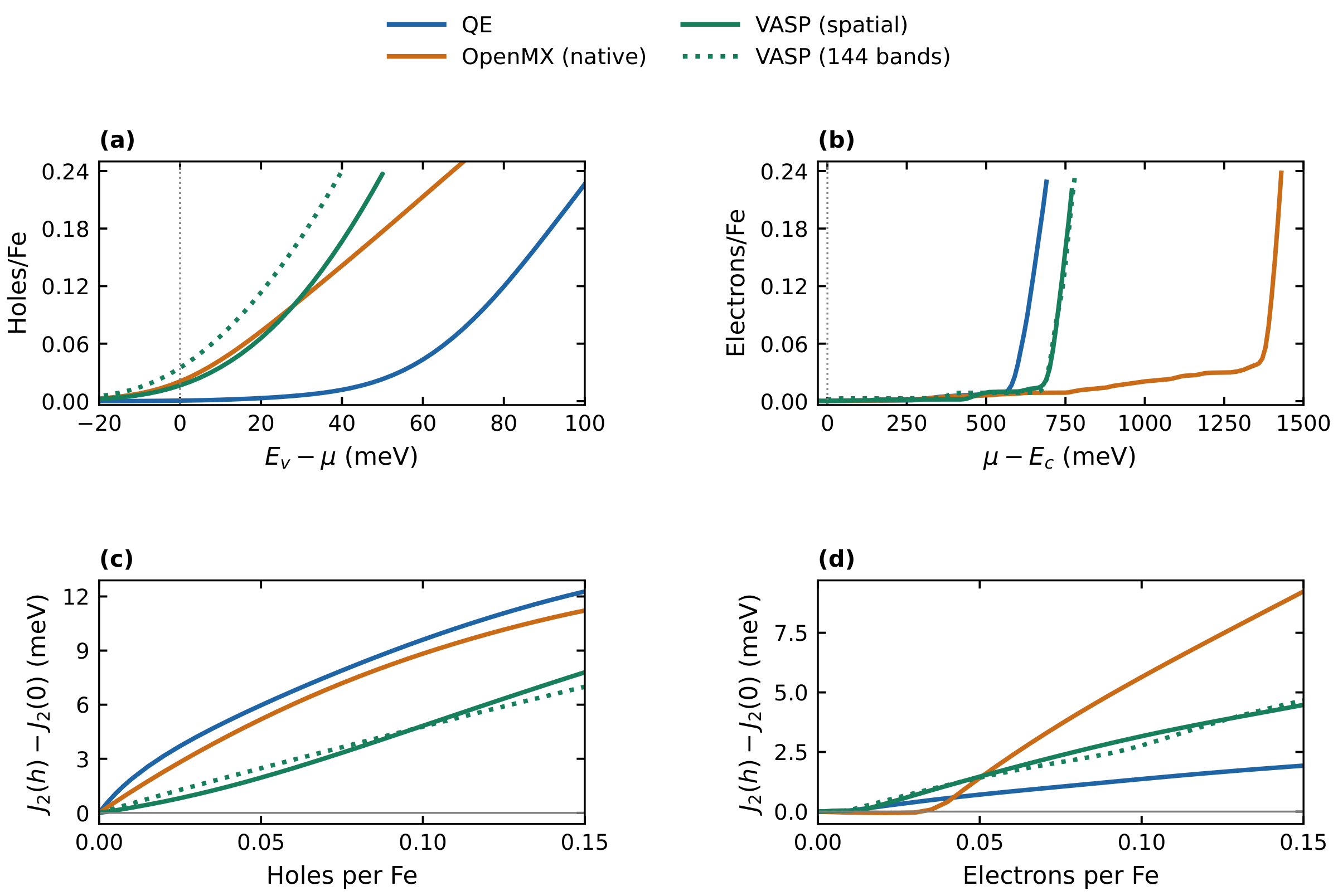}\par
\smallskip\small\raggedright \textbf{FIG. S1.} (a,b) Carrier occupation at the valence and conduction band edges at 100 K; the energy origin is the corresponding onset in each calculation. The curves stop at 0.25 carrier/Fe in (a,b). (c,d) Change in second-neighbor exchange relative to neutral FeO, at matched hole and electron populations. In addition to QE (\(16^{3}\)), OpenMX native (\(16^{3}\)) and VASP spatial (\(12^{3}\) k/q, 24 bands), a \(7^{3}\) k/q, 144-band VASP calculation is shown. The latter changes both mesh and band window.
\end{minipage}\par\medskip

\par\medskip\noindent\begin{minipage}{\linewidth}
\small \textbf{TABLE S40.} Second-neighbor exchange (meV) for the three primary field-rotation calculations at matched signed populations \(h\) (holes per Fe). Positive \(h\) indicates removed electrons; negative \(h\) indicates added electrons. The table lists selected values from the 69-point scan.\par\smallskip
\centering\setlength{\tabcolsep}{5pt}\renewcommand{\arraystretch}{1.12}
\fitwidth{\linewidth}{\begin{tabular}{@{}lcccccc@{}}\toprule
 & \multicolumn{3}{c}{\textbf{100 K}} & \multicolumn{3}{c}{\textbf{300 K}} \\
\(h\) & \textbf{QE} & \textbf{OpenMX} & \textbf{VASP} & \textbf{QE} & \textbf{OpenMX} & \textbf{VASP} \\
\midrule
-0.100 & $-9.485$ & $-3.752$ & $-2.573$ & $-9.564$ & $-4.972$ & $-2.889$ \\
-0.050 & $-10.140$ & $-7.984$ & $-4.267$ & $-10.222$ & $-8.228$ & $-4.447$ \\
-0.025 & $-10.538$ & $-9.446$ & $-5.237$ & $-10.581$ & $-9.446$ & $-5.260$ \\
0 & $-10.853$ & $-9.397$ & $-5.736$ & $-10.853$ & $-9.397$ & $-5.736$ \\
0.010 & $-8.973$ & $-8.208$ & $-5.445$ & $-9.968$ & $-8.612$ & $-5.342$ \\
0.025 & $-7.145$ & $-6.581$ & $-4.916$ & $-8.804$ & $-7.489$ & $-4.749$ \\
0.050 & $-4.882$ & $-4.205$ & $-3.780$ & $-7.148$ & $-5.759$ & $-3.760$ \\
0.075 & $-2.956$ & $-2.206$ & $-2.401$ & $-5.739$ & $-4.200$ & $-2.782$ \\
0.100 & $-1.248$ & $-0.565$ & $-0.906$ & $-4.522$ & $-2.802$ & $-1.825$ \\
0.125 & $0.221$ & $0.766$ & $0.602$ & $-3.467$ & $-1.556$ & $-0.896$ \\
0.150 & $1.426$ & $1.826$ & $2.062$ & $-2.557$ & $-0.450$ & $-0.003$ \\
\bottomrule\end{tabular}}
\end{minipage}\par\medskip

\par\medskip\noindent\begin{minipage}{\linewidth}
\centering\includegraphics[width=0.94\linewidth]{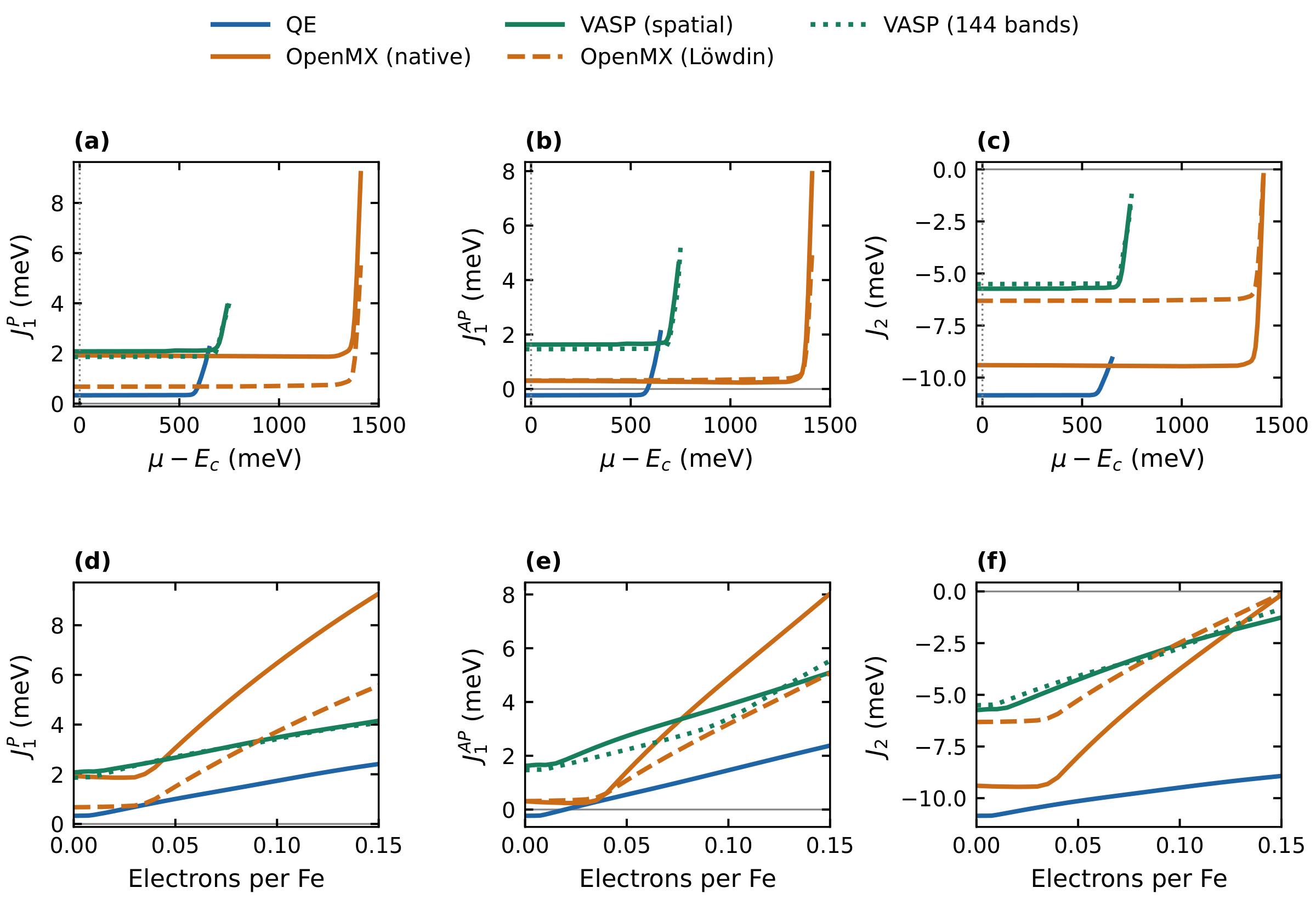}\par
\smallskip\small\raggedright \textbf{FIG. S2.} Exchange at the conduction edge and as a function of added electron population at 100 K. The dotted vertical line is \(E_{c}\); energy curves are limited to 0.15 added electrons/Fe. The full spatial VASP and native OpenMX exchange become much less AFM with finite electron occupation, while the same second-neighbor exchange changes less strongly in QE. The Löwdin and higher-band VASP curves test the local vertex and band-space dependence. The nearly flat region near the band onset is associated with the small occupation of the lowest conduction states.
\end{minipage}\par\medskip

\par\medskip\noindent\begin{minipage}{\linewidth}
\centering\includegraphics[width=0.94\linewidth]{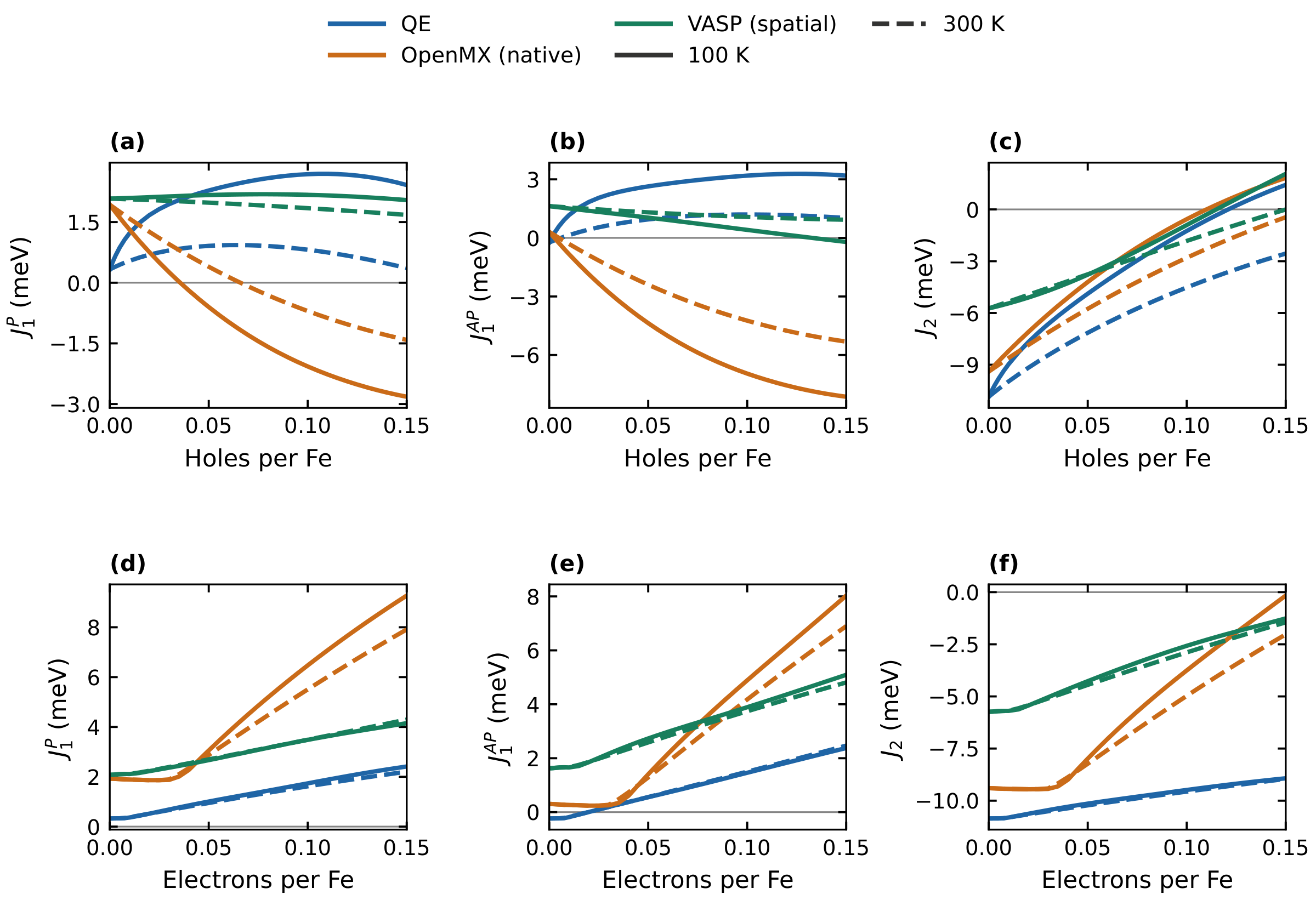}\par
\smallskip\small\raggedright \textbf{FIG. S3.} Comparison of the 100 and 300 K occupation dependence for \(J_{1}^{P}\), \(J_{1}^{AP}\) and \(J_{2}\) for the three primary field rotations. (a)--(c) Holes; (d)--(f) electrons. Solid curves: 100 K; dashed: 300 K. The difference is due to electronic occupations at fixed potential.
\end{minipage}\par\medskip

At 0.10 hole/Fe the decrease of electronic temperature from 300 to 100 K reduces the magnitude of AFM \(J_{2}\) for the three primary field rotations (Table~S40), but the absolute values remain different. Figure~S3 compares both carrier signs. The native OpenMX orbital integral on the \(8^{3}\) mesh gives \(J_{2} = - 2.702\), \(+ 0.603\) and \(+ 9.305\) meV at 300, 100 and 4.2 K at this hole population. The 4.2 K metallic result is not sufficiently converged and the 100 K sign changes between the \(8^{3}\) and \(16^{3}\) calculations. The neutral OpenMX contour and finite-temperature integrals agree, but this does not establish convergence of the metallic contour. The 100 and 300 K electron-side behavior also differs across the codes; in particular the native OpenMX and full spatial VASP \(J_{2}\) change much more strongly at finite electron count than the local Wannier value.

\subsection*{A. Dependence on vertex, mesh and longer-range bonds}

The native and Löwdin OpenMX local rotations give different exchange at the same occupations even though they have identical energy spectra. At 0.10 hole/Fe the triples \(\left( J_{1}^{P},J_{1}^{AP},J_{2} \right)\) are \(( - 2.070, - 6.951, - 0.565)\) meV (native AO) and \(( - 2.539, - 5.198, + 1.085)\) meV (Löwdin). At the same filling the VASP full spatial value is \((2.174,0.411, - 0.906)\) meV, compared with \((0.858, - 0.049, - 3.906)\) meV for the augmentation-only vertex. The second-neighbor zero crossing in the latter VASP diagnostic is outside the sampled hole range, whereas in the Löwdin OpenMX calculation it is about 0.080 hole/Fe. Figure~S4 isolates the effect of changing the rotating field at fixed Hamiltonian. Figure~S5 and Table~S41 compare the meshes and band windows.

\par\medskip\noindent\begin{minipage}{\linewidth}
\centering\includegraphics[width=0.94\linewidth]{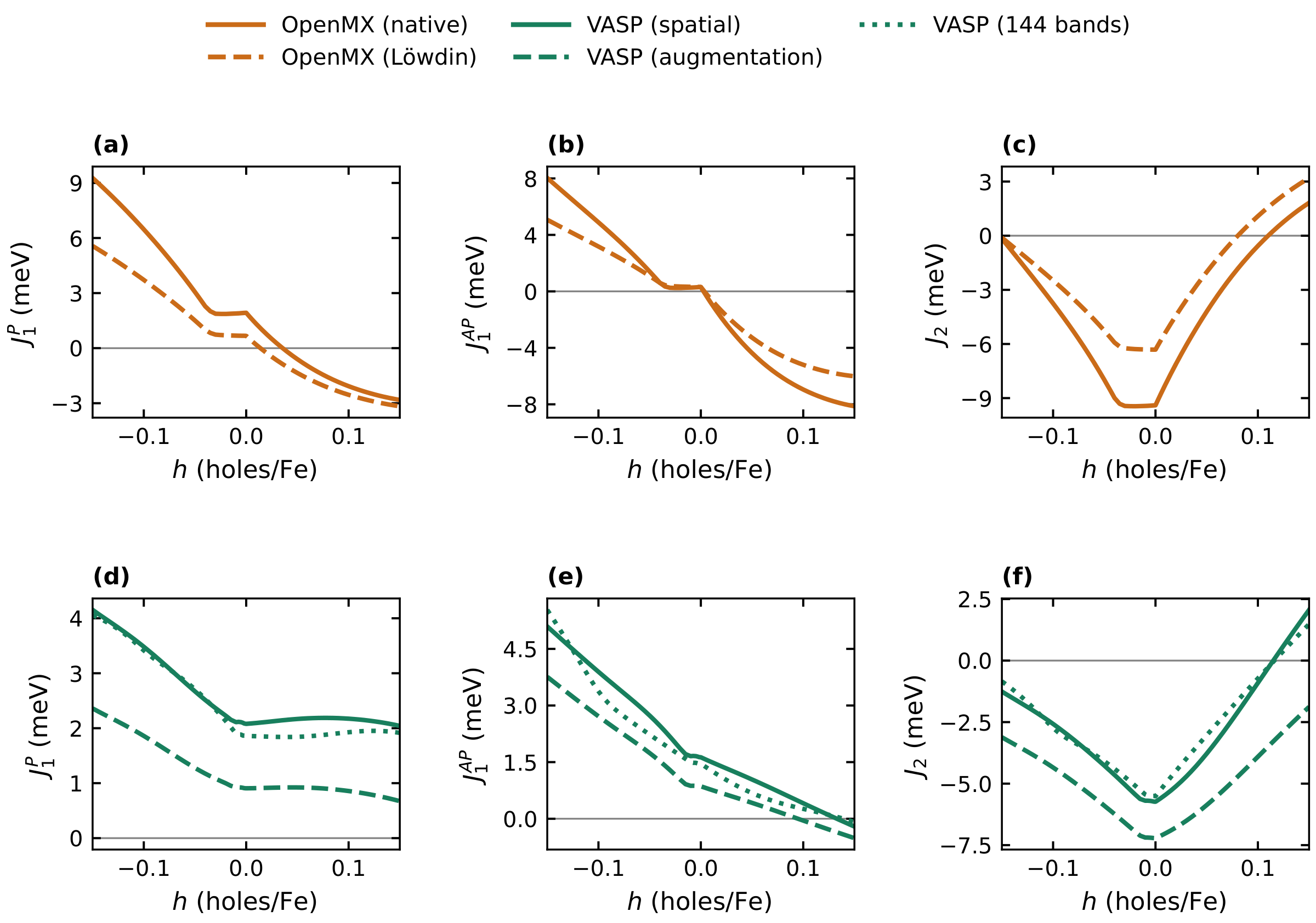}\par
\smallskip\small\raggedright \textbf{FIG. S4.} Effect of the local field definition at 100 K. The upper row shows original-basis and Löwdin OpenMX local fields with the same \(16^{3}\) half-shifted mesh. The lower row shows VASP full spatial field and augmentation-only field at \(12^{3}\) k/q with 24 bands; the additional full spatial \(7^{3}\)/144-band curve changes both grid and band cutoff. All curves are versus signed population \(h\).
\end{minipage}\par\medskip

\par\medskip\noindent\begin{minipage}{\linewidth}
\small \textbf{TABLE S41.} Exchange in meV at 0.10 hole per Fe and 100 K. The energy depth is measured from the valence-band maximum. The two 24-band VASP calculations use the same electronic mesh and different magnetic meshes. The 144-band calculation changes both meshes.\par\smallskip
\centering\setlength{\tabcolsep}{5pt}\renewcommand{\arraystretch}{1.12}
\fitwidth{\linewidth}{\begin{tabular}{@{}lcccc@{}}\toprule
\textbf{Method} & \(E_{v} - \mu\) \textbf{(meV)} & \(J_{1}^{P}\) & \(J_{1}^{AP}\) & \(J_{2}\) \\
\midrule
QE local, \(16^{3}\) & $75.82$ & $2.684$ & $3.191$ & $-1.248$ \\
QE local, \(24^{3}\) & $75.75$ & $2.686$ & $3.189$ & $-1.221$ \\
OpenMX native, \(12^{3}\) & $26.95$ & $-2.063$ & $-6.920$ & $-0.557$ \\
OpenMX native, \(16^{3}\) & $28.12$ & $-2.070$ & $-6.951$ & $-0.565$ \\
OpenMX Löwdin, \(16^{3}\) & $28.12$ & $-2.539$ & $-5.198$ & $1.085$ \\
VASP spatial, \(12^{3}\) k/\(6^{3}\) q (24 bands) & $28.08$ & $2.193$ & $0.409$ & $-0.901$ \\
VASP spatial, \(12^{3}\) k/q (24 bands) & $28.08$ & $2.174$ & $0.411$ & $-0.906$ \\
VASP spatial, \(7^{3}\) k/q (144 bands) & $17.30$ & $1.927$ & $0.262$ & $-0.723$ \\
VASP augmentation, \(12^{3}\) k/q (24 bands) & $28.08$ & $0.858$ & $-0.049$ & $-3.906$ \\
\bottomrule\end{tabular}}
\end{minipage}\par\medskip

\par\medskip\noindent\begin{minipage}{\linewidth}
\centering\includegraphics[width=0.94\linewidth]{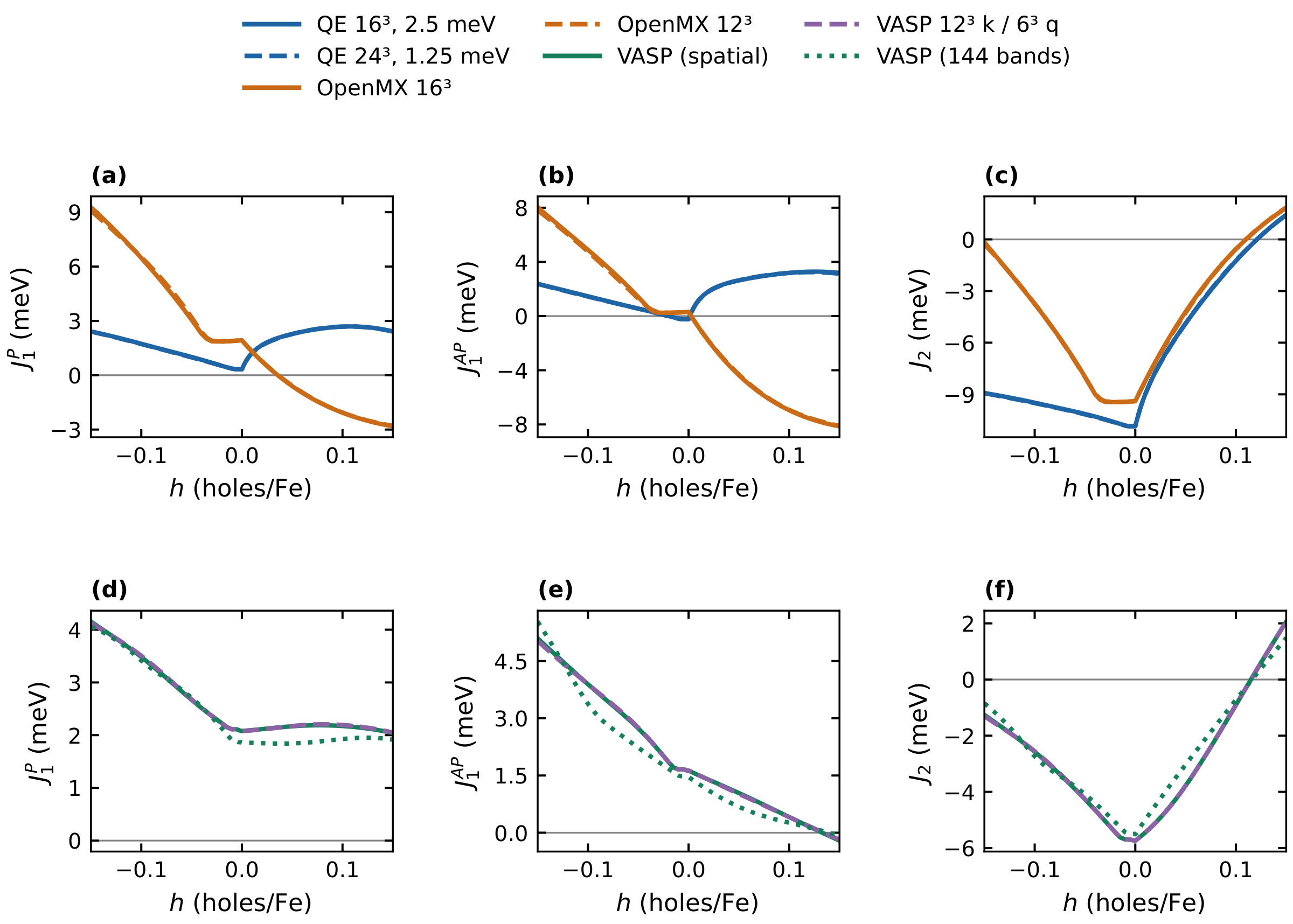}\par
\smallskip\small\raggedright \textbf{FIG. S5.} Mesh dependence of exchange at 100 K. The upper panels compare QE on \(16^{3}\) and \(24^{3}\) meshes with different energy spacings and OpenMX on \(12^{3}\) and \(16^{3}\) meshes with the same energy spacing. The lower panels compare two 24-band VASP calculations with the same \(12^{3}\) electronic mesh and different magnetic meshes (\(12^{3}\) and \(6^{3}\)). The 144-band calculation uses \(7^{3}\) for both meshes.
\end{minipage}\par\medskip

At 0.10 hole per Fe the \(24^{3}\) QE and \(12^{3}\) OpenMX checks change \(J_{2}\) by 0.027 and 0.008 meV, respectively, relative to \(16^{3}\) (Table~S41). In VASP, the \(7^{3}\) mesh with 144 bands gives \(- 0.72\) meV. Since both the number of bands and the mesh change, these calculations cannot separate the two sources of error in the metallic state.

Interpolating between calculated hole counts at 100 K, we find that the zero of \(J_{2}\) is \(h = 0.12096\) for QE \(16^{3}\) and 0.12085 for QE \(24^{3}\), and 0.10979 and 0.10998 for OpenMX native \(12^{3}\) and \(16^{3}\). Spatial VASP gives 0.11489 and 0.11496 for \(12^{3}\) k with \(6^{3}\) and \(12^{3}\) q, respectively, and 0.11607 for \(7^{3}\) k/q with 144 bands. At 300 K, \(J_{2}\) remains AFM throughout the sampled range in all three reference calculations. In VASP it nearly vanishes at 0.15 hole/Fe on the \(12^{3}\) mesh. The 144-band VASP result changes sign at approximately 0.146 hole/Fe. Figure~S6 compares the filling dependence through the fifth shell.

\par\medskip\noindent\begin{minipage}{\linewidth}
\centering\includegraphics[width=0.94\linewidth]{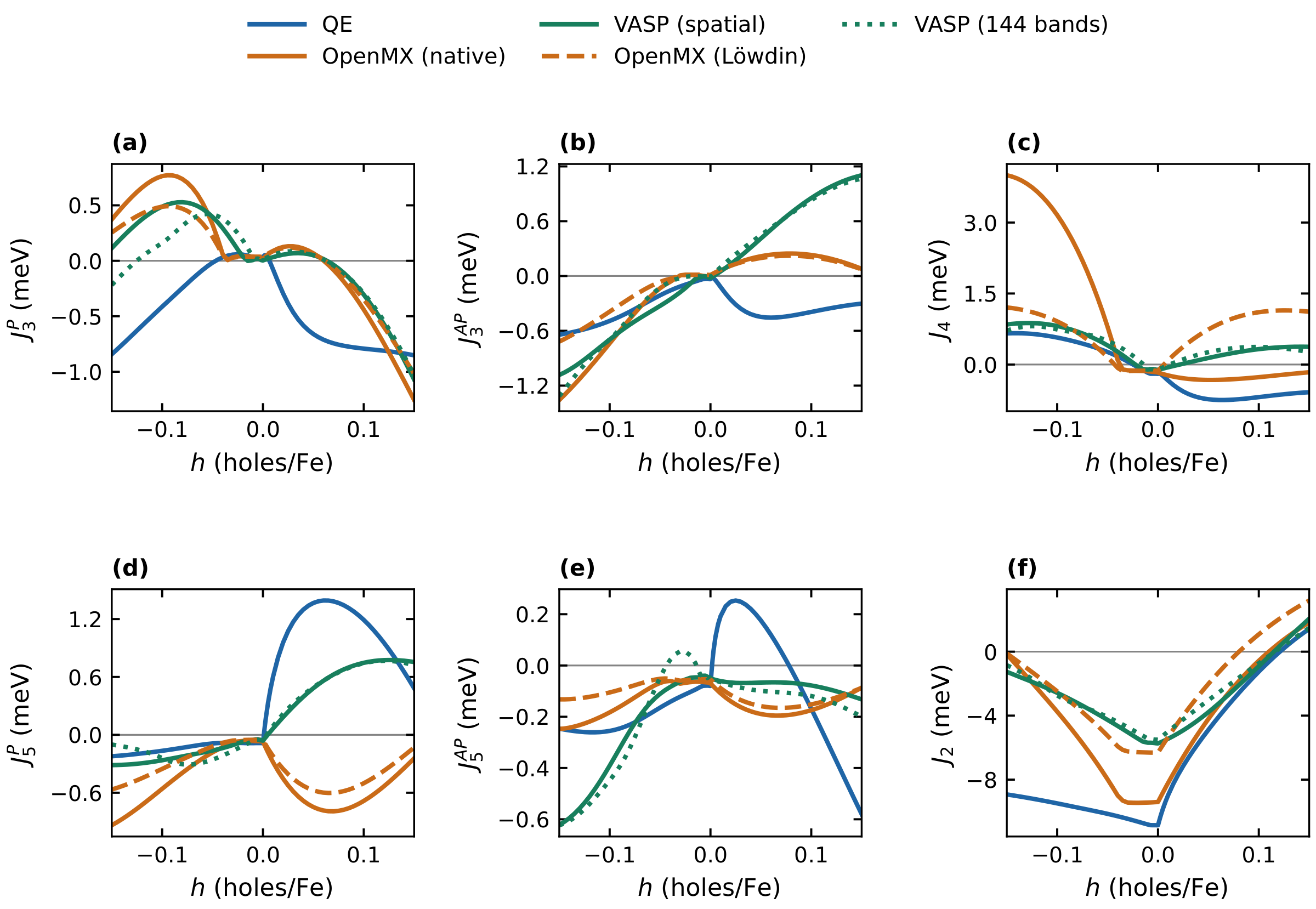}\par
\smallskip\small\raggedright \textbf{FIG. S6.} Longer-range exchange versus signed population \(h\) at 100 K, with \(J_{2}\) shown for scale. The spatial VASP results and the Löwdin OpenMX result include multiplicities of all physical bonds in each displayed class. For the initial QE and native OpenMX local spectral scans, the outer-shell values use selected symmetry representatives; the first three exchange coefficients have symmetry-equivalent bonds within their classes. The longer-range metallic coefficients are more sensitive to the sampling, orbital vertex and finite-q periodic transform than \(J_{2}\).
\end{minipage}\par\medskip

\section*{S22. COMPLETE INVERSE RESPONSE AND RSA IN THE INDEPENDENT ORBITAL SPACES}

Each Fe site has six \(d,s\) orbitals and hence 36 independent real spin-density components for each spin direction. We use Löwdin orbitals in OpenMX. In VASP we project onto the normalized first all-electron radial wave for each angular momentum \(l\) and magnetic quantum number \(m\). Inside the PAW sphere we obtain its amplitude by contracting the radial overlaps with the two projector coefficients. The orbitals are orthonormal within each sphere. For neutral VASP we also include the O \(p\) orbitals and set the induced field on O to zero.

At each filling we calculate \(\mathbf{b} = \left\lbrack \chi^{0}(0) \right\rbrack^{- 1}\mathbf{m}\) in the full Fe orbital basis and fit a rank-one interaction on each site. With this interaction, the atomic response depends on just two quantities per Fe, the total moment and the combination of orbital spin densities that couples to the local field.

\par\medskip\noindent\begin{minipage}{\linewidth}
\small \textbf{TABLE S42.} Neutral stiffness at \(\mathbf{q}_{*} = (1/2,1/2,0)\) (meV/\(\mu_{B}^{2}\)). The coherent QE moment result is compared with coherent and relaxed VASP moment projections on a \(12^{3}\) mesh, 24 bands. The VASP full 90-operator test includes the oxygen response without a fitted oxygen interaction.\par\smallskip
\centering\setlength{\tabcolsep}{5pt}\renewcommand{\arraystretch}{1.12}
\fitwidth{\linewidth}{\begin{tabular}{@{}lccc@{}}\toprule
\textbf{Fe orbital space} & \textbf{QE coherent} & \textbf{VASP coherent} & \textbf{VASP relaxed} \\
\midrule
Diagonal \(d\) & $-1.158$ & $0.0695$ & $0.0691$ \\
Complete \(d\) & $0.225$ & $0.8205$ & $0.6956$ \\
Diagonal \(d,s\) & $-1.095$ & $0.1196$ & $0.1185$ \\
Complete \(d,s\) & $0.719$ & $1.1708$ & $0.7694$ \\
\bottomrule\end{tabular}}
\end{minipage}\par\medskip

The QE complete \(d,s\) relaxed stiffness is 0.523 meV/\(\mu_{B}^{2}\), whereas OpenMX gives 1.182 meV/\(\mu_{B}^{2}\) at the same wavevector in its complete orbital fit. VASP gives 0.7694 meV/\(\mu_{B}^{2}\) at \(12^{3}\) and 0.7697 at \(16^{3}\); replacing the first radial channel with the dominant radial-wave projection gives 0.8154 meV/\(\mu_{B}^{2}\) at \(12^{3}\). The negative diagonal-orbital stiffness found in the original QE model is not present in the PAW projection even before including the off-diagonal orbital densities. The oxygen cancellation in the soft mode nevertheless persists: the norm of the induced O \(p\) spin density in the VASP projection, after averaging the circular response, is \(2.31 \times 10^{- 7}\) for a normalized soft Fe mode, compared with 0.0217 for relative rotation at \(\Gamma\). The individual circular channels have norm \(7.63 \times 10^{- 4}\) at the soft wavevector. The original QE normalized soft mode has induced oxygen norm \(5 \times 10^{- 5}\) compared with 0.0351 for relative rotation. These numbers use different local spin-density operators. The bare on-site Fe and O transverse responses in QE are 1.13 and 0.125 in the corresponding inverse-eV moment convention; the OpenMX full-site JAMES values are 0.917 and 0.161. The VASP bare Fe value increases from 0.969 to 1.003 on increasing the 24-band space to 96 bands in its radial projection.

\par\medskip\noindent\begin{minipage}{\linewidth}
\small \textbf{TABLE S43.} Complete relaxed inverse response and RSA at neutrality in meV. The common population comparison uses \(12^{3}\) electronic and \(6^{3}\) magnetic meshes (100 K). Additional VASP band windows are from the same 96-band Hamiltonian at \(7^{3}\) k/q; the odd mesh does not contain the exact frustrated wavevector.\par\smallskip
\centering\setlength{\tabcolsep}{5pt}\renewcommand{\arraystretch}{1.12}
\fitwidth{\linewidth}{\begin{tabular}{@{}lccc@{}}\toprule
\textbf{Method} & \(J_{1}^{P}\) & \(J_{1}^{AP}\) & \(J_{2}\) \\
\midrule
QE full inverse & $0.7313$ & $0.4314$ & $-10.3682$ \\
QE RSA1 & $0.7157$ & $0.4173$ & $-10.3643$ \\
QE RSA2 & $0.7312$ & $0.4314$ & $-10.3682$ \\
OpenMX full inverse & $1.1049$ & $0.2157$ & $-6.4325$ \\
OpenMX RSA1 & $1.0986$ & $0.2087$ & $-6.4305$ \\
OpenMX RSA2 & $1.1048$ & $0.2157$ & $-6.4324$ \\
VASP full inverse & $1.9505$ & $1.3669$ & $-6.1231$ \\
VASP RSA1 & $1.9447$ & $1.3605$ & $-6.1168$ \\
VASP RSA2 & $1.9505$ & $1.3669$ & $-6.1231$ \\
VASP full inverse, \(7^{3}\) k/q, 24 bands & $1.9441$ & $1.3613$ & $-6.1225$ \\
VASP full inverse, \(7^{3}\) k/q, 48 bands & $1.6006$ & $1.0834$ & $-6.2302$ \\
VASP full inverse, \(7^{3}\) k/q, 96 bands & $1.1419$ & $0.5238$ & $-6.5979$ \\
\bottomrule\end{tabular}}
\end{minipage}\par\medskip

High-lying empty bands affect the neutral VASP inverse response (Table~S43). Increasing the window to 96 bands at fixed \(7^{3}\) mesh changes the NN exchange and leaves \(J_{2}\) AFM with somewhat larger magnitude. The special \(\mathbf{q}_{*}\) check in Table~S42 is done on an even mesh; the odd-mesh complete band-window calculation is not a separate convergence check of this stiffness.

\subsection*{A. Population dependence of the fitted inverse response}

The common comparison uses 17 populations (\(h = 0,\allowbreak \pm 0.005,\allowbreak \pm 0.01,\allowbreak \pm 0.025,\allowbreak \pm 0.05,\allowbreak \pm 0.075,\allowbreak \pm 0.10,\allowbreak \pm 0.125,\allowbreak \pm 0.15\)) at 100 K. In contrast to the primary local OpenMX field-rotation scan, all three inverse calculations use centered \(12^{3}\) electronic and \(6^{3}\) magnetic meshes. A spectral sum evaluates the uniform bare orbital response at each population. The reduced response at all wavevectors follows from an imaginary-time FFT using 78 quadrature nodes (13 intervals, six Gauss--Legendre nodes per interval) up to half the inverse temperature, with both spin-flip channels included. We use the mean stiffness of the two circular components. JAMES uses the reduced response to calculate the full moment inverse and the first- and second-order RSA terms, including the second-order change of internal relaxation. The reciprocal-space inverse and the real-space transform agree with the independent implementation to better than \(4 \times 10^{- 14}\) eV/\(\mu_{B}^{2}\) and \(2 \times 10^{- 11}\) meV, respectively, for all 51 responses. The uniform residual is not corrected by a shift of diagonal exchange; the local interaction is fitted to the uniform transverse identity.

\par\medskip\noindent\begin{minipage}{\linewidth}
\small \textbf{TABLE S44.} Selected common-mesh inverse responses at 100 K. \(J_{2}\) in meV; \(K_{\min}\) and \(K_{r}\) in meV/cell, respectively the smallest sampled finite-\(q\) angular stiffness and the relative-sublattice stiffness at \(\Gamma\) excluding the common rotation. The complete orbital rank-one model is fitted independently at each \(h\).\par\smallskip
\centering\setlength{\tabcolsep}{5pt}\renewcommand{\arraystretch}{1.12}
\fitwidth{\linewidth}{\begin{tabular}{@{}lcccccc@{}}\toprule
 & \multicolumn{3}{c}{\textbf{QE}} & \multicolumn{3}{c}{\textbf{OpenMX}} \\
\(h\) & \(J_{2}\) & \(K_{\min}\) & \(K_{r}\) & \(J_{2}\) & \(K_{\min}\) & \(K_{r}\) \\
\midrule
-0.100 & $-9.256$ & $-7.036$ & $177.671$ & $-2.481$ & $-67.236$ & $-67.796$ \\
-0.050 & $-9.802$ & $1.271$ & $203.173$ & $-5.281$ & $-5.449$ & $65.942$ \\
0 & $-10.368$ & $6.910$ & $243.561$ & $-6.432$ & $8.926$ & $152.381$ \\
0.025 & $-5.709$ & $0.310$ & $80.730$ & $-3.852$ & $8.090$ & $132.776$ \\
0.050 & $-3.317$ & $-5.471$ & $-5.344$ & $-1.836$ & $-7.996$ & $114.206$ \\
0.075 & $-1.248$ & $-45.580$ & $-79.909$ & $-0.143$ & $-48.960$ & $97.168$ \\
0.100 & $0.452$ & $-96.951$ & $-123.717$ & $1.344$ & $-96.244$ & $80.846$ \\
0.125 & $1.779$ & $-128.666$ & $-140.568$ & $2.581$ & $-125.032$ & $68.726$ \\
& \multicolumn{3}{c}{VASP} & \multicolumn{3}{c}{} \\
\(h\) & \(J_{2}\) & \(K_{\min}\) & \(K_{r}\) & & & \\
-0.100 & $-3.275$ & $-34.063$ & $3.252$ & & & \\
-0.050 & $-4.789$ & $-9.410$ & $37.403$ & & & \\
0 & $-6.123$ & $6.641$ & $117.648$ & & & \\
0.025 & $-5.171$ & $5.643$ & $78.008$ & & & \\
0.050 & $-4.008$ & $-4.492$ & $38.530$ & & & \\
0.075 & $-2.676$ & $-16.996$ & $2.403$ & & & \\
0.100 & $-1.297$ & $-26.029$ & $-26.933$ & & & \\
0.125 & $0.038$ & $-40.214$ & $-49.178$ & & & \\
\bottomrule\end{tabular}}
\end{minipage}\par\medskip

On the common mesh the lowest finite-\(q\) stiffness changes sign between 0.025 and 0.05 hole/Fe in each fitted model (Table~S44). Section~S13 gives the finer-mesh QE estimate. At 0.10 hole/Fe the relative-sublattice stiffness at \(\Gamma\) is negative in QE and VASP and positive in OpenMX. The projected Fe1 moments at neutrality and 0.10 hole/Fe are \((3.642,3.708)\) in QE, \((3.577,3.634)\) in OpenMX and \((3.564,3.639)\,\mu_{B}\) in VASP. The moments thus increase slightly as AFM-II loses transverse stability. Figure~S7 shows the exchange as a function of depth from each band edge.

\par\medskip\noindent\begin{minipage}{\linewidth}
\centering\includegraphics[width=0.94\linewidth]{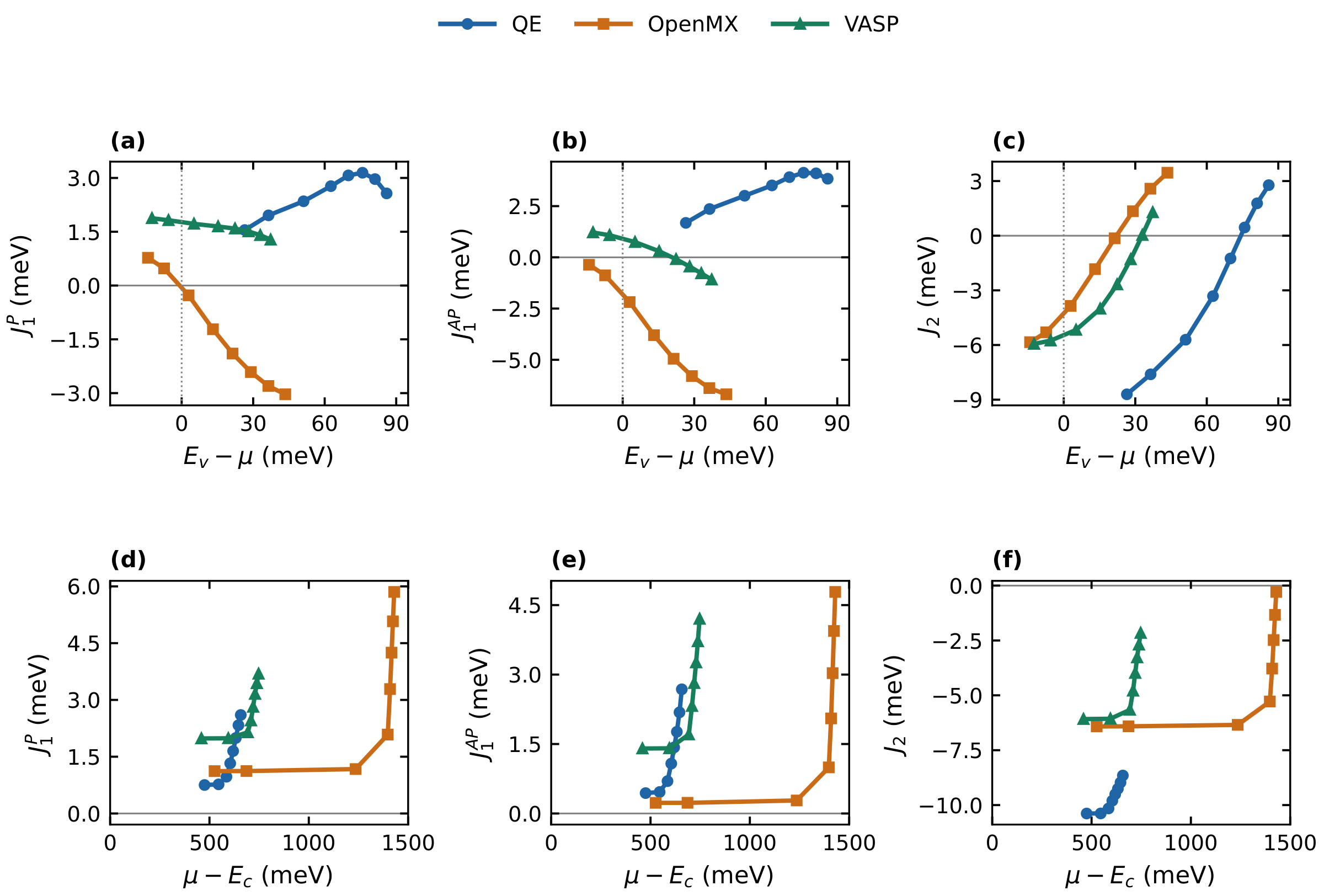}\par
\smallskip\small\raggedright \textbf{FIG. S7.} Relaxed complete orbital inverse exchange versus band-edge depth at 100 K. The upper row shows holes measured from the valence edge; lower row: electrons measured from the conduction edge. Symbols correspond to the eight positive and eight negative carrier populations. The neutral point is omitted on these energy plots because its chemical potential is in the middle of the gap. The centered \(12^{3}\) electronic and \(6^{3}\) magnetic meshes are shared by all three calculations.
\end{minipage}\par\medskip

\subsection*{B. Short-range expansion at metallic occupation}

Figure~S8 shows the difference between the short-range expansion and full inversion at each filling. Table~S45 gives the largest absolute difference for each bond. For \(J_{2}\) the first-order errors reach 0.092, 0.083 and 0.011 meV in QE, OpenMX and VASP, respectively. At second order the maxima fall to 0.0067, 0.0028 and 0.0007 meV. The second-order error stays below 0.007 meV for all the bonds tested.

\par\medskip\noindent\begin{minipage}{\linewidth}
\centering\includegraphics[width=0.94\linewidth]{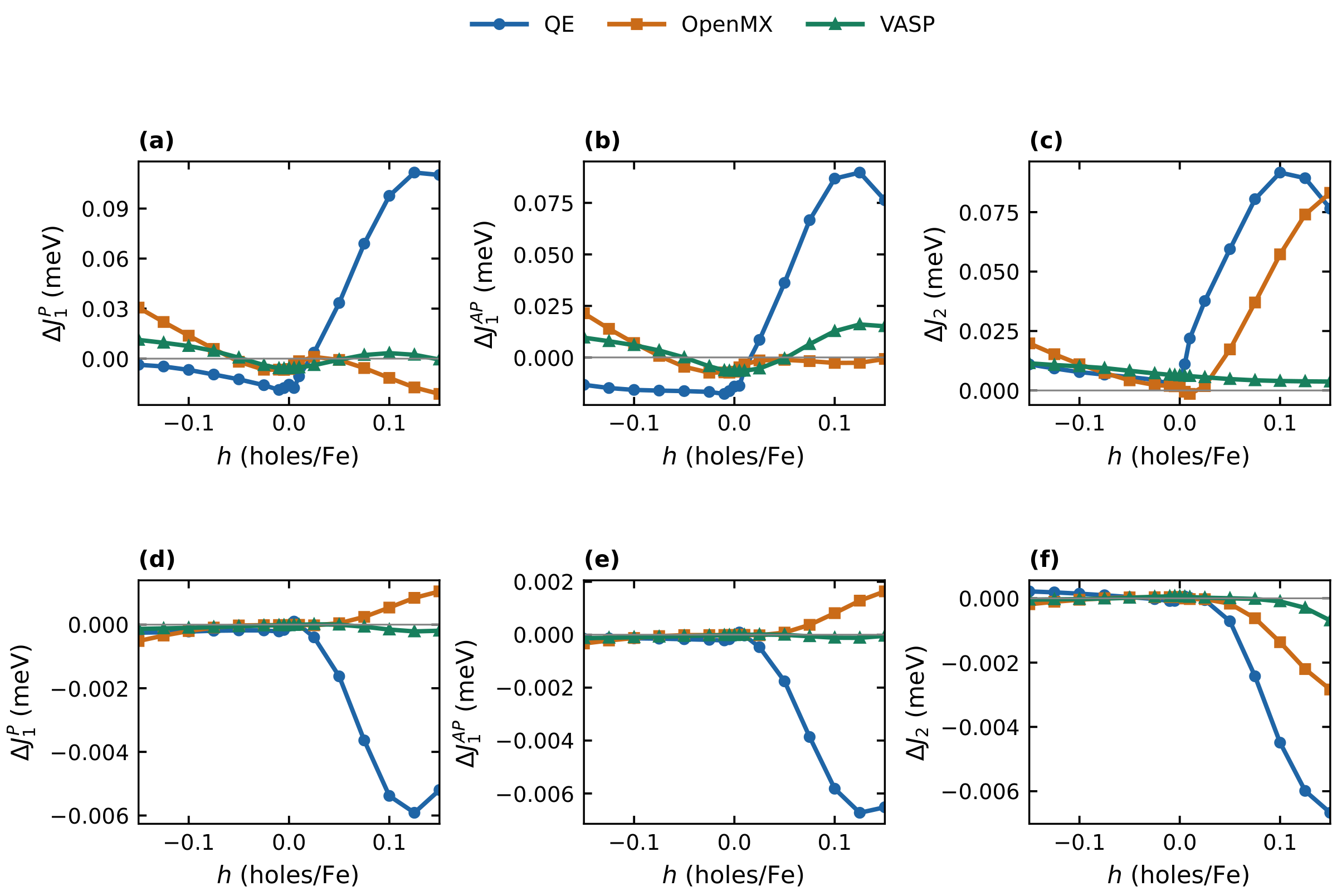}\par
\smallskip\small\raggedright \textbf{FIG. S8.} Difference \(J^{RSA} - J^{full}\) in meV at 100 K for the same reduced susceptibility. The upper row shows first order and the lower row second order. Symbols mark the 17 fillings. The vertical scales differ between rows.
\end{minipage}\par\medskip

\par\medskip\noindent\begin{minipage}{\linewidth}
\small \textbf{TABLE S45.} Maximum absolute RSA error over all 17 signed populations, in meV, for each bond class. The native JAMES response is evaluated with 100 K occupations and compared with full inversion of the same rank-one reduced response.\par\smallskip
\centering\setlength{\tabcolsep}{5pt}\renewcommand{\arraystretch}{1.12}
\fitwidth{\linewidth}{\begin{tabular}{@{}lcccccc@{}}\toprule
 & \multicolumn{3}{c}{\textbf{RSA1}} & \multicolumn{3}{c}{\textbf{RSA2}} \\
\textbf{Bond} & \textbf{QE} & \textbf{OpenMX} & \textbf{VASP} & \textbf{QE} & \textbf{OpenMX} & \textbf{VASP} \\
\midrule
\(J_{1}^{P}\) & $0.11160$ & $0.03061$ & $0.01125$ & $0.00591$ & $0.00105$ & $0.00021$ \\
\(J_{1}^{AP}\) & $0.08974$ & $0.02142$ & $0.01602$ & $0.00673$ & $0.00164$ & $0.00013$ \\
\(J_{2}\) & $0.09166$ & $0.08313$ & $0.01143$ & $0.00667$ & $0.00284$ & $0.00069$ \\
\(J_{3}^{P}\) & $0.05522$ & $0.01611$ & $0.00618$ & $0.00280$ & $0.00080$ & $0.00009$ \\
\(J_{3}^{AP}\) & $0.04756$ & $0.01948$ & $0.00651$ & $0.00332$ & $0.00051$ & $0.00023$ \\
\(J_{4}\) & $0.06315$ & $0.05649$ & $0.01327$ & $0.00305$ & $0.00173$ & $0.00015$ \\
\(J_{5}^{P}\) & $0.02822$ & $0.03317$ & $0.00630$ & $0.00240$ & $0.00033$ & $0.00017$ \\
\(J_{5}^{AP}\) & $0.02325$ & $0.01508$ & $0.00704$ & $0.00207$ & $0.00032$ & $0.00007$ \\
\bottomrule\end{tabular}}
\end{minipage}\par\medskip

\section*{S23. LONGITUDINAL RESPONSE, FINITE-ANGLE ROTATIONS AND ORDERING SCALES IN THE INDEPENDENT MODELS}

We use the local interaction fitted to transverse rotations to calculate the energy cost of changing the moment magnitude. The minimum longitudinal stiffness decreases in all three calculations on adding 0.10 hole per Fe. The meshes differ between calculations.

\par\medskip\noindent\begin{minipage}{\linewidth}
\small Minimum longitudinal stiffness in eV/\(\mu_{B}^{2}\).\par\smallskip
\centering\setlength{\tabcolsep}{5pt}\renewcommand{\arraystretch}{1.12}
\fitwidth{\linewidth}{\begin{tabular}{@{}lcccc@{}}\toprule
 & \textbf{Electronic mesh} & \textbf{Magnetic mesh} & \textbf{Neutral} & \textbf{0.10 hole/Fe} \\
\midrule
QE & \(16^{3}\) & \(8^{3}\) & $4.956$ & $0.185$ \\
OpenMX & \(8^{3}\) & \(8^{3}\) & $7.379$ & $0.393$ \\
VASP & \(12^{3}\) & \(6^{3}\) & $6.589$ & $0.139$ \\
\bottomrule\end{tabular}}
\end{minipage}\par\medskip

In VASP, fixing the total charge in the uniform response leaves the minimum at 0.139 eV/\(\mu_{B}^{2}\) for 0.10 hole per Fe. At 0.10 added electron per Fe, the minimum is \(- 0.536\) eV/\(\mu_{B}^{2}\) at fixed chemical potential and \(- 0.516\) eV/\(\mu_{B}^{2}\) at fixed charge. At 0.05 added electron per Fe, QE gives \(- 0.297\) eV/\(\mu_{B}^{2}\) and OpenMX gives \(+ 2.383\) eV/\(\mu_{B}^{2}\). Determining where the longitudinal stiffness changes sign requires comparable orbital projections and better convergence at metallic fillings.

The independent OpenMX amplitude test scales the original spin splitting by a common factor \(x\). At \(x = 0.6\) the neutral Löwdin Fe moment decreases from 3.581 to \(3.372\,\mu_{B}\) while native \(J_{2}\) changes from \(- 9.396\) to \(- 16.109\) meV. The corresponding original QE moment and exchange values are 3.644 to \(3.375\,\mu_{B}\) and \(- 10.851\) to \(- 15.546\) meV. The enhancement of AFM exchange as the imposed magnetic splitting decreases is therefore reproduced in this different orbital Hamiltonian. In OpenMX at \(x = 0.6\) and 0.10 hole/Fe, \(J_{2} = - 7.146\) meV, and its neutral gap at the reduced field is 1.673 eV.

\par\medskip\noindent\begin{minipage}{\linewidth}
\small \textbf{TABLE S46.} Independent VASP finite-angle frozen-field band free energies relative to AFM-II at fixed input field amplitude and 100 K. Energies in meV/Fe. The 96-band common basis contains 111--117 independent vectors per spin after overlap diagonalization. The O-region fields are held fixed in direction. The moments remain large near the hole-induced shallow minimum.\par\smallskip
\centering\setlength{\tabcolsep}{5pt}\renewcommand{\arraystretch}{1.12}
\fitwidth{\linewidth}{\begin{tabular}{@{}lccc@{}}\toprule
\textbf{Relative angle} & \textbf{neutral} & \textbf{0.10 hole/Fe} & \textbf{0.10 electron/Fe} \\
\midrule
\(180^{\circ}\) & $0$ & $0$ & $0$ \\
\(179^{\circ}\) & $0.004179$ & $-0.001902$ & $0.000600$ \\
\(175^{\circ}\) & $0.104448$ & $-0.041197$ & $0.014676$ \\
\(165^{\circ}\) & $0.937928$ & $-0.243381$ & $0.078417$ \\
\(160^{\circ}\) & $1.664126$ & $-0.349077$ & $0.138193$ \\
\(155^{\circ}\) & $2.593510$ & $-0.372485$ & $0.233777$ \\
\(150^{\circ}\) & $3.722773$ & $-0.269380$ & $0.398014$ \\
\(90^{\circ}\) & $30.352536$ & $14.420388$ & $12.232660$ \\
\(0^{\circ}\) & $70.410115$ & $45.372202$ & $38.448391$ \\
\bottomrule\end{tabular}}
\end{minipage}\par\medskip

For the VASP rotations we use the PAW overlap matrix to construct a common basis from both spin channels. In the larger calculation we start with 96 bands per spin and diagonalize the overlap matrix. The spin-independent Hamiltonian is reconstructed using the eigenstate equation and the actual magnetic field. For both the 48- and 96-band tests, uniform rotation of the entire field leaves the band free energy invariant to approximately \(10^{- 10}\) meV/cell. In the 96-band basis the reference occupied eigenvalue discrepancy is at most 2.78 meV and the conduction-edge discrepancy 0.91 meV. At 0.10 hole/Fe the shallow minimum near \(155^{\circ}\) has a Fe density-sphere moment of \(3.718\,\mu_{B}\). The 48-band calculation also gives a small negative energy difference near \(150\)--\(165^{\circ}\). At reduced amplitude \(x = 0.6\) the neutral VASP AFM state has moment \(3.385\,\mu_{B}\), and the AFM-to-FM band energy difference at that amplitude increases from 70.41 to 207.07 meV/Fe. At \(x = 0.2\) the moment is \(1.692\,\mu_{B}\) and the FM state is lower by 177.12 meV/Fe. This is a change of the input field amplitude; it does not impose equal output Fe moments on the two magnetic states, and finite-angle band energy differences are not infinitesimal \(J_{2}\)s.

In the OpenMX two-sublattice angle calculation on a \(6^{3}\) mesh the Fe--O magnetic hopping follows the Fe end, while Fe--Fe and O--O terms are shared. The common amplitude is relaxed. The neutral energy at \(165^{\circ}\) is \(+ 1.327\) meV/Fe and that at 0.10 hole/Fe is \(+ 0.805\) meV/Fe relative to AFM-II. Thus this choice of field does not reproduce the shallow minimum of the original QE calculation (\(- 0.43\) meV/Fe near \(165^{\circ}\)) or the VASP spatial-field result. A finite-\(q\) instability of the fitted inverse response need not imply a negative two-sublattice uniform rotation energy for a different field and amplitude constraint. The nonuniform finite-angle rotation and the full constrained noncollinear exchange tensors of the original QE calculation have not been independently reproduced. The small angle energies in Table~S46 also remain sensitive to the finite common-basis approximation.

\par\medskip\noindent\begin{minipage}{\linewidth}
\small \textbf{TABLE S47.} Two-shell ordering-temperature estimates from the independent exchange sets, using Eq.~(S45) and the same midpoint integration on a \(192^{3}\) mesh. Temperatures in K. The last column multiplies the classical RPA scale by 1.5 for \(S = 2\). These are fixed-length Heisenberg model estimates, not transitions calculated from the temperature-dependent electronic structure.\par\smallskip
\centering\setlength{\tabcolsep}{5pt}\renewcommand{\arraystretch}{1.12}
\fitwidth{\linewidth}{\begin{tabular}{@{}lccc@{}}\toprule
\textbf{Method} & \textbf{MFA} & \textbf{RPA} & \(1.5\, T_{N}^{RPA}\) \\
\midrule
QE local RPT & $529.8$ & $396.2$ & $594.4$ \\
QE complete relaxed & $495.2$ & $360.5$ & $540.7$ \\
OpenMX native JX \(8^{3}\) & $511.4$ & $406.2$ & $609.3$ \\
OpenMX JAMES Löwdin local \(8^{3}\) & $309.7$ & $232.4$ & $348.6$ \\
OpenMX complete relaxed \(6^{3}\) & $339.4$ & $266.5$ & $399.7$ \\
VASP augmentation \(12^{3}\) & $337.1$ & $233.2$ & $349.7$ \\
VASP spatial \(12^{3}\) k/q, 24 bands & $287.2$ & $214.5$ & $321.7$ \\
VASP spatial \(7^{3}\) k/q, 144 bands & $274.3$ & $204.6$ & $306.9$ \\
VASP complete relaxed \(12^{3}\) k/\(6^{3}\) q & $311.3$ & $236.6$ & $355.0$ \\
\bottomrule\end{tabular}}
\end{minipage}\par\medskip

In Table~S47, the smaller spatial VASP \(\left| J_{2} \right|\) gives a classical two-shell RPA scale of 205--214 K, closer to the observed ordering temperature of 192--200 K than the original QE and native OpenMX estimates. The approximate quantum spin factor increases this to 307--322 K. As in Sec.~S19, these estimates do not determine the physical ordering temperature: the coefficients are derivatives around AFM-II and neglect spin--orbit coupling, longitudinal fluctuations, magnetoelastic effects and defects.

The three Hamiltonians describe FeO with homogeneous changes in occupation. Explicit vacancies and constraints on the compensating holes enter only the separate model in Sec.~S15. The comparison therefore establishes neither a self-consistent hole distribution in defective FeO nor a common \(J_{2}(h)\) for different oxides.

\section*{S24. ORIGIN OF THE DIFFERENCE IN THE NEUTRAL SECOND-NEIGHBOR EXCHANGE}

\subsection*{A. Comparison in an 18-orbital basis}

The original QE, OpenMX and VASP calculations give different values of \(J_{2}\) even when the exchange is calculated from the relaxed inverse susceptibility (Table~S43 and Sec.~S22). To compare the Fe--O hopping and the on-site energies, we construct a basis of five Fe \(d\) and one Fe \(s\) orbital on each Fe and three O \(p\) orbitals on each O. The 18-orbital basis is the original QE Wannier basis. We use the same cubic AFM-II structure and fixed self-consistent Hamiltonians as in Sec.~S20.

In OpenMX we take the symmetrically orthogonalized 46-orbital Hamiltonian. We select bands 9--26 per spin, above the eight deep Fe \(p\) and O \(s\) bands. For Fe \(s\) and O \(p\) we use the radial combinations with the largest weight in these 18 bands. Orthogonalizing the projection matrix gives a Hamiltonian with the same 18 band energies on the electronic mesh.

In VASP we project onto the first normalized all-electron PAW partial wave of each angular component. We keep the 12 occupied bands above the O \(2s\) bands exactly. The remaining six orbitals are constructed from the projected empty bands 15--22, orthogonalized to the occupied subspace. We weight the empty-state projection amplitudes by \(\exp\left\lbrack - 0.1\left( \epsilon_{n\mathbf{k}} - \epsilon_{15,\mathbf{k}} \right)/eV \right\rbrack\), where \(\epsilon_{n\mathbf{k}}\) is the band energy and \(\epsilon_{15,\mathbf{k}}\) is the lowest empty band energy at the same wavevector. This avoids the nearly singular projection obtained by selecting only the first six empty bands. All three projected Hamiltonians describe 24 electrons per magnetic cell.

Table~S48 compares the models. The on-site energies are averages over the indicated block of the spin-averaged Hamiltonian \(H_{0}\). The exchange splitting is the difference between minority- and majority-spin on-site energies. The hopping amplitude is the square root of the sum of the squared absolute matrix elements of the nearest-neighbor hopping block, averaged over Fe--O bonds. The \(e_{g}\)--\(p\) block has one dominant \(\sigma\) component. We report the majority and minority amplitudes relative to the direction of the local Fe moment. The orbital energies and hopping amplitudes depend on the chosen localized orbitals.

\par\medskip\noindent\begin{minipage}{\linewidth}
\small \textbf{TABLE S48.} Electronic structure and hopping in the 18-orbital projections at a \(12^{3}\) mesh (half-shifted in OpenMX). All entries except the final row are in eV. The signed direct hopping is defined below.\par\smallskip
\centering\setlength{\tabcolsep}{5pt}\renewcommand{\arraystretch}{1.12}
\fitwidth{\linewidth}{\begin{tabular}{@{}lccc@{}}\toprule
\textbf{Quantity} & \textbf{QE} & \textbf{OpenMX} & \textbf{VASP} \\
\midrule
Gap & $1.664$ & $1.908$ & $1.660$ \\
\(e_{g}\) exchange splitting & $6.385$ & $7.526$ & $6.699$ \\
\(t_{2g}\) exchange splitting & $5.600$ & $5.805$ & $5.327$ \\
\(\epsilon_{e_{g}} - \epsilon_{p}\), spin average & $2.640$ & $2.221$ & $2.178$ \\
\(\epsilon_{t_{2g}} - \epsilon_{p}\), spin average & $1.732$ & $1.092$ & $1.470$ \\
Fe \(e_{g}\)--O \(p\), spin average & $1.285$ & $1.322$ & $1.337$ \\
Fe \(e_{g}\)--O \(p\), majority & $1.337$ & $1.228$ & $1.169$ \\
Fe \(e_{g}\)--O \(p\), minority & $1.234$ & $1.416$ & $1.505$ \\
Signed direct Fe \(e_{g}\)--Fe \(e_{g}\) & $0.014$ & \ensuremath{-}0.035 & \ensuremath{-}0.069 \\
\(\eta_{pd}\) & \ensuremath{-}0.0400 & $0.0712$ & $0.1257$ \\
\bottomrule\end{tabular}}
\end{minipage}\par\medskip

\subsection*{B. Spin-dependent hopping and the direct path}

For a Fe--O--Fe bond, let \(T_{iO}\) and \(T_{Oj}\) be the spin-averaged Fe \(e_{g}\)--O \(p\) and O \(p\)--Fe \(e_{g}\) hopping matrices. Let \(D_{ij}\) be the direct spin-averaged Fe \(e_{g}\)--Fe \(e_{g}\) hopping matrix for the same bond. We compare the direct hopping with the product of the two oxygen hopping matrices. The component of the direct hopping along this product is specified by

\begin{equation*}
\fitwidth{0.92\linewidth}{$\displaystyle \lambda_{dd} = \frac{Re\, Tr\left\lbrack \left( T_{iO}T_{Oj} \right)^{\dagger}D_{ij} \right\rbrack}{\parallel T_{iO}T_{Oj} \parallel_{F}^{2}},$}\tag{S48}
\end{equation*}

where \(\parallel M \parallel_{F}^{2}\) is the sum of the squared absolute values of the elements of a matrix \(M\). The signed direct hopping in Table~S48 is \(\lambda_{dd} \parallel T_{iO}T_{Oj} \parallel_{F}\), averaged over the six second-neighbor bonds. The mean coefficients \(\lambda_{dd}\) are \(+ 0.00853\), \(- 0.02023\) and \(- 0.03884\,{eV}^{- 1}\) in QE, OpenMX and VASP. Eliminating the O \(p\) levels gives an energy-dependent Fe--Fe hopping contribution \(T_{iO}\left( E - H_{p} \right)^{- 1}T_{Oj}\), where \(H_{p}\) is the O \(p\) Hamiltonian and \(E\) is the electron energy. If we approximate the denominator by a positive scalar for energies above the O \(p\) levels, this contribution and the direct hopping add in QE and partially cancel in OpenMX and VASP.

To compare the spin-dependent hopping, we use the ratio \(\eta_{pd}\) of the part of the signed magnetic Fe \(e_{g}\)--O \(p\) hopping parallel to its scalar hopping. Specifically, \(\eta_{pd}\) is the real matrix inner product of the spin-independent hopping \(H_{0}\) and the signed half-splitting \(s_{i}B\), divided by the squared norm of the spin-independent hopping, averaged over nearest Fe--O bonds. Here \(s_{i}\) is the sign of the Fe reference moment. We use this ratio in the QE Hamiltonian by replacing the corresponding block of \(B\) by \(s_{i}\eta_{pd}H_{0}\). For each second-neighbor Fe pair, we separately change the component of \(D_{ij}\) parallel to \(T_{iO}T_{Oj}\) to reproduce the target \(\lambda_{dd}\). The remaining component of \(D_{ij}\) is kept unchanged. These operations change the electronic Hamiltonian but retain the same definition of the local Fe field in the exchange calculation.

\subsection*{C. Changes of exchange at fixed electron number}

We recalculate the local magnetic RKKY exchange at \(T_{e} = 100\) K using the on-site Fe fields and the imaginary-time Green functions of the changed Hamiltonian, as in the main text. The electron number is fixed, and the Fe moments follow from the occupations. We integrate over imaginary time with eight Gauss--Legendre points per logarithmic panel and truncate the insulating tail at the smaller of \(\beta/2\) and \(32/E_{g}\), where \(E_{g}\) is the band gap and \(\beta = 1/\left( k_{B}T_{e} \right)\). We average \(J_{2}\) over the six second-neighbor bonds.

We first replace the spin-averaged on-site \(d\)--\(p\) energy differences, the \(e_{g}\) and \(t_{2g}\) exchange splittings and the spin-averaged Fe--O hopping amplitudes in QE by the corresponding values from Table~S48. The \(t_{2g}\)--\(p\) hopping is scaled by the ratio of the larger \(\pi\)-like singular values. We then test the spin-dependent hopping and the direct path individually and together. All target parameters are obtained from the Hamiltonians without using exchange values in their determination.

\par\medskip\noindent\begin{minipage}{\linewidth}
\small \textbf{TABLE S49.} Local magnetic RKKY \(J_{2}\) in meV in the original and modified QE Hamiltonians. Each modification uses the parameters extracted from the indicated code.\par\smallskip
\centering\setlength{\tabcolsep}{5pt}\renewcommand{\arraystretch}{1.12}
\fitwidth{\linewidth}{\begin{tabular}{@{}lcc@{}}\toprule
\textbf{Change} & \textbf{OpenMX target} & \textbf{VASP target} \\
\midrule
Original QE & \ensuremath{-}10.851 & \ensuremath{-}10.851 \\
On-site energies, splitting, scalar Fe--O hopping & \ensuremath{-}10.458 & \ensuremath{-}12.633 \\
Spin-dependent hopping only & \ensuremath{-}8.376 & \ensuremath{-}7.289 \\
Direct hopping only & \ensuremath{-}8.762 & \ensuremath{-}7.459 \\
Both hopping changes & \ensuremath{-}6.687 & \ensuremath{-}4.841 \\
All changes & \ensuremath{-}6.496 & \ensuremath{-}5.643 \\
\bottomrule\end{tabular}}
\end{minipage}\par\medskip

\par\medskip\noindent\begin{minipage}{\linewidth}
\small \textbf{TABLE S50.} Gap, Fe spin moment and \(e_{g}\)--\(e_{g}\) contribution to \(J_{2}\) for the hopping changes in the QE Hamiltonian. The \(e_{g}\) contribution uses the on-site Fe \(e_{g}\) blocks of the signed exchange fields.\par\smallskip
\centering\setlength{\tabcolsep}{5pt}\renewcommand{\arraystretch}{1.12}
\fitwidth{\linewidth}{\begin{tabular}{@{}lccc@{}}\toprule
\textbf{Change} & \textbf{Gap (eV)} & \(|M_{Fe}|\) \textbf{(}\(\mu_{B}\)\textbf{)} & \(J_{2}^{e_{g},e_{g}}\) \textbf{(meV)} \\
\midrule
Original QE & $1.664$ & $3.642$ & \ensuremath{-}11.341 \\
OpenMX spin-dependent hopping & $1.664$ & $3.619$ & \ensuremath{-}8.780 \\
OpenMX direct hopping & $1.664$ & $3.651$ & \ensuremath{-}9.215 \\
OpenMX both hopping changes & $1.664$ & $3.626$ & \ensuremath{-}7.062 \\
OpenMX all changes & $2.440$ & $3.653$ & \ensuremath{-}6.979 \\
VASP spin-dependent hopping & $1.664$ & $3.608$ & \ensuremath{-}7.651 \\
VASP direct hopping & $1.664$ & $3.657$ & \ensuremath{-}7.888 \\
VASP both hopping changes & $1.664$ & $3.619$ & \ensuremath{-}5.161 \\
VASP all changes & $2.200$ & $3.594$ & \ensuremath{-}6.121 \\
\bottomrule\end{tabular}}
\end{minipage}\par\medskip

Table~S49 shows that the spin-averaged hopping and on-site energies alone cannot account for the weaker exchange in OpenMX and VASP. The two hopping changes bring the QE result closer to the exchange for the parent Hamiltonians. Table~S50 shows that these changes weaken the dominant AFM \(e_{g}\) contribution while leaving the gap practically constant (changes below \(10^{- 5}\) eV). By contrast, the additional changes of scalar on-site energies and hopping affect the band edges and the gap.

For comparison, reducing the scalar \(e_{g}\)--O hopping in QE by 10, 20 and 30\% gives \(J_{2} = - 8.285\), \(- 6.000\) and \(- 4.081\) meV, respectively. Lowering the O \(p\) levels by 0.5 and 1.0 eV gives \(- 9.538\) and \(- 8.393\) meV. Increasing the on-site Fe \(d\) splitting by 10 and 25\% gives \(- 9.608\) and \(- 8.000\) meV. Reducing the scalar \(t_{2g}\)--O hopping by 20\% gives \(- 10.747\) meV but raises the gap to 1.900 eV. Although the exchange is sensitive to the strength of the scalar \(e_{g}\)--O hopping, that hopping differs little between the three projected models.

\subsection*{D. Convergence and comparison with the parent Hamiltonians}

\par\medskip\noindent\begin{minipage}{\linewidth}
\small \textbf{TABLE S51.} Neutral \(J_{2}\) in meV for the parent calculations and the 18-orbital models. The first row uses the local Fe field in QE and the Löwdin field in OpenMX, and the spatial field including PAW augmentation in VASP.\par\smallskip
\centering\setlength{\tabcolsep}{5pt}\renewcommand{\arraystretch}{1.12}
\fitwidth{\linewidth}{\begin{tabular}{@{}lccc@{}}\toprule
\textbf{Calculation} & \textbf{QE} & \textbf{OpenMX} & \textbf{VASP} \\
\midrule
Parent field rotation & \ensuremath{-}10.851 & \ensuremath{-}6.314 & \ensuremath{-}5.736 \\
Parent relaxed inverse susceptibility & \ensuremath{-}10.368 & \ensuremath{-}6.432 & \ensuremath{-}6.123 \\
18-orbital magnetic RKKY (\(12^{3}\)) & \ensuremath{-}10.851 & \ensuremath{-}5.057 & \ensuremath{-}4.734 \\
\bottomrule\end{tabular}}
\end{minipage}\par\medskip

\par\medskip\noindent\begin{minipage}{\linewidth}
\small \textbf{TABLE S52.} VASP projection tests for the 18-orbital Hamiltonian. The 12 occupied bands above O \(2s\) are kept fixed. Empty bands 15--\(n_{b}\) enter the projection with amplitude weight \(\exp\left\lbrack - w\left( \epsilon_{n\mathbf{k}} - \epsilon_{15,\mathbf{k}} \right) \right\rbrack\). The gap and splitting are in eV, \(w\) in \({eV}^{- 1}\), and \(J_{2}\) in meV.\par\smallskip
\centering\setlength{\tabcolsep}{5pt}\renewcommand{\arraystretch}{1.12}
\fitwidth{\linewidth}{\begin{tabular}{@{}lccccc@{}}\toprule
\textbf{Mesh} & \(n_{b}\) & \(w\) & \textbf{Gap} & \(e_{g}\) \textbf{splitting} & \(J_{2}\) \\
\midrule
\(7^{3}\) & $22$ & $0.10$ & $1.672$ & $6.698$ & \ensuremath{-}4.740 \\
\(7^{3}\) & $22$ & $0.25$ & $1.672$ & $6.660$ & \ensuremath{-}4.716 \\
\(7^{3}\) & $22$ & $0.50$ & $1.672$ & $6.634$ & \ensuremath{-}4.804 \\
\(7^{3}\) & $24$ & $0.10$ & $1.672$ & $6.703$ & \ensuremath{-}4.616 \\
\(7^{3}\) & $24$ & $0.25$ & $1.672$ & $6.660$ & \ensuremath{-}4.658 \\
\(7^{3}\) & $24$ & $0.50$ & $1.672$ & $6.634$ & \ensuremath{-}4.789 \\
\(7^{3}\) & $28$ & $0.10$ & $1.672$ & $6.710$ & \ensuremath{-}4.592 \\
\(7^{3}\) & $28$ & $0.25$ & $1.672$ & $6.660$ & \ensuremath{-}4.655 \\
\(7^{3}\) & $28$ & $0.50$ & $1.672$ & $6.634$ & \ensuremath{-}4.789 \\
\(12^{3}\) & $22$ & $0.10$ & $1.660$ & $6.699$ & \ensuremath{-}4.734 \\
\bottomrule\end{tabular}}
\end{minipage}\par\medskip

The projected VASP result changes by 0.007 meV from \(7^{3}\) to \(12^{3}\). Varying the empty-band cutoff and weight in the projection gives the range in Table~S52. The 18-orbital calculations still differ from the original OpenMX and VASP calculations by 1.26 and 1.00 meV, respectively (Table~S51). The projections change the orbital representation of the local rotation and omit higher bands. The separate hopping contributions characterize these Hamiltonians in the chosen localized basis.

Fischer \emph{et al.}~{[}7{]} obtained \(J_{2} = - 3.17\) and \(- 3.50\) meV from the magnetic force theorem and total-energy differences, respectively, using the local self-interaction correction at their equilibrium lattice constant of 4.39~Å. Their calculated Fe spin moment is \(3.68\,\mu_{B}\). The present comparison holds the lattice constant fixed at 4.334~Å. The different one-electron potential and lattice constant in Ref.~{[}7{]} both affect superexchange. We would need the spin-resolved electronic structure from their calculation at the same lattice constant to separate these effects.

\section*{REFERENCES}

\emph{Reference numbers follow the main text. Only works cited in this Supplemental Material are listed here.}

\noindent\hangindent=2em\hangafter=1 {[}1{]} R. M. Hazen and R. Jeanloz, Wüstite (Fe\textsubscript{1\ensuremath{-}x}O): A review of its defect structure and physical properties, \href{https://doi.org/10.1029/RG022i001p00037}{Rev. Geophys. Space Phys. \textbf{22}, 37 (1984)}.

\noindent\hangindent=2em\hangafter=1 {[}2{]} U. D. Wdowik, P. Piekarz, K. Parlinski, A. M. Oleś, and J. Korecki, Strong effects of cation vacancies on the electronic and dynamical properties of FeO, \href{https://doi.org/10.1103/PhysRevB.87.121106}{Phys. Rev. B \textbf{87}, 121106(R) (2013)}.

\noindent\hangindent=2em\hangafter=1 {[}4{]} G. E. Kugel, B. Hennion, and C. Carabatos, Low-energy magnetic excitations in wustite (Fe\textsubscript{1\ensuremath{-}x}O), \href{https://doi.org/10.1103/PhysRevB.18.1317}{Phys. Rev. B \textbf{18}, 1317 (1978)}.

\noindent\hangindent=2em\hangafter=1 {[}5{]} G. Kugel, B. Hennion, and C. Carabatos, Magnetic excitation in non-stoichiometric wustite (Fe\(_{1 - x}\)O), \href{https://doi.org/10.1088/0022-3719/18/5/012}{J. Phys. C: Solid State Phys. \textbf{18}, 1049 (1985)}.

\noindent\hangindent=2em\hangafter=1 {[}6{]} W. A. Harrison, Heisenberg exchange in the magnetic monoxides, \href{https://doi.org/10.1103/PhysRevB.76.054417}{Phys. Rev. B \textbf{76}, 054417 (2007)}.

\noindent\hangindent=2em\hangafter=1 {[}7{]} G. Fischer, M. Däne, A. Ernst, P. Bruno, M. Lüders, Z. Szotek, W. Temmerman, and W. Hergert, Exchange coupling in transition metal monoxides: Electronic structure calculations, \href{https://doi.org/10.1103/PhysRevB.80.014408}{Phys. Rev. B \textbf{80}, 014408 (2009)}.

\noindent\hangindent=2em\hangafter=1 {[}8{]} Dm. M. Korotin, V. V. Mazurenko, V. I. Anisimov, and S. V. Streltsov, Calculation of exchange constants of the Heisenberg model in plane-wave-based methods using the Green\textquotesingle s function approach, \href{https://doi.org/10.1103/PhysRevB.91.224405}{Phys. Rev. B \textbf{91}, 224405 (2015)}.

\noindent\hangindent=2em\hangafter=1 {[}11{]} F. Schrettle, Ch. Kant, P. Lunkenheimer, F. Mayr, J. Deisenhofer, and A. Loidl, Wüstite: electric, thermodynamic and optical properties of FeO, \href{https://doi.org/10.1140/epjb/e2012-30201-5}{Eur. Phys. J. B \textbf{85}, 164 (2012)}.

\noindent\hangindent=2em\hangafter=1 {[}13{]} C. Wilkinson, A. K. Cheetham, G. J. Long, P. D. Battle, and D. A. O. Hope, Polarized neutron diffraction and Mössbauer-effect study of the magnetic ordering in wüstite, Fe\textsubscript{y}O, \href{https://doi.org/10.1021/ic00188a023}{Inorg. Chem. \textbf{23}, 3136 (1984)}.

\noindent\hangindent=2em\hangafter=1 {[}14{]} P. J. Saines, M. G. Tucker, D. A. Keen, A. K. Cheetham, and A. L. Goodwin, Coupling of the local defect and magnetic structure of wüstite Fe\textsubscript{1\ensuremath{-}x}O, \href{https://doi.org/10.1103/PhysRevB.88.134418}{Phys. Rev. B \textbf{88}, 134418 (2013)}.

\noindent\hangindent=2em\hangafter=1 {[}15{]} H. Fjellvåg, F. Grønvold, S. Stølen, and B. Hauback, On the crystallographic and magnetic structures of nearly stoichiometric iron monoxide, \href{https://doi.org/10.1006/jssc.1996.0206}{J. Solid State Chem. \textbf{124}, 52 (1996)}.

\noindent\hangindent=2em\hangafter=1 {[}23{]} I. V. Solovyev, Exchange interactions and magnetic force theorem, \href{https://doi.org/10.1103/PhysRevB.103.104428}{Phys. Rev. B \textbf{103}, 104428 (2021)}.

\noindent\hangindent=2em\hangafter=1 {[}25{]} TB2J examples repository, \url{https://github.com/mailhexu/TB2J_examples}.

\noindent\hangindent=2em\hangafter=1 {[}27{]} T. Ozaki, Variationally optimized atomic orbitals for large-scale electronic structures, \href{https://doi.org/10.1103/PhysRevB.67.155108}{Phys. Rev. B \textbf{67}, 155108 (2003)}.

\noindent\hangindent=2em\hangafter=1 {[}28{]} T. Ozaki and H. Kino, Numerical atomic basis orbitals from H to Kr, \href{https://doi.org/10.1103/PhysRevB.69.195113}{Phys. Rev. B \textbf{69}, 195113 (2004)}.

\noindent\hangindent=2em\hangafter=1 {[}29{]} G. Kresse and J. Furthmüller, Efficient iterative schemes for \emph{ab initio} total-energy calculations using a plane-wave basis set, \href{https://doi.org/10.1103/PhysRevB.54.11169}{Phys. Rev. B \textbf{54}, 11169 (1996)}.

\noindent\hangindent=2em\hangafter=1 {[}30{]} G. Kresse and D. Joubert, From ultrasoft pseudopotentials to the projector augmented-wave method, \href{https://doi.org/10.1103/PhysRevB.59.1758}{Phys. Rev. B \textbf{59}, 1758 (1999)}.

\noindent\hangindent=2em\hangafter=1 {[}32{]} S. Lounis, A. T. Costa, R. B. Muniz, and D. L. Mills, Theory of local dynamical magnetic susceptibilities from the Korringa-Kohn-Rostoker Green function method, \href{https://doi.org/10.1103/PhysRevB.83.035109}{Phys. Rev. B \textbf{83}, 035109 (2011)}.

\noindent\hangindent=2em\hangafter=1 {[}33{]} X. He, N. Helbig, M. J. Verstraete, and E. Bousquet, TB2J: A Python package for computing magnetic interaction parameters, \href{https://doi.org/10.1016/j.cpc.2021.107938}{Comput. Phys. Commun. \textbf{264}, 107938 (2021)}.

\noindent\hangindent=2em\hangafter=1 {[}35{]} R. Gillen and J. Robertson, Accurate screened exchange band structures for the transition metal monoxides MnO, FeO, CoO and NiO, \href{https://doi.org/10.1088/0953-8984/25/16/165502}{J. Phys.: Condens. Matter \textbf{25}, 165502 (2013)}.

\noindent\hangindent=2em\hangafter=1 {[}36{]} J. Rubio-Zuazo, A. Chainani, M. Taguchi, D. Malterre, A. Serrano, and G. R. Castro, Electronic structure of FeO, \ensuremath{\gamma}\ensuremath{-}Fe\textsubscript{2}O\textsubscript{3}, and Fe\textsubscript{3}O\textsubscript{4} epitaxial films using high-energy spectroscopies, \href{https://doi.org/10.1103/PhysRevB.97.235148}{Phys. Rev. B \textbf{97}, 235148 (2018)}.

\noindent\hangindent=2em\hangafter=1 {[}37{]} L. Braicovich, F. Ciccacci, E. Puppin, A. Svane, and O. Gunnarsson, Ultraviolet inverse photoemission from iron monoxide and self-interaction-corrected local-spin-density calculations, \href{https://doi.org/10.1103/PhysRevB.46.12165}{Phys. Rev. B \textbf{46}, 12165 (1992)}.

\noindent\hangindent=2em\hangafter=1 {[}38{]} S. L. Dudarev, G. A. Botton, S. Y. Savrasov, C. J. Humphreys, and A. P. Sutton, Electron-energy-loss spectra and the structural stability of nickel oxide: An LSDA+U study, \href{https://doi.org/10.1103/PhysRevB.57.1505}{Phys. Rev. B \textbf{57}, 1505 (1998)}.